\documentclass[a4paper,11pt]{article}
\usepackage{iftex}
\ifPDFTeX\pdfoutput=1\fi
\usepackage{setspace}
\PassOptionsToPackage{hypertexnames=false}{hyperref}
\usepackage{jheppub}
\usepackage[T1]{fontenc}
\usepackage{mathrsfs}
\usepackage{shuffle}
\usepackage{musicography}
\usepackage{empheq}
\usepackage{mathrsfs}
\usepackage{bm,bbm}
\usepackage{verbatim}
 \usepackage{makecell}
 \usepackage{float}
 \usepackage[makeroom]{cancel}

\usepackage{booktabs}

\usepackage{amsmath, amssymb, amsthm}
\usepackage{mathrsfs}
\let\mathscrRsfs\mathscr
\usepackage{mathtools}
\usepackage{dsfont}
\usepackage[mathscr]{eucal}

\usepackage{tikz-cd}

\usepackage{musicography}
\usepackage{empheq}

\usepackage{xcolor}
\usepackage{slashed}
\usepackage{float}

\usepackage[
]{hyperref}

\DeclareRobustCommand{\frl}[1]{\url{#1}\hspace{0.5em} {\bf\color{orange}   \rule{0.5em}{.81em}  } \hspace{0.5em}}

\theoremstyle{definition}
\newtheorem{theorem}{Theorem}[section]
\newtheorem{lemma}[theorem]{Lemma}
\newtheorem{proposition}[theorem]{Proposition}

\newtheorem{conjecture}[theorem]{Conjecture}

\theoremstyle{definition}
\newtheorem{definition}{Definition}[section]
\newtheorem{example}[definition]{Example}

\theoremstyle{remark}
\newtheorem{remark}{Remark}[section]

\newcommand{\bedef}{\begin{definition}}
\newcommand{\eedef}{\end{definition}}

\newcommand{\bethm}{\begin{theorem}}
\newcommand{\eethm}{\end{theorem}}

\newcommand{\bermk}{\begin{remark}}
\newcommand{\eermk}{\end{remark}}

\newcommand{\belma}{\begin{lemma}}
\newcommand{\eelma}{\end{lemma}}

\newcommand{\beconj}{\begin{conjecture}}
\newcommand{\eeconj}{\end{conjecture}}

\newcommand{\beprop}{\begin{proposition}}
\newcommand{\eeprop}{\end{proposition}}

\newcommand{\becor}{\begin{Corollary}}
\newcommand{\eecor}{\end{Corollary}}

\newcommand{\beex}{\begin{example}}
\newcommand{\eeex}{\end{example}}

       \newcommand{\ceff}{c^\text{eff}}

\usepackage{xparse}

\newcommand{\Def}[1][]{%
  \par\medskip\noindent \textbf{Definition%
  \if\relax\detokenize{#1}\relax
  \else\ (\textbf{#1})%
  \fi. } \ignorespaces
}
\newcommand{\Thm}[1][]{%
  \par\medskip\noindent \textbf{Theorem%
  \if\relax\detokenize{#1}\relax
  \else\ (\textbf{#1})%
  \fi. } \ignorespaces
}
\newcommand{\Lem}[1][]{%
  \par\noindent\textbf{Lemma%
  \if\relax\detokenize{#1}\relax
  \else\ (\textbf{#1})%
  \fi. }\ignorespaces
}
\newcommand{\Prop}[1][]{%
  \par\noindent\textbf{Proposition%
  \if\relax\detokenize{#1}\relax
  \else\ (\textbf{#1})%
  \fi. }\ignorespaces
}

\newcommand{\wh}{\widehat}

\newcommand{\al}{\alpha}
\newcommand{\bt}{\beta}

\newcommand{\be}{\begin{equation}}
\newcommand{\ee}{\end{equation}}
\newcommand{\bpm}{\begin{pmatrix}}
\newcommand{\epm}{\end{pmatrix}}

\newcommand{\EV}[1]{\langle #1 \rangle}

\newcommand{\beqn}{\begin{eqnarray}}
\newcommand{\eeqn}{\end{eqnarray}}

\newcommand{\p}{\partial}

\usepackage{pgffor}
\foreach \x in {A,...,Z}{
  \expandafter\xdef\csname b\x\endcsname{\noexpand\mathbb{\x}}
}
\foreach \x in {A,...,Z}{
  \expandafter\xdef\csname c\x\endcsname{\noexpand\mathcal{\x}}
}
\foreach \x in {A,...,Z}{
  \expandafter\xdef\csname sc\x\endcsname{\noexpand\mathscr{\x}}
}
\foreach \x in {A,...,Z}{
  \expandafter\xdef\csname s\x\endcsname{\noexpand\mathscr{\x}}
}
\foreach \x in {A,...,Z}{
  \expandafter\xdef\csname sf\x\endcsname{\noexpand\mathsf{\x}}
}
\foreach \x in {a,...,z}{
  \expandafter\xdef\csname sf\x\endcsname{\noexpand\mathsf{\x}}
}
\foreach \x in {a,...,z}{
  \expandafter\xdef\csname ds\x\endcsname{\noexpand\mathds{\x}}
}
\foreach \x in {A,...,Z}{
  \expandafter\xdef\csname  fk\x\endcsname{\noexpand\mathfrak{\x}}
}
\foreach \x in {a,...,z}{
  \expandafter\xdef\csname  fk\x\endcsname{\noexpand\mathfrak{\x}}
}
\foreach \x in {A,...,Z}{
  \expandafter\xdef\csname ss\x\endcsname{\noexpand\mathscrRsfs{\x}}
}

\usepackage{etoolbox}

\newcommand{\DeclareOperator}[1]{%
  \expandafter\DeclareMathOperator\csname #1\endcsname{#1}%
}

\newcommand{\DeclareText}[1]{%
  \expandafter\providecommand\csname #1\endcsname{\ensuremath{\mathrm{#1}}}%
}

\newcommand{\DeclareBoldface}[1]{%
  \expandafter\providecommand\csname #1\endcsname{\ensuremath{\mathbf{#1}}}%
}

\newcommand{\DeclareSerif}[1]{%
  \expandafter\providecommand\csname #1\endcsname{\ensuremath{\mathsf{#1}}}%
}

\forcsvlist{\DeclareOperator}
{gr, Sym, Fun, End, Aut, Inn, Out, Pic, Tor, Bock, Ext, Hom, Spec, FPdim, Dim, Ker, Cok, PE, PL, rk,Diag,diag, arccosh, sgn, Real, Res, Imag, Tr, tr, lcm, Span, GL, SL, PGL, PSL,   Sq, Arf, ABK, HH, HC, PV, Map
}

\forcsvlist{\DeclareText}{Strip,Tube,Dome,Tub,Dom,id,Id,ev,coev,
 Spin,Pin,HB,CB,HS,SNF,AdS,Irr, OS,
Ch,CFT,QFT,YM,Ver,SU,SO,Sp,Vol,Vect,sVec,sVect,Reps,Grp,Bord,op,loc
 }

\forcsvlist{\DeclareBoldface}{Mod,Bimod,Alg}
\forcsvlist{\DeclareSerif}{Cats}

 \newcommand{\USp}{\operatorname{USp}}
  \newcommand{\adj}{\operatorname{adj}}
    \newcommand{\ad}{\operatorname{ad} }

\newcommand{\Mpf}{M'_K}

\newcommand{\pair}[2]{\langle #1,#2\rangle}
\newcommand{\Pf}{\operatorname{Pf}}
\newcommand{\Wflip}{W_{\rm flip}}
\newcommand{\Wlink}{W_{\rm links}}

 \usepackage{arydshln}
\author[a,b ]{Hongliang Jiang}
\affiliation[a]{Center for Mathematics and Interdisciplinary Sciences, Fudan University, Shanghai 200433, China }
\affiliation[b]{Shanghai Institute for Mathematics and Interdisciplinary Sciences (SIMIS), Shanghai 200433, China}

\emailAdd{jianghongliang@fudan.edu.cn }

\title{Higgsless Argyres-Douglas SCFTs and non-rational VOAs
  }

\abstract{We study the two-parameter family of four-dimensional $\mathcal N=2$ Argyres-Douglas (AD) theories $(A_{2s}, D_{(2s+1)m+1})$, which have trivial Higgs branches. We propose that their associated vertex operator algebras (VOAs) are given by the higher-rank generalizations of the doublet algebra, denoted $\mathcal A(C_s, 4m+2)$. We support this proposal by matching both types of central charges on the two sides and proving the exact equality between the proposed VOA vacuum supercharacter   and the 4d Schur index computed from the $\mathcal N=1$ Lagrangian realization of $(A_{2s}, D_{(2s+1)m+1})$. We further propose closed-form candidate characters for the non-vacuum modules, encompassing both ordinary and logarithmic characters, and test them using modular linear differential equations. We also conjecture a closed-form expression for the Macdonald index and verify that it agrees with  the result obtained from the $\mathcal N=1$ Lagrangian gauge integral. Our study of Higgsless Argyres-Douglas theories complements the Lagrangian case, with both pointing toward a potential unified framework for understanding Higgsless SCFTs.

}

\begin{document}
\maketitle
\raggedbottom

\section{Introduction}

 Argyres-Douglas (AD) theories form an important class of intrinsically strongly coupled four-dimensional $\cN=2$ superconformal field theories (SCFTs). Due to the lack of a direct $\cN=2$ Lagrangian description, they challenge much of the conventional intuition developed from weakly coupled quantum field theory. Since their discovery \cite{Argyres:1995jj}, AD theories have been studied intensively, driving the development of a wide range of non-perturbative techniques. One of the most powerful tools is the SCFT/VOA correspondence \cite{Beem:2013sza}, which associates a two-dimensional vertex operator algebra (VOA) to every four-dimensional $\cN=2$ SCFT.

Beyond serving as a testing ground for non-perturbative methods, AD theories play a distinguished role in the broader landscape of 4d $\cN=2$ SCFTs. Universal principles of quantum field theory impose sharp bounds on the physical observables of SCFTs, and many of these bounds are saturated by AD theories. A prominent example is the $(A_1, A_2)$ theory, which realizes the minimal $c$ central charge allowed by unitarity for an interacting 4d $\cN=2$ SCFT \cite{Liendo:2015ofa}.

Given their central role, systematically classifying and characterizing AD theories is a major open problem. Because a complete classification remains out of reach, a practical starting point is to focus on simpler subfamilies, in particular  theories with a trivial Higgs branch. The Higgs branch conjecture
predicts that their associated VOAs have a point as their associated
variety and hence are $C_2$-cofinite~\cite{Beem:2017ooy}. A well-known infinite family of such theories is given by the $(A_{k-1}, A_{N-1})$ AD theories with coprime $k$ and $N$. Their associated VOAs are $W$-algebra minimal models \cite{Cordova:2015nma}, a class of rational VOAs that is by now well understood.

In this paper, we study another infinite family of AD theories with trivial Higgs branches, denoted $(A_{2s}, D_{(2s+1)m+1})$ and labeled by two positive integers $s$ and $m$. In contrast to the $(A_{k-1}, A_{N-1})$ series, much less is known about these theories. In particular, their associated VOAs remain largely unexplored and have only recently been proposed in the simplest $s=1$ case~\cite{Jiang:2026keq,Yoshida:2026ugm}.  \footnote{The associated VOA in the  $s=m=1$ case was identified in \cite{Buican:2016arp}.} The goal of this paper is to determine the associated VOAs for all $s$ and $m$, thereby establishing a unified framework for the entire family.

We find that these theories exhibit a remarkably simple and uniform structure. Specifically, we propose that the VOA associated with $(A_{2s}, D_{(2s+1)m+1})$ is the higher-rank doublet algebra $\cA(C_s, 4m+2)$, defined via a free-field screening charge construction \cite{sugimoto2021feigintipuninconjecture,Sugimoto_2022}. We provide strong evidence for this proposal by matching the central charges and proving the exact equality between the 4d Schur index and the proposed vacuum supercharacter series of $\cA(C_s, 4m+2)$. The latter is made possible by an $\cN=1$ Lagrangian realization of these theories \cite{Agarwal:2017roi}, which allows us to express the full superconformal index as a gauge integral, while the vacuum supercharacter of $\cA(C_s, 4m+2)$ is also known explicitly. We establish their exact equality by showing that the Schur limit of the gauge integral and a determinant representation of the proposed VOA supercharacter satisfy the same difference relation and normalization. One major difference from $(A_{k-1}, A_{N-1})$ is that the associated VOA $\cA(C_s, 4m+2)$ is   strongly finite but non-rational. This kind of logarithmic VOA is poorly understood in general, and the correspondence with 4d Higgsless SCFTs provides a different way to study it in depth.

Building on this identification and aiming at a systematic understanding of their representation theory, we generalize the VOA character formula from the vacuum module to non-vacuum representations. We propose explicit closed-form expressions as candidates for the characters of the non-vacuum modules, including both ordinary and logarithmic characters. Testing these expressions across numerous examples, we find that they not only reproduce known results but also satisfy the corresponding modular linear differential equations (MLDEs).

Finally, we propose an infinite-sum closed-form expression for the Macdonald index of the $(A_{2s}, D_{(2s+1)m+1})$ theories. We verify that our formula reduces to the Schur index in the appropriate limit and agrees with the $\cN=1$ Lagrangian gauge-integral computation to high order.

Our study of Higgsless AD SCFTs associated with non-rational VOAs is complementary to the Lagrangian case.  Interacting Higgsless Lagrangian SCFTs were classified in~\cite{Chen:2026vyz,Jiang20273}.\footnote{The original classification in the first version of~\cite{Chen:2026vyz} omitted two exceptional theories, $\cE_7$ and $\cE_8$, which were subsequently identified by the present author \cite{Jiang20273}.} Their associated VOAs were determined in~\cite{Jiang:2026xmq} and \cite{chen2026VOA}  . Aside from two sporadic exceptions, all of these VOAs are likewise realized as higher-rank doublet algebras associated with other Lie algebras $\fkg$. Taken together, these results suggest that higher-rank doublet algebras may provide a unified framework for studying the majority of Higgsless SCFTs.

The remainder of the paper is organized as follows. In Section~\ref{ADinsfd}, we review the basic properties of the $(A_{2s}, D_{(2s+1)m+1})$ AD theories, focusing on their $\cN=1$ Lagrangian realization and full superconformal index. In Section~\ref{doubletalgs}, we introduce the higher-rank doublet algebra, including its free-field construction, character formula, and high-temperature asymptotics. In Section~\ref{sec:scft-voa}, we test the proposed correspondence between $(A_{2s}, D_{(2s+1)m+1})$ and $\cA(C_s, 4m+2)$ by matching the central charges and proving the equality between the Schur index and the proposed vacuum supercharacter series. In Section~\ref{modchsdf}, we propose closed-form expressions for the characters of the non-vacuum modules. In Section~\ref{macfews}, we present our proposal for the Macdonald index. 
In Section~\ref{Hgsfulparents}, we will also conjecture the Higgsful parent SCFTs and  the associated VOAs.
We conclude in Section~\ref{conlsfs} with some open questions. Many technical details are collected in the appendices: Appendix~\ref{Liealgs} reviews useful data for simple Lie algebras, Appendix~\ref{app:lagrangian} describes the $\cN=1$ Lagrangian in detail and derives the full superconformal index, and Appendix~\ref{app:schur} evaluates the Schur index from the gauge integral.


\section{$\cT_{m,s}$ AD theory and index}
\label{ADinsfd}

In this section, we introduce the two-parameter family of Argyres-Douglas (AD) theories $\cT_{m,s}\equiv(A_{2s},D_{(2s+1)m+1})$ and review their basic properties, focusing on their Coulomb-branch spectrum, $\cN=1$ Lagrangian realization, and superconformal index.

\subsection{Basic properties}

Argyres-Douglas theories are strongly coupled four-dimensional $\cN=2$ superconformal field theories (SCFTs). One broad class, denoted $(G,G')$, is labelled by a pair of simply laced Lie algebras and can be engineered by compactifying type IIB string theory on noncompact Calabi--Yau threefolds with isolated hypersurface singularities~\cite{Cecotti:2010fi}.

When both Lie algebras are of type $A$, the resulting theories are fairly well understood. In particular, for coprime $k,N\geq 2$, the $(A_{k-1},A_{N-1})$ theories have a trivial Higgs branch (HB), and their associated vertex operator algebras (VOAs) are proposed to be the principal $W_k(k,k+N)$ minimal models~\cite{Cordova:2015nma}.

To go beyond this, we thus consider the $(A_{p-1},D_N)$ theories with $p\geq 2$ and $N\geq 4$, and start with those with trivial Higgs branches, which occurs when
\be
  \gcd(p,2N-2)\in 2\bZ+1
  \qquad\Longrightarrow\qquad
  \HB\bigl[(A_{p-1},D_N)\bigr]=\text{point}.
\ee
Under this condition, $p$ must be odd, and we can set $p=2s+1$ with $s\geq 1$. There are two extremal cases.

The first is the coprime case, $\gcd(p,2N-2)= \gcd(2s+1,N-1)=1$, and the associated VOA is conjectured to be  the simple principal $W(D_N)$ minimal model \cite {Song:2017oew}.

At the opposite extreme, $\gcd(p,2N-2)=p$, which gives $p=2s+1$ and $N=pm+1=(2s+1)m+1$ with $m\in\bZ_{\geq 1}$. This gives a large family that is the focus of this paper:
\be
  \cT_{m,s}\equiv\bigl(A_{2s},D_{(2s+1)m+1}\bigr),
  \qquad s,m\in\bZ_{\geq 1}.
\ee
Every member of this whole family has a trivial Higgs branch.

The theory $\cT_{m,s}$ also admits a class-$\cS$ realization~\cite{Xie:2012hs}, by compactifying the six-dimensional $(2,0)$ theory of type $D_N$ on a sphere with a single irregular puncture of certain type, yielding $\cT_{m,s}=D_{(2s+1)m+1}[2s+1]$.

Alternatively,  $\cT_{m,s}$ can be also be realized through  the following conformal diagonal gauging   \cite{Jiang:2026keq}
\be\label{Tms}
  \cT_{m,s}=(\fkL_m\times\fkR_{m,s})/\fks\fku(2)_{\mathrm{diag}},
\ee
where
\beqn
  \fkL_m &=& D_{2m+1}\bigl(SU(2)\bigr), \\
  \fkR_{m,s} &=& D_{(2s-1)(2m+1)}^{2(2s-1)m}\bigl(SO(2(2s-1)m+2),[2(2s-1)m-1,1^3]\bigr).
\eeqn 
Both sectors carry an $\fks\fku(2)$ flavor symmetry. %
\footnote{For $m=s=1$, $\fkR_{1,1}$ consists of two copies of $(A_1,D_3)$ with total flavor algebra $\fks\fko(4)\cong\fks\fku(2)\oplus\fks\fku(2)$; the gauging in~\eqref{Tms} uses the diagonal $\fks\fku(2)$ of these two copies together with that of $\fkL_1$.}

The four-dimensional central charges of $\cT_{m,s}$ are
\beqn
  a &=& \frac{s\bigl(32m^2s^2+48m^2s+16m^2+24ms+19m+5\bigr)}{24(2m+1)}, \nonumber\\
  c &=& \frac{s(2ms+m+1)(4ms+4m+1)}{6(2m+1)}.
  \label{accahrge}
\eeqn

For $s=1$, we recover the $(A_2,D_{3m+1})$ theories studied in~\cite{Jiang:2026keq}. For $m=1$, we obtain $(A_{2s},D_{2s+2})$, for which the two central charges coincide,
\be
  a=c=\frac{1}{9}s(s+1)(4s+5).
\ee

Throughout the paper we set
\be
  d=2m+1,\qquad N=(2s+1)m+1,\qquad K=N-1=(2s+1)m.
\ee

\subsection{Coulomb spectrum}

In type IIB string theory, the $(A_{2s},D_N)$ AD theory is engineered by the isolated hypersurface singularity defined by the quasi-homogeneous polynomial~\cite{Cecotti:2010fi}
\be\label{eq:tmix-geometry}
  \cW = X^{2s+1}+Z^{N-1}+ZY^2+U^2 = 0,
\ee
with coordinate scaling dimensions
\be
  ([X],[Z],[Y],[U]) = \frac{1}{d}(2m,2,N-2,N-1).
\ee

All four terms in~\eqref{eq:tmix-geometry} have scaling dimension $[\cW]=2K/d$, so the holomorphic residue three-form
\be
  \Omega = \frac{dX\wedge dY\wedge dZ\wedge dU}{d\cW}
\ee
carries unit scaling dimension, $[\Omega]=[X]+[Y]+[Z]+[U]-[\cW]=1$.
Independent complex-structure deformations of~\eqref{eq:tmix-geometry} correspond to monomials in the Jacobi algebra
\be\label{eq:tmix-jacobi}
  J_\cW = \frac{\mathbb{C}[X,Z,Y,U]}{(\partial\cW)}
        = \frac{\mathbb{C}[X,Z,Y]}{(X^{2s},\,ZY,\,KZ^{N-2}+Y^2)}, \qquad \dim J_\cW = 2sN.
\ee

Because $ZY=0$ and $Y^2=-KZ^{N-2}$, we also have $Z^{N-1}=0$ in $J_\cW$. Thus a monomial basis of $J_\cW$ consists, for each $0\leq i<2s$, of $X^iY$ together with $X^iZ^j$ for $0\leq j<N-1$. Under a deformation $\cW\mapsto\cW+u_\phi\phi$ with $\phi\in J_\cW$, the coefficient $u_\phi$ carries scaling dimension $\Delta(u_\phi)=[\cW]-[\phi]$, giving
\beqn
  d\,\Delta(u_{X^iZ^j}) &=& 2(N-1-mi-j), \qquad 0\leq i<2s,\quad 0\leq j<N-1, \nonumber\\
  d\,\Delta(u_{X^iY}) &=& N-2mi, \qquad\qquad\quad 0\leq i<2s.
  \label{eq:tmix-deform}
\eeqn

None of them has $\Delta=1$, which is consistent with the absence of mass parameters for flavor symmetries.
The Coulomb-branch operators are those    with $\Delta>1$. Therefore the Coulomb spectrum   is
\beqn
  \cS_{\text{CB}} = &&
    \left\{\frac{2(N-1-mi-j)}{2m+1} \Big| 0\le i\le 2s-1, 0\le j\le (2s-i)m-1\right\} \nonumber
 \\ && \qquad \bigcup\ \left\{\frac{N-2mi}{2m+1}\Big| 0 \le i\le s-1 \right\}, \label{CBsp}
\eeqn
  with multiplicities understood above. 

The Coulomb-branch rank is therefore $r_{\text{CB}}=\sum_{i=0}^{2s-1}(2s-i)m+s=sN$. In the $m=1$ subfamily, the Coulomb branch thus has rank $r_{\text{CB}}=2s(s+1)$ and the conformal manifold has complex dimension $2s-\delta_{s,1}$: the first family contains $2s-1$ operators of dimension $2$ ($j=(2s-i)-2$ for $0\leq i\leq 2s-2$), while in the second family $\Delta=2$ requires $i=s-2$, which occurs for $s\geq 2$.

\subsection{$\cN=1$ Lagrangian realization}

The theory $\cT_{m,s}$ admits an $\cN=1$ Lagrangian description. In \cite{Agarwal:2017roi}, an $\cN=1$ gauge theory was proposed and conjectured to flow to $\cT_{m,s}$ in the IR with enhanced $\cN=2$ supersymmetry.
 The details are given in Appendix~\ref{app:lagrangian}, and we will only briefly outline the main construction below.

The UV starting point is the following four-dimensional $\cN=2$ superconformal orthosymplectic quiver
\bigskip

\be\label{N2quiver}
  \begin{tikzpicture}[
    baseline=(uvSO1.center),scale=0.87,
    transform shape,
    gaugeNode/.style={
      circle,draw=black,minimum size=2.5cm,
      inner sep=0pt,font=\footnotesize,align=center
    },
    soNode/.style={gaugeNode,fill=orange!15},
    uspNode/.style={gaugeNode,fill=blue!10},
    flavorNode/.style={
      rectangle,draw=black,fill=green!12,
      minimum width=1.9cm,minimum height=1.65cm,
      inner sep=2pt,font=\small,align=center
    },
    edge/.style={thick,draw=black}
  ]
  \node[soNode] (uvSO1) at (0,0.65) {$\mathrm{SO}(2m+2)$};
  \node[uspNode] (uvSp1) at (3.20,0.65) {$\mathrm{USp}(4m)$};
  \node (uvDots) at (5.55,0.65) {\Large$\cdots$};
  \node[soNode] (uvSOs) at (7.90,0.65) {$\mathrm{SO}(2N-4m)$};
  \node[uspNode] (uvSps) at (11.10,0.65) {$\mathrm{USp}(4ms)$};
  \node[flavorNode] (uvF) at (14.25,0.65) {$\mathrm{SO}(2N)$};
  \draw[edge] (uvSO1)--(uvSp1);
  \draw[edge] (uvSp1)--(uvDots);
  \draw[edge] (uvDots)--(uvSOs);
  \draw[edge] (uvSOs)--(uvSps);
  \draw[edge] (uvSps)--(uvF);
  \node[below=2pt] at (uvSO1.south) {$O_1$};
  \node[below=2pt] at (uvSp1.south) {$S_1$};
  \node[below=2pt] at (uvSOs.south) {$O_s$};
  \node[below=2pt] at (uvSps.south) {$S_s$};
  \node[below=2pt] at (uvF.south) {$F$};
  \end{tikzpicture}
\ee
 The gauge group is
\be
  G = \prod_{\ell=1}^s (O_\ell\times S_\ell), \qquad
  O_\ell = \SO\bigl(2(2\ell-1)m+2\bigr), \qquad
  S_\ell = \USp(4m\ell),
\ee
and the terminal flavor group is $F=\SO(2N)$. We will use the notation $v\in\{O_\ell,S_\ell\}_{\ell=1}^s$ to denote any of the gauge factors in $G$. In $\cN=1$ language, each $\cN=2$ vector multiplet decomposes into an $\cN=1$ vector multiplet (with chiral spinor field strength $\Lambda_v$)%
\footnote{Here $\Lambda_v$ is the constrained chiral spinor superfield built from the real vector superfield, and the lowest component of $\Lambda_v$ is the gaugino $\lambda_v$.}
and an adjoint chiral multiplet $\Phi_v$. Each internal bifundamental half-hypermultiplet gives a single $\cN=1$ chiral multiplet, $Q_\ell$ ($1\leq\ell\leq s$) or $P_\ell$ ($1\leq\ell<s$), as listed in Table~\ref{tab:tms-fields-main}, while the terminal link is a half-hypermultiplet $H$ in $\bm{F}_{S_s}\otimes\bm{V}_F$.
\begin{table}[htbp]
\centering
\small
\setlength{\tabcolsep}{4pt}\renewcommand{\arraystretch}{1.20}
\begin{tabular*}{\linewidth}{@{\extracolsep{\fill}}lccc@{}}
\toprule
Field & Gauge rep. & $\scR_*$ & $\scJ$\\
\midrule
$\Lambda_v$ & $\adj_v$ & $1$ & $0$\\
\hdashline[0.5pt/2pt]
$\Phi_v$ & $\adj_v$ & $2\varepsilon_*$ & $-1$\\
$Q_\ell$ \ ($1\le\ell\le s$) & $\bm{V}_{O_\ell}\otimes\bm{F}_{S_\ell}$ & $1-\varepsilon_*$ & $\tfrac{1}{2}$\\
$P_\ell$ \ ($1\le\ell<s$) & $\bm{F}_{S_\ell}\otimes\bm{V}_{O_{\ell+1}}$ & $1-\varepsilon_*$ & $\tfrac{1}{2}$\\
$q'$ & $\bm{F}_{S_s}$ & $1-\varepsilon_*$ & $\tfrac{1}{2}$\\
$q$ & $\bm{F}_{S_s}$ & $1-(2K+1)\varepsilon_*$ & $K+\tfrac{1}{2}$\\
\midrule
$M_{2k-1}$ \ ($m<k\le K$) & singlet & $4k\varepsilon_*$ & $-2k$\\
$\Mpf$ & singlet & $2N\varepsilon_*$ & $-N$\\
$\beta^{v}_k$ \ ($1\le k\le m$) & singlet & $2-4k\varepsilon_*$ & $2k$\\
$\beta_{\mathrm{Pf}}$ & singlet & $2-2(m+1)\varepsilon_*$ & $m+1$\\
\bottomrule
\end{tabular*}
\caption{Field content, gauge representations and    symmetry  charges of the   $\cN=1$ theory. Here $\scR_*$ denotes the exact $\cN=1$ superconformal $R$-charge and $\scJ$ the commuting $\cN=1$ flavor charge, evaluated on the gaugino $\lambda_v$ in the first row and on the lowest scalar component of every chiral multiplet; $v\in\{O_\ell,S_\ell\}_{\ell=1}^s$ and $\varepsilon_*=1/[3(2m+1)]$. $\bm V,\bm F$ are the defining representations. }
\label{tab:tms-fields-main}
\end{table}

Next, we need to perform the principal nilpotent Higgsing and break supersymmetry to $\cN=1$. To realize this, we introduce a gauge-singlet chiral multiplet $M$ in the adjoint of $F=\SO(2N)$, add the superpotential coupling $\Delta W=\tr(M\mu_F)$ to the flavor moment map $\mu_F$, and turn on a principal nilpotent vacuum expectation value $\EV{M}$.
As a result, the original half-hypermultiplet $H$ transforming in the vector representation of $\SO(2N)$ splits into massive and massless chiral multiplets. After integrating out the massive chiral multiplets, we are then left with only two massless chiral multiplets  $q,q'$, in addition to the surviving components $M_{2k-1},\Mpf$ of $M$  in Table~\ref{tab:tms-fields-main}.

  Furthermore, we also need to  introduce some gauge-singlet flipping fields in order to decouple gauge-invariant operators that would otherwise violate the   unitarity bound. This gives the gauge singlets $\beta^v_k,\beta_{\mathrm{Pf}}$ in Table~\ref{tab:tms-fields-main}. 
  
 The full details of this reduction are given in Appendix~\ref{app:lagrangian}. And the final $\cN=1$ theory is given by the field content in Table~\ref{tab:tms-fields-main}, supplemented by the superpotential \eqref{eq:tms-Wint}, consisting of internal $\cN=2$ quiver Yukawa couplings, the effective endpoint interaction generated by nilpotent Higgsing, and the flipping couplings.

 Using the $\cN=1$ Lagrangian realization, one can obtain useful information about the IR fixed point. In particular, by performing the $a$-maximization, we can compute the $a$ and $c$ central charges as discussed in Appendix~\ref{sec:tms-amax}. They agree with \eqref{accahrge}, providing strong support for the identification of the IR theory with the $\cT_{m,s}$ theory introduced before.

\subsection{Superconformal index}

Under the proposed infrared identification, the $\cN=1$ Lagrangian determines the full superconformal index of $\cT_{m,s}$ (see
Appendix~\ref{sec:tmix-weights}
for details). From here on, $p$ and $q$ in index expressions denote superconformal fugacities. 

The superconformal index of a four-dimensional $\cN=2$ SCFT is defined as
\be\label{eq:tmix-definition-main}
  \cI(p,q,t) = \Tr_{\delta=0}(-1)^F p^{j_2-j_1-r} q^{j_2+j_1-r} t^{R+r},
\ee
where $j_1,j_2$ are the Lorentz Cartan eigenvalues, $F$ is the fermion number, and $R,r$ are the $SU(2)_R$ Cartan eigenvalue and $U(1)_r$ charge, normalized so that $r=-\Delta$ for Coulomb-branch chiral primaries. 

In terms of the $\cN=1$ superconformal $R$-charge $\scR_*$ and commuting flavor charge $\scJ$, the index is given by 
\be\label{eq:tmix-definition-N1-main}
  \cI^{\cN=1}(p,q,\xi) = \Tr_{\delta=0}(-1)^F p^{j_2-j_1+\scR_*/2} q^{j_2+j_1+\scR_*/2} \xi^{\scJ}.
\ee

With the normalization of Table~\ref{tab:tms-fields-main}, the $\cN=1$ and $\cN=2$ generators are related by
\be\label{eq:tmix-currents-main}
  \scR_* = \tfrac{4}{3}R - \tfrac{2}{3}r, \qquad
  \scJ = (2m+1)(R+r).
\ee
Both traces impose the same BPS shortening condition $\delta=\Delta-2j_2-2R+r=\Delta-2j_2-\tfrac{3}{2}\scR_*=0$, and their fugacity weights coincide upon identifying $\xi=\bigl[t/(pq)^{2/3}\bigr]^{1/d}$.

For convenience, we introduce the notation 
\be\label{eq:tmix-x-main}
  u = \frac{pq}{t}, \qquad
  x = u^{1/d}, \qquad
  y = \left(\frac{pq}{x}\right)^{1/2}, \qquad
  B = y\,x^{-K},
\ee
so that  a chiral multiplet whose lowest scalar has charges $(\scR_*,\scJ)$ in Table~\ref{tab:tms-fields-main} carries the fugacity weight $w=(pq)^{\scR_*/2}\xi^{\scJ}$ before including gauge fugacities. Explicitly, $\Phi_v$ has weight $x$, the multiplets $Q_\ell,P_\ell,q'$ have weight $y$, and $q$ has weight $B$.

Because every gauge representation $\cR$ in Table~\ref{tab:tms-fields-main} is self-conjugate, a chiral multiplet of scalar weight $w$ contributes $f_\chi(w)\chi_\cR(\bm{z})$ to the single-letter index, while an $\cN=1$ vector multiplet contributes $f_{\mathrm{vec}}\chi_{\adj}$, where
\be\label{eq:tmix-letters-main}
  f_\chi(w) = \frac{w-pq/w}{(1-p)(1-q)}, \qquad
  f_{\mathrm{vec}} = \frac{2pq-p-q}{(1-p)(1-q)}, \qquad
  f_\chi(pq/w) = -f_\chi(w).
\ee

Grouping the gauge-charged fields into the composite representations
\beqn
  \cA &=& \bigoplus_{v\in\{O_\ell,S_\ell\}_{\ell=1}^s}\adj_v, \qquad
  \cU = \bm{F}_{S_s}, \nonumber\\
  \cE &=& \bigoplus_{\ell=1}^s(\bm{V}_{O_\ell}\otimes\bm{F}_{S_\ell})
        \ \oplus\ \bigoplus_{\ell=1}^{s-1}(\bm{F}_{S_\ell}\otimes\bm{V}_{O_{\ell+1}}),
  \label{eq:tmix-reps-main}
\eeqn
with characters $\chi_{\cA},\chi_{\cU},\chi_{\cE}$ given in  \eqref{eq:tmix-characters}, we obtain the charged single-letter index
\beqn
  g_{\mathrm{charged}}(p,q,t;\bm{z})
  &=& \bigl[f_{\mathrm{vec}}+f_\chi(x)\bigr]\chi_{\cA}(\bm{z})
     + f_\chi(y)\bigl[\chi_{\cE}(\bm{z})+\chi_{\cU}(\bm{z})\bigr] 
   + f_\chi(B)\chi_{\cU}(\bm{z}),
   \qquad
  \label{eq:tmix-charged-main}
\eeqn
while the gauge singlets contribute  
\be\label{eq:tmix-terms-main}
  g_{\mathrm{sing}}(p,q,t)
  = f_\chi(x^N) + \sum_{k=m+1}^K f_\chi(x^{2k})
    - 2s\sum_{k=1}^m f_\chi(x^{2k}) - f_\chi(x^{m+1}).
\ee

Combining both sectors via the plethystic exponential and projecting to the gauge invariant sector gives  gives the full superconformal index %
\footnote{Recall $\PE[g]=\exp\bigl(\sum_{n\geq 1} g(p^n,q^n,t^n;\bm{z}^n)/n\bigr)$.}  
\be\label{eq:tmix-pe2}
  \cI(p,q,t) = \PE[g_{\mathrm{sing}}]\oint [d\bm{z}]_G\,\PE[g_{\mathrm{charged}}],
\ee
where $[d\bm{z}]_G$ is the normalized Haar measure on $G$ \eqref{eq:tmix-haar}. The integration contour  above is given by the  unit-circle, which applies directly in the chamber $|p|,|q|<1$ and $0<|pq|<|x|^{2K+1}<1$, and can be deformed for meromorphic continuation.

As a consistency check, consider the Coulomb-branch limit $p,q,t\to 0$ at fixed $u=pq/t=x^d$ with $0<|u|<1$:
\be\label{eq:tmix-Clim-main}
  \cI^{\mathrm{C}}(u) = \lim_{p,q\to 0}\cI(p,q,pq/u).
\ee

As shown in
Appendix~\ref{sec:tmix-coulomb},
\eqref{eq:tmix-pe2} simplifies in this limit to
\be\label{eq:tmix-Canswer2}
  \cI^{\mathrm{C}}(u) = \PE\!\left[
    \sum_{a=2}^{2s+1}\sum_{k=m+1}^{am} u^{\frac{2k}{2m+1}}
    + \sum_{\ell=1}^s u^{\frac{(2\ell+1)m+1}{2m+1}}
  \right].
\ee
The resulting Coulomb-branch generator dimensions match~\eqref{CBsp} with exact multiplicities upon identifying $a=2s+1-i$, $k=am-j$ in the first family and $\ell=s-i$ in the second.

One  can also check the HL limit by sending $p,q\to 0$ with   fixed $t$, and we find that $\cI^\text{HL}=1$. This is consistent with the fact that our theories have trivial Higgs branches.

Below, we provide   the first few terms of full index for two theories. 
For this purpose, it is more convenient to use the following fugacities and show the expansion of index in $\tau$: 
\be
p=\tau^3\rho,\qquad q=\tau^3/\rho,\qquad
t=\tau^4\xi^3 .
\ee
  Then we have the following full indices  
  \beqn
 \cI_{(A_2,D_4)}
 &=& 1+3\xi^{-4}\tau^{8/3}
     -3(\rho+\rho^{-1})\xi^{-1}\tau^{11/3}
     +\xi^{-6}\tau^4
     +3\xi^2\tau^{14/3}
     -(\rho+\rho^{-1})\xi^{-3}\tau^5
 \nonumber\\[4pt]
 &&{}+6\xi^{-8}\tau^{16/3}
     +3(\rho+\rho^{-1})\xi^{-4}\tau^{17/3}
     -9(\rho+\rho^{-1})\xi^{-5}\tau^{19/3}
 \nonumber\\[4pt]
 &&{}+\bigl[3\xi^{-10}-3(\rho^2+2+\rho^{-2})\xi^{-1}\bigr]\tau^{20/3}
     +(\rho+\rho^{-1})(\xi^{-6}+\xi^3)\tau^7
 \nonumber\\[4pt]
 &&{}+3(\rho^2+5+\rho^{-2})\xi^{-2}\tau^{22/3}
     +(\rho+\rho^{-1})(3\xi^2-6\xi^{-7})\tau^{23/3}
 \nonumber\\[4pt]
 &&{}+\bigl[11\xi^{-12}-(\rho^2+1+\rho^{-2})\xi^{-3}\bigr]\tau^8
     +O(\tau^{25/3}),
 \nonumber
\eeqn
and 
\beqn
 \cI_{(A_4,D_6)}
 &=& 1+5\xi^{-4}\tau^{8/3}
     -5(\rho+\rho^{-1})\xi^{-1}\tau^{11/3}
     +4\xi^{-6}\tau^4
     +5\xi^2\tau^{14/3}
     -4(\rho+\rho^{-1})\xi^{-3}\tau^5
 \nonumber\\[4pt]
 &&{}+17\xi^{-8}\tau^{16/3}
     +5(\rho+\rho^{-1})\xi^{-4}\tau^{17/3}
     +3\tau^6
     -27(\rho+\rho^{-1})\xi^{-5}\tau^{19/3}
 \nonumber\\[4pt]
 &&{}+\bigl[21\xi^{-10}-5(\rho^2+2+\rho^{-2})\xi^{-1}\bigr]\tau^{20/3}
     +(\rho+\rho^{-1})(4\xi^{-6}+\xi^3)\tau^7
 \nonumber\\[4pt]
 &&{}+10(\rho^2+5+\rho^{-2})\xi^{-2}\tau^{22/3}
     +(\rho+\rho^{-1})(5\xi^2-41\xi^{-7})\tau^{23/3}
 \nonumber\\[4pt]
 &&{}+\bigl[55\xi^{-12}-(4\rho^2+7+4\rho^{-2})\xi^{-3}\bigr]\tau^8
     +O(\tau^{25/3}).
 \nonumber
\eeqn

\subsection{Schur index}
 
Specializing to $t=q$ in the full index defines the Schur index,
\be
  \cI^S(q) = \cI(p,q,q),
\ee
which is independent of $p$.  In Appendix~\ref{app:schur},
we evaluate the Schur specialization of the gauge integral~\eqref{eq:tmix-pe2}   and obtain the following   closed form expression
\be\label{eq:sum22}
  \cI^S(q)
  = \frac{1}{(q;q)_\infty^s}\sum_{k\in\bZ^s}
    (-1)^{\sum_{i=1}^s(k_i-\rho_i)}\,
    \frac{\ssD(k)}{\ssD(\rho)}\,
    q^{\frac{2m+1}{2}(\EV{k,k}-\EV{\rho,\rho})-\EV{\gamma,k-\rho}},
\ee
where $(q;q)_\infty=\prod_{n\geq 1}(1-q^n)$, $\EV{x,y}=\sum_{i=1}^s x_i y_i$ denotes the standard Euclidean dot product on coordinate tuples $k=(k_1,\ldots,k_s)$,%
\footnote{We write $\EV{\;,\;}$ here for the coordinate dot product which was denoted by $(\;,\;)$ in
Appendix~\ref{app:schur},
reserving $(\;,\;)$ in the following sections for the normalized invariant inner product on the weight space of $\fkg$. In particular, for $C_s$ weights $x=\sum_{i=1}^s x_i e_i/\sqrt{2}$ and $y=\sum_{i=1}^s y_i e_i/\sqrt{2}$ in an orthonormal basis $\{e_i\}$, one has $(x,y)=\tfrac{1}{2}\EV{x,y}=\tfrac{1}{2}\sum_{i=1}^s x_i y_i$.}
and
\be\label{eq:rho-delta-schur-summary}
  \rho_i = s+1-i, \qquad
  \gamma_i = \rho_i-\tfrac{1}{2}, \qquad
  \ssD(k) = \prod_{i=1}^s k_i \prod_{1\leq i<j\leq s}(k_i^2-k_j^2).
\ee

\section{Higher-rank doublet algebra}
\label{doubletalgs}


In this section, we introduce the higher-rank generalization of the doublet algebra, denoted as $\cA(\fkg, p)$, which is labelled by a simple Lie algebra $\fkg$ and an integer $p$ subject to the additional condition stated below. For simply laced $\fkg$, $\cA(\fkg, p)$ has been discussed in ~\cite{Jiang:2026xmq}. We will then present a general formula for the vacuum character and study its high-temperature asymptotics.

\subsection{Free-field construction}

Let $\fkg$ be a simple Lie algebra with rank $r$, lacing number $r^\vee\in\{1,2,3\}$, root system $\Delta$, positive roots $\Delta_+$, simple roots $\{\alpha_1,\dots,\alpha_r\}$, and Weyl group $W$. We normalize the invariant inner product $(\;,\;)$ so that long roots have squared length $2$, and define
\be\label{eq:doublet-root-data}
  \ell_\alpha = \frac{2}{(\alpha,\alpha)}, \qquad
  \alpha^\vee = \ell_\alpha\alpha, \qquad
  \rho = \frac{1}{2}\sum_{\alpha\in\Delta_+}\alpha, \qquad
  \rho^\vee = \frac{1}{2}\sum_{\alpha\in\Delta_+}\alpha^\vee,
\ee
so $\ell_\alpha=1$ for long roots and $\ell_\alpha=r^\vee$ for short roots. Let $Q$ and $P$ denote the root and weight lattices, $Q^\vee$ and $P^\vee$ the coroot and coweight lattices, and $P_+$ the set of dominant integral weights. We denote by $G$ the simple, simply connected Lie group associated to $\fkg$. The Langlands dual algebra ${}^L\fkg$ interchanges $B_r\leftrightarrow C_r$ and fixes all other simple types.  
The detailed  Lie algebra conventions are summarized in Appendix~\ref{Liealgs}.

We consider positive integer rescalings of the weight lattice parameterized by
\be\label{eq:doublet-p}
  p = p_{\fkg}^{\min} l, \qquad l\in\bZ_{>0}, \qquad
  p_{\fkg}^{\min} := \min\big\{a\in\bZ_{>0}\;\big|\; a(P,P)\subset\bZ\big\}.
\ee
 We list $p_{\fkg}^{\min}$ for every simple Lie algebra in Table~\ref{tab:p0-table}. Because $r^\vee\mid p_{\fkg}^{\min}$ in every case, we always have $p\ge r^\vee$, with equality $p=r^\vee$ realized if and only if $l=1$ and $p_{\fkg}^{\min}=r^\vee$, which happens only for $B_{2k},C_r,E_8,F_4,G_2$.

 \begin{table}[H]
\centering
\renewcommand{\arraystretch}{1.45}
\setlength{\tabcolsep}{12pt}
\begin{tabular}{@{}cccccccccc@{}}
\toprule
$\fkg$ & $A_r$ & $B_r$ & $C_r$ & $D_r$ & $E_6$ & $E_7$ & $E_8$ & $F_4$ & $G_2$\\
\midrule
$ {r^\vee }$ & $1$ & $2$ & $2$ & $1$ & $1$ & $1$ & $1$ & $2$ & $3$\\
$p_{\fkg}^{\min}$ & $r+1$ & $\nu_r$ & $2$ & $\nu_r$ & $3$ & $2$ & $1$ & $2$ & $3$\\
\bottomrule
\end{tabular}
\caption{Minimal weight-lattice multipliers $p_{\fkg}^{\min}$, where $\nu_r=2$ for even $r$ and $\nu_r=4$ for odd $r$ (with $r\ge 2$ for $B_r,C_r$ and $r\ge 4$ for $D_r$). The second row gives the lacing number of each simple Lie algebra. Note that we have the identifications $B_1\simeq C_1\simeq A_1$, $B_2\simeq C_2$, and $D_3\simeq A_3$ at low ranks.}
\label{tab:p0-table}
\end{table}

Under the condition~\eqref{eq:doublet-p}, the rescaled weight lattice $L_{\fkg,p}=\sqrt{p}\,P$ is integral; the associated lattice vertex algebra $V_{\sqrt{p}P}$ is a vertex operator algebra when $L_{\fkg,p}$ is even and a vertex operator superalgebra when $L_{\fkg,p}$ is odd.

Now we consider $r$ chiral free bosons with OPE
\be
  \phi_i(z)\phi_j(w) \sim \delta_{ij}\log(z-w) \qquad (1\le i,j\le r),
\ee
with background charge $\cQ$ and stress tensor given by
\be\label{eq:bg-charge}
  \cQ = \sqrt{p}\,\rho - \frac{\rho^\vee}{\sqrt{p}}, \qquad
  T = \frac{1}{2}{:}(\partial\phi,\partial\phi){:} + (\cQ,\partial^2\phi).
\ee

Each vertex operator $\mathcal{V}_\gamma(z)={:}e^{(\gamma,\phi(z))}{:}$ is primary of conformal weight
\be\label{eq:doublet-free-weight}
  h(\mathcal{V}_\gamma) = \frac{1}{2}(\gamma,\gamma) - (\cQ,\gamma).
\ee

For each simple root $\alpha_i$ ($1\le i\le r$), define the short and long screening operators
\be\label{eq:screenings}
  S_i = \operatorname{Res}_{z=0}\mathcal{V}_{-\alpha_i^\vee/\sqrt{p}}(z), \qquad
  Q_i = \operatorname{Res}_{z=0}\mathcal{V}_{\sqrt{p}\,\alpha_i}(z).
\ee

Using $(\alpha_i^\vee,\alpha_i^\vee)=2\ell_{\alpha_i}$, $(\alpha_i,\alpha_i)=2/\ell_{\alpha_i}$, and $(\rho,\alpha_i^\vee)=(\rho^\vee,\alpha_i)=1$ together with \eqref{eq:doublet-free-weight}, one can verify that both screening currents have conformal weight $1$. Since $(-\alpha_i^\vee/\sqrt{p},\,\sqrt{p}\,\lambda)=-(\alpha_i^\vee,\lambda)\in\bZ$ for all $\lambda\in P$, $\mathcal{V}_{-\alpha_i^\vee/\sqrt{p}}(z)$ has single-valued OPEs with $V_{\sqrt{p}P}$, so $S_i\colon V_{\sqrt{p}P}\to V_{\sqrt{p}P-\alpha_i^\vee/\sqrt{p}}$ is well defined, whereas $Q_i$ acts internally on $V_{\sqrt{p}P}$. \footnote{Note that we have $V_{\sqrt{p}P}\cong V_{\sqrt{p}P+\sqrt{p}\alpha_i}$ because $ \sqrt{p}P=\sqrt{p}P + \sqrt{p}\alpha_i $, which follows from $ \alpha_i \in Q \subset P$.}

Following the construction in \cite{sugimoto2021feigintipuninconjecture,Sugimoto_2022}, we define the following algebra as the joint kernel of the short screening operators:
\be\label{eq:general-VOA}
  \cA(\fkg,p) \equiv \scW_{\sqrt{p}P} := \bigcap_{i=1}^r \ker S_i \;\subset\; V_{\sqrt{p}P}.
\ee

The resulting vertex (super)algebra $\scW_{\sqrt{p}P}$ is the weight-lattice extension of the higher-rank triplet $W$-algebra $\scW_{\sqrt{p}\,Q(\fkg)}$. 

For $\fkg=A_1$, this reduces to the familiar doublet algebra $\cA(p)$. Following the terminology  in ~\cite{Jiang:2026xmq}, we will refer to $ \cA(\fkg,p)$ as the higher-rank doublet algebra.

For $p>r^\vee$, a sufficient condition for simplicity of $\cA(\fkg,p)$ is~\cite[Cor.~3.4]{sugimoto2026liealgebraicpatternlogarithmic}
\be\label{eq:doublet-range}
  \frac{p}{r^\vee} \ge h^\vee_{{}^L\fkg} - 1,
\ee
where $h^\vee_{{}^L\fkg}$ is the dual Coxeter number of ${}^L\fkg$. However, this may not be a necessary condition for simplicity.

\subsection{Central charge}

From the self-OPE of the stress tensor in \eqref{eq:bg-charge}, we can compute the central charge of $\cA(\fkg,p)$
\beqn
  c_{\cA(\fkg,p)}
  &=& r - 12\|\cQ\|^2
   = r - 12p(\rho,\rho) + 24(\rho,\rho^\vee) - \frac{12}{p}(\rho^\vee,\rho^\vee) \label{Agpcharge}\\
  &=& r\bigl(h_{\fkg} + 1 - h^\vee_{\fkg} p\bigr)
     \left(h_{\fkg} + 1 - \frac{r^\vee h^\vee_{{}^L\fkg}}{p}\right), \label{eq:central-universal}
\eeqn
where $h_{\fkg}$ is the Coxeter number of $\fkg$. To get the last line \eqref{eq:central-universal}, we used $\dim\fkg = r(h_{\fkg}+1)$, the Freudenthal--de~Vries strange formula for $\fkg$ and ${}^L\fkg$
\be\label{eq:doublet-strange}
  12(\rho,\rho) = h^\vee_{\fkg}\dim\fkg, \qquad
  12(\rho^\vee,\rho^\vee) = r^\vee h^\vee_{{}^L\fkg}\dim\fkg,
\ee
and the positive-root height identity~\cite[Eq.~(2.7)]{BurnsSuter}
\be\label{eq:doublet-height}
  24(\rho,\rho^\vee)
  = 12\sum_{\alpha\in\Delta_+}(\rho^\vee,\alpha)
  = r\big[h_{\fkg}(h_{\fkg}+2) + r^\vee h^\vee_{\fkg}h^\vee_{{}^L\fkg}\big].
\ee

Introducing the duality-symmetric combination
\be\label{eq:doublet-U}
  U_p = r\,\frac{(p-1)(p-r^\vee)}{p}
      = r\left(p + \frac{r^\vee}{p} - 1 - r^\vee\right),
  \qquad U_{r^\vee/p} = U_p ,
\ee
and substituting the Coxeter data of each simple Lie algebra into~\eqref{eq:central-universal}, we obtain
\be\label{eq:doublet-central-cases}
  c_{\cA(\fkg,p)} =
  \begin{cases}
    r - h_{\fkg}(h_{\fkg}+1)U_p, & A_r,D_r,E_{6,7,8},\\[4pt]
    -2r - (2r+1)\big[(r+1)U_p + r(r-2)(p-1)\big], & B_r,\\[4pt]
    -2r - (2r+1)\big[(r+1)U_p + r(r-2)(\tfrac{2}{p}-1)\big], & C_r,\\[4pt]
    -80 - 117U_p, & F_4,\\[3pt]
    -30 - 28U_p, & G_2.
  \end{cases}
\ee

\subsection{Multiplet conformal weights}

For each dominant integral weight $\lambda\in P_+$, consider the vertex operator $O_\lambda = \mathcal{V}_{-\sqrt{p}\,\lambda}$. Up to a constant cocycle sign, its OPE with the $i$-th short screening current is
\be\label{eq:doublet-screen-ope}
  \mathcal{V}_{-\alpha_i^\vee/\sqrt{p}}(z)\,O_\lambda(w)
  = (z-w)^{(\lambda,\alpha_i^\vee)}
    \Big[\mathcal{V}_{-\sqrt{p}\,\lambda-\alpha_i^\vee/\sqrt{p}}(w) + O(z-w)\Big].
\ee

Because $(\lambda,\alpha_i^\vee)\in\bZ_{\ge 0}$, this OPE has no pole at $z=w$, so $S_i O_\lambda = 0$ for all $1\le i\le r$ and $O_\lambda\in\cA(\fkg,p)$. By~\eqref{eq:doublet-free-weight}, $O_\lambda$ has conformal weight
\be\label{eq:multiplet-weight}
  h_p(\lambda) := h(O_\lambda)
  = \frac{p}{2}(\lambda,\lambda) + p(\lambda,\rho) - (\lambda,\rho^\vee),
\ee
which is the minimal conformal weight in the Fock sector of momentum $-\sqrt{p}\,\lambda$. When $p>r^\vee$, any horizontal raising operator of $G$ commutes with $L_0$ and shifts the horizontal weight $\lambda\mapsto\lambda+\alpha_i$, whereas the long screening $Q_i$ in \eqref{eq:screenings} lowers it to $\lambda-\alpha_i$. Since $h_p(\lambda+\alpha_i)-h_p(\lambda) = p(\lambda,\alpha_i)+2p/\ell_{\alpha_i}-1 > 0$, no state of weight $\lambda+\alpha_i$ exists at conformal weight $h_p(\lambda)$, so $O_\lambda$ is a highest-weight vector under $G$.

Every state in the $G$-multiplet generated from $O_\lambda$ shares the $\bZ_2$ fermion parity
\be\label{eq:parity}
  (-1)^F O_\lambda = \epsilon_p(\lambda)O_\lambda, \qquad
  \epsilon_p(\lambda) := (-1)^{p(\lambda,\lambda)}.
\ee

Since $p(x+y,x+y)-p(x,x)-p(y,y)=2p(x,y)\in 2\bZ$ for $x,y\in P$, the map $\epsilon_p\colon P\to\{\pm 1\}$ is a group homomorphism. Moreover, $p(\alpha,\alpha)=2p/\ell_\alpha\in 2\bZ$ for every root $\alpha$, so $\epsilon_p$ is trivial on $Q$, constant on each $P/Q$ coset, and identically $+1$ whenever $\sqrt{p}\,P$ is even.

\subsection{Supercharacter formula}

\label{subsec:doublet-char}

For $p>r^\vee$ subject to \eqref{eq:doublet-range}, $\cA(\fkg,p)$ decomposes under $G\times\cA(\fkg,p)^G$ as~\cite[Theorem~3.2 and~4.3]{sugimoto2026liealgebraicpatternlogarithmic}
\be\label{eq:doublet-decomposition}
  \cA(\fkg,p) = \bigoplus_{\lambda\in P_+} V_\lambda \otimes \mathcal{M}_\lambda, \qquad
  \mathcal{M}_0 = \cA(\fkg,p)^G \simeq \mathcal{W}_k(\fkg), \qquad
  k + h^\vee_{\fkg} = \frac{1}{p},
\ee
where $V_\lambda$ is the finite-dimensional irreducible $G$-representation of highest weight $\lambda$, $\mathcal{W}_k(\fkg)$ is the simple principal $\mathcal{W}$-algebra at level $k$ (which coincides with the universal algebra $\mathcal{W}^k(\fkg)$ in this range), and each $\mathcal{M}_\lambda$ is a simple $\mathcal{W}_k(\fkg)$-module. The decomposition \eqref{eq:doublet-decomposition} is very useful as it allows us to compute the character of the higher-rank doublet algebra.

The module character of the principal $\cW$-algebra is given by \cite[Cor.~3.3]{sugimoto2026liealgebraicpatternlogarithmic}:
\beqn
  \operatorname{Tr}_{\mathcal{M}_\lambda} q^{L_0}
  &=& \frac{1}{(q;q)_\infty^r} \sum_{w\in W}\det(w)\,q^{h_p(w(\lambda+\rho)-\rho)} \nonumber\\
  &=& \frac{q^{h_p(\lambda)}}{(q;q)_\infty^r}
     \prod_{\alpha\in\Delta_+}\left(1 - q^{(\lambda+\rho,\alpha^\vee)}\right),
  \label{eq:doublet-mult-char}
\eeqn
where $h_p$ is given in \eqref{eq:multiplet-weight}, quadratically extended from $P_+$ to all of $P$, and the second line of~\eqref{eq:doublet-mult-char} follows from $W$-invariance of the inner product together with the Weyl denominator identity for the {coroot} system $\Delta^\vee$ with $u=\lambda+\rho$:
\be\label{eq:doublet-denominator}
  \sum_{w\in W}\det(w)\,q^{-(wu,\rho^\vee)}
  = q^{-(u,\rho^\vee)} \prod_{\alpha\in\Delta_+}\left(1 - q^{(u,\alpha^\vee)}\right).
\ee

Based on the decomposition \eqref{eq:doublet-decomposition}, summing over all $\lambda\in P_+$ weighted by the parity~\eqref{eq:parity} yields the vacuum supercharacter \cite{sugimoto2026liealgebraicpatternlogarithmic}:~\footnote{More generally, replacing $\epsilon_p(\lambda)\dim V_\lambda$ by the character $\chi_\lambda(X)$ for $X\in G$ computes $\operatorname{Tr}_{\cA(\fkg,p)}(X q^{L_0})$. Setting $X=1$ gives the ordinary character, whereas setting $X=X_F=e^{2\pi i\eta_p}$ (with $\eta_p$ defined in~\eqref{eq:eta-def} below) reproduces the supercharacter because $X_F$ lies in the center of $G$ and acts on $V_\lambda$ by the scalar $\epsilon_p(\lambda)$.}
\be\label{eq:character-trace}
  \chi_{\cA(\fkg,p)}(q) = \operatorname{STr}_{\cA(\fkg,p)} q^{L_0} ,
\ee
where
\be\label{eq:character-general}
  \chi_{\cA(\fkg,p)}(q)
  \equiv \frac{1}{(q;q)_\infty^r}
    \sum_{\lambda\in P_+} \epsilon_p(\lambda)\,\dim V_\lambda\,
    q^{h_p(\lambda)}
    \prod_{\alpha\in\Delta_+}\left(1 - q^{(\lambda+\rho,\alpha^\vee)}\right),
\ee
with
\be\label{eq:weyl-discriminant}
  \epsilon_p(\lambda) = (-1)^{p(\lambda,\lambda)}, \qquad
  \dim V_\lambda = \frac{\ssD_{\fkg}(\lambda+\rho)}{\ssD_{\fkg}(\rho)}, \qquad
  \ssD_{\fkg}(x) := \prod_{\alpha\in\Delta_+}(x,\alpha^\vee).
\ee

We can unfold \eqref{eq:character-general} into a sum over the entire weight lattice $P$. For this purpose, we substitute the first line of~\eqref{eq:doublet-mult-char} and set $x = w(\lambda+\rho)$. Since $\ssD_{\fkg}(x)=\det(w)\ssD_{\fkg}(\lambda+\rho)$ and $\epsilon_p$ is $W$-invariant and $Q$-periodic, we have $\epsilon_p(\lambda)=\epsilon_p(x-\rho)=\epsilon_p(\rho)\epsilon_p(x)$. Since every regular weight $x\in P$ lies in a unique Weyl chamber, and $\ssD_{\fkg}(x)=0$ on all Weyl walls, we obtain the two equivalent weight lattice-sum forms for the supercharacter
\beqn
  \chi_{\cA(\fkg,p)}(q)
  &=& \frac{1}{\ssD_{\fkg}(\rho)\,(q;q)_\infty^r}
     \sum_{x\in P}\epsilon_p(x-\rho)\,\ssD_{\fkg}(x)\,
     q^{\frac{p}{2}[(x,x)-(\rho,\rho)]-(x-\rho,\rho^\vee)} \label{eq:unfolded-general2}
  \\ &=& \frac{\epsilon_p(\rho)\,q^{-\phi_{\fkg,p}}}{\ssD_{\fkg}(\rho)\,(q;q)_\infty^r}
     \sum_{x\in P}\epsilon_p(x)\,\ssD_{\fkg}(x)\,q^{\frac{p}{2}(x,x)-(x,\rho^\vee)} ,\label{eq:unfolded-general}
\eeqn
where
\be\label{phigs2}
  \phi_{\fkg,p} := \frac{p}{2}(\rho,\rho) - (\rho,\rho^\vee),
\ee
and $ h_p(\lambda) = \frac{p}{2}(u,u) - (u,\rho^\vee) - \phi_{\fkg,p}$ for $u=\lambda+\rho$.

Finally, it is worth mentioning the  range of validity  of the character formula \eqref{eq:character-general} above. It was derived under the conditions $p>r^\vee$ and \eqref{eq:doublet-range}. Nevertheless, we will use $\chi_{\cA(\fkg,p)}(q)$ to denote the $q$-series on the right-hand side of~\eqref{eq:character-general}, which is well defined for every $p\in p_{\fkg}^{\min}\bZ_{>0}$. Identifying it with $\operatorname{STr}_{\cA(\fkg,p)} q^{L_0}$ on the kernel~\eqref{eq:general-VOA} requires an independent argument for more general $(\fkg, p)$.

We conjecture that for all $p>r^\vee$ and $p\in p_{\fkg}^{\min}\bZ_{>0}$, the $q$-series $\chi_{\cA(\fkg,p)}(q)$ defined above indeed gives the supercharacter of the VOA constructed by screening kernels in \eqref{eq:general-VOA}. We have verified this numerically in many examples by enumerating the states in the kernel and comparing with the $q$-series formula above. In the rest of this work, we will assume this conjecture and   the character formula $\chi_{\cA(\fkg,p)}(q)$ hold  for $p>r^\vee$ and $p\in p_{\fkg}^{\min}\bZ_{>0}$. We leave a detailed study or proof of this conjecture to the future.

However, for the cases tested at $p=r^\vee$ with admissible $\fkg$, we find that direct enumeration of states in the screening kernel disagrees with the $q$-series formula $\chi_{\cA(\fkg,p)}(q)$ in~\eqref{eq:character-general}.~\footnote{For example, for $\fkg=B_2,p=2$, we get $1-2q+\cdots$ from the kernel and $1-4q+\cdots$ from \eqref{eq:character-general}. }  In this boundary case, we also  observe the following identity of formal series for $\chi_{\cA(\fkg,p)}(q)$
\be\label{chiglong}
\chi_{\cA(\fkg,p)}(q)= \chi_{\cA(\fkg_\text{long},p)}(q),\qquad p=r^\vee,
\ee
where $\mathfrak g_{\rm long}$ is the semisimple Lie subalgebra generated by the long roots of $\mathfrak g$. More explicitly, the map $\fkg \to \fkg_\text{long}$ is $B_{2k} \to D_{2k}, C_r \to A_1^r, F_4 \to D_4, G_2 \to A_2, E_8\to E_8$.

\subsection{High-temperature limit of the character}\label{HighTans}

We now set $q=e^{-\beta}$ and would like to determine the high-temperature asymptotics of the series $\chi_{\cA(\fkg,p)}(e^{-\beta})$ in the limit $\beta\to 0^+$. For the simply laced case, the analysis has been discussed in detail in \cite{Jiang:2026xmq}. We will therefore be brief in the following non-simply-laced generalization.

First we note that the homomorphism $\epsilon_p\colon P\to\{\pm 1\}$ can be written linearly as
\beqn
  \epsilon_p(x) &=& e^{2\pi i(\eta_p,x)} \qquad (x\in P), \label{etapsf}\\
  \eta_p &=& \frac{p}{2}\sum_{i=1}^r (\omega_i,\omega_i)\alpha_i^\vee \pmod{Q^\vee}, \label{eq:eta-def}
\eeqn
where $\omega_i$ are fundamental weights, and $\eta_p\in P^\vee$ satisfies $2\eta_p\in Q^\vee$. Define the shifted coroot coset
\be\label{eq:shifted-dual}
  \Gamma_p = Q^\vee - \eta_p,
\ee
and let $\mu\in\Gamma_p$ be a vector of minimal norm in $\Gamma_p$:
\be\label{eq:minimal-shell}
  \|\mu\|^2 = (\mu,\mu) = \min_{y\in\Gamma_p}(y,y), \qquad
  W_p := \{y\in\Gamma_p \mid (y,y)=\|\mu\|^2\} = W\mu.
\ee

Choosing $\mu$ dominant, minimality $\|\mu\|^2\le\|\mu-\alpha^\vee\|^2$ implies $(\mu,\alpha)\in\{0,1\}$ for every $\alpha\in\Delta_+$, so $\mu$ is either $0$ or a minuscule fundamental coweight; it is unique because the affine Weyl orbit $\Gamma_p$ intersects the closed fundamental alcove in a single point.

Following~\cite{Jiang:2026xmq}, we apply Poisson summation to~\eqref{eq:unfolded-general}. Because $\ssD_{\fkg}$ is harmonic, its Gaussian Fourier transform evaluates $\ssD_{\fkg}$ directly at the shifted saddle point. Combining $(q;q)_\infty^{-r}=e^{-\beta r/24}\eta(\tau)^{-r}=e^{-\beta r/24}(\beta/(2\pi))^{r/2}\eta(2\pi i/\beta)^{-r}$ (where $\tau=i\beta/(2\pi)$ and $\eta$ is the Dedekind eta function) with $q^{-\phi_{\fkg,p}}$ and the saddle-point exponent $e^{\beta(\rho^\vee,\rho^\vee)/(2p)}$ reproduces $e^{-\beta c_{\cA(\fkg,p)}/24}$ via~\eqref{Agpcharge}, giving the exact dual expansion
\be\label{eq:doublet-poisson}
  \chi_{\cA(\fkg,p)}(e^{-\beta})
  = \frac{\epsilon_p(\rho)\,e^{-\beta c_{\cA(\fkg,p)}/24}}
         {\operatorname{vol}(P)\,p^{\dim\fkg/2}\,\ssD_{\fkg}(\rho)\,\eta(2\pi i/\beta)^r}
    \sum_{y\in\Gamma_p} e^{-\frac{2\pi^2}{p\beta}(y,y) - \frac{2\pi i}{p}(y,\rho^\vee)}
    \ssD_{\fkg}\!\left(\rho^\vee - \frac{2\pi i}{\beta}y\right),
\ee
where $\operatorname{vol}(P)=\sqrt{\det_{i,j}(\omega_i,\omega_j)}$ is the covolume of $P$.

As $\beta\to 0^+$, $\eta(2\pi i/\beta)^{-r}\sim e^{\pi^2 r/(6\beta)}$, and the minimal shell $W_p=W\mu$ dominates~\eqref{eq:doublet-poisson} provided its finite orbit sum does not vanish identically. To extract the leading power of $z = -2\pi i/\beta$, set
\be\label{eq:Bmu-doublet}
  B_\mu = \{\alpha\in\Delta_+ \mid (\mu,\alpha)=1\}.
\ee

Grouping the coroot Weyl denominator identity~\eqref{eq:doublet-denominator} by the stabilizer of $\mu$ fixes the coefficient of $z^{|B_\mu|}$ in the orbit sum:%
\footnote{Specifically, set $q=e^{-1}$ and $u=t\mu+x\rho^\vee$ in~\eqref{eq:doublet-denominator}, group $W$ into cosets of the stabilizer $W_\mu$, apply the Weyl denominator identity to the root subsystem orthogonal to $\mu$, and extract the coefficient of $x^{|\Delta_+|-|B_\mu|}$. Multiplying by $(\prod_{\alpha\in B_\mu}\ell_\alpha)/\ssD_{\fkg}(\rho^\vee)$ yields~\eqref{eq:doublet-orbit}: for $y=w\mu$, the roots in $wB_\mu$ contribute the $|B_\mu|$ factors linear in $z$, while perpendicular roots supply the constant factors. Setting $t=-2\pi i/p$ and $z=-2\pi i/\beta$, the overall phase cancels $\epsilon_p(\rho)=e^{2\pi i(\mu,\rho)}=(-1)^{|B_\mu|}$.}
\be\label{eq:doublet-orbit}
  \text{coef}_{z^{|B_\mu|}}\sum_{y\in W\mu} e^{t(y,\rho^\vee)}\frac{\ssD_{\fkg}(\rho^\vee+zy)}{\ssD_{\fkg}(\rho^\vee)}
  = \prod_{\alpha\in B_\mu}\frac{2\sinh(t\ell_\alpha/2)}{(\rho^\vee,\alpha)}.
\ee

Whenever $\sin(\pi\ell_\alpha/p)\ne 0$ for all $\alpha\in B_\mu$, evaluating~\eqref{eq:doublet-orbit} at $t=-2\pi i/p$ and $z=-2\pi i/\beta$ gives
\begingroup
\small
\beqn
  \chi_{\cA(\fkg,p)}(e^{-\beta})
  &\sim& \frac{\epsilon_p(\rho)}{\operatorname{vol}(P)\,p^{\dim\fkg/2}\,\ssD_{\fkg}(\rho)}
        \exp\!\left[\frac{\pi^2}{6\beta}\left(r-\frac{12}{p}\|\mu\|^2\right)\right]
        \sum_{y\in W\mu} e^{-\frac{2\pi i}{p}(y,\rho^\vee)}
        \ssD_{\fkg}\!\left(\rho^\vee - \frac{2\pi i}{\beta}y\right) \nonumber\\
  &\sim& \frac{\ssD_{\fkg}(\rho^\vee)\,\beta^{-|B_\mu|}}
             {\operatorname{vol}(P)\,p^{\dim\fkg/2}\,\ssD_{\fkg}(\rho)}
        \exp\!\left[\frac{\pi^2}{6\beta}\left(r-\frac{12}{p}\|\mu\|^2\right)\right]
        \prod_{\alpha\in B_\mu}\frac{4\pi\sin(\pi\ell_\alpha/p)}{(\rho^\vee,\alpha)}.
  \label{eq:doublet-poisson-leading}
\eeqn
\endgroup
As a result, the high-temperature asymptotics take the Cardy-like form
\be\label{eq:doublet-cardy}
  \chi_{\cA(\fkg,p)}(e^{-\beta})
  \sim C_{\fkg,p}\,\beta^{-M}\exp\!\left(\frac{\pi^2}{6\beta}\ceff\right) \qquad (\beta\to 0^+),
\ee
with effective central charge
\be\label{cefffs}
  \ceff = r - \frac{12\|\mu\|^2}{p},
\ee
and, whenever $\ell_\alpha<p$ for every $\alpha\in B_\mu$ (in particular, for all $p>r^\vee$),
\beqn
  M &=& |B_\mu|, \label{eq:doublet-eff}\\
  C_{\fkg,p} &=& \frac{\ssD_{\fkg}(\rho^\vee)}{\operatorname{vol}(P)\,p^{\dim\fkg/2}\,\ssD_{\fkg}(\rho)}
                \prod_{\alpha\in B_\mu}\frac{4\pi\sin(\pi\ell_\alpha/p)}{(\rho^\vee,\alpha)}
     \\&=&\sqrt{|P/Q|}
 \left(\prod_{i=1}^r\frac{\ell_{\alpha_i}}{p}\right)^{
 \frac{h_{\fkg}+1}{2}}
 \prod_{\alpha\in B_\mu}
 \frac{4\pi\sin(\pi\ell_\alpha/p)}{(\rho^\vee,\alpha)},
  \label{eq:doublet-C}
\eeqn
where we used the identities $\dim\fkg=r(h_{\fkg}+1)$ and
\be\label{eq:doublet-volume}
 \operatorname{vol}(P)^{-2}
 =|P/Q|\prod_{i=1}^r\ell_{\alpha_i},
 \qquad
 \frac{\ssD_{\fkg}(\rho^\vee)}{\ssD_{\fkg}(\rho)}
 =\prod_{\alpha\in\Delta_+}\ell_\alpha
 =\left(\prod_{i=1}^r\ell_{\alpha_i}\right)^{h_{\fkg}/2}.
\ee

It remains to examine the boundary $p=r^\vee$, where $\sin(\pi\ell_\alpha/p)=0$ if $B_\mu$ contains a short root ($\ell_\alpha=r^\vee=p$). For $(E_8,1)$, $(F_4,2)$, and $(G_2,3)$, $P=Q$ forces $\eta_p=0$ and $\mu=0$, so $B_\mu=\varnothing$, $\ceff=r$, and $M=0$ without vanishing factors. The remaining $p=r^\vee$ cases are $B_r$ (even $r$) and $C_r$ at $p=2$. For $B_{4k}$, one again has $\mu=0$ and $M=0$. By contrast, $B_{4k+2}$ and $C_r$ at $p=2$ have $\mu\ne 0$, and $B_\mu$ contains $1$ and $r(r-1)/2$ short roots, respectively. Retaining the highest nonvanishing power of $z$ in the orbit sum replaces~\eqref{eq:doublet-eff}--\eqref{eq:doublet-C} in these two cases by
\beqn
  M &=& M^{\text{long}}_{\fkg,p} := |B_\mu^{\text{long}}|, \qquad
  B_\mu^{\text{long}} = \{\alpha\in B_\mu \mid \ell_\alpha < p\}, \qquad
  \rho^\vee_{\text{long}} = \frac{1}{2}\sum_{\substack{\alpha\in\Delta_+ \\ \ell_\alpha < p}}\alpha^\vee,
  \label{eq:doublet-M-long}\\
  C_{\fkg,p} &=& C^{\text{long}}_{\fkg,p}
  := \frac{\ssD_{\fkg}(\rho^\vee)}{\operatorname{vol}(P)\,p^{\dim\fkg/2}\,\ssD_{\fkg}(\rho)}
     \prod_{\alpha\in B_\mu^{\text{long}}}\frac{4\pi\sin(\pi\ell_\alpha/p)}{(\rho^\vee_{\text{long}},\alpha)},
  \label{eq:doublet-C-long}
\eeqn
 More explicitly, we have
 \be\label{eq:doublet-C-long-explicit}
 \left(C^{\text{long}}_{\fkg,2},M^{\text{long}}_{\fkg,2}\right)
 =
 \begin{cases}
 \displaystyle
 \left(
 \frac{2^{2-r(2r-1)/2}(4\pi)^{2r-2}}{(2r-2)!},
 \,2r-2
 \right),
 & \fkg=B_r,\quad r=4k+2,\\[10pt]
 \big((2\pi)^r,\,r\big),
 & \fkg=C_r.
 \end{cases}
\ee
 Alternatively, one can also derive them using the relation in \eqref{chiglong}.

\begin{samepage}

We summarize $c_{\cA(\fkg,p)}$, $\ceff$, $M$, and $C_{\fkg,p}$ for all simple Lie algebras in Table~\ref{ADEasym} in terms of
\be\label{eq:doublet-XY}
  U_p = r\,\frac{(p-1)(p-r^\vee)}{p}, \qquad
  X_p = 4\pi\sin(\pi/p), \qquad
  Y_p = 4\pi\sin(2\pi/p).
\ee
\end{samepage}

\begin{table}[H]
\centering
\begingroup
\small
\renewcommand{\arraystretch}{1.45}
\setlength{\tabcolsep}{5.75pt}
\resizebox{\linewidth}{!}{%
\begin{tabular}{@{}lccccc@{}}
\toprule
$\fkg$ & $p$ & $c_{\cA(\fkg,p)}$ & $\ceff$ & $M$ & $C_{\fkg,p}$ \\
\midrule
\addlinespace[2pt]
$A_{n-1}$ & $n\gcd(n,2)\bZ$ &
$n-1-n(n+1)U_p$ & $n-1$ & $0$ &
$\displaystyle\frac{\sqrt{n}}{p^{(n^2-1)/2}}$ \\
\addlinespace[4.5pt]
$B_r$ & $\displaystyle\frac{8\bZ}{\gcd(r,4)}$ &
$\begin{gathered}-2r-(2r+1)\big[(r+1)U_p\\
 {}+r(r-2)(p-1)\big]\end{gathered}$ & $r$ & $0$ &
$\displaystyle\frac{2^{r+1}}{p^{r(2r+1)/2}}$ \\
\addlinespace[4.5pt]
$C_r$ & $4\bZ$ &
$\begin{gathered}-2r-(2r+1)\big[(r+1)U_p\\
 {}+r(r-2)(\tfrac{2}{p}-1)\big]\end{gathered}$ & $r$ & $0$ &
$\displaystyle\frac{2^{r(2r-1)/2}}{p^{r(2r+1)/2}}$ \\
\addlinespace[4.5pt]
$D_r$ & $\displaystyle\frac{8\bZ}{\gcd(r,4)}$ &
$r-2(r-1)(2r-1)U_p$ & $r$ & $0$ &
$\displaystyle\frac{2}{p^{r(2r-1)/2}}$ \\
\addlinespace[4.5pt]
$E_6$ & $3\bZ$ & $6-156U_p$ & $6$ & $0$ &
$\displaystyle\frac{\sqrt{3}}{p^{39}}$ \\
\addlinespace[4.5pt]
$E_7$ & $4\bZ$ & $7-342U_p$ & $7$ & $0$ &
$\displaystyle\frac{\sqrt{2}}{p^{133/2}}$ \\
\addlinespace[4.5pt]
$E_8$ & $\bZ$ & $8-930U_p$ & $8$ & $0$ &
$\displaystyle\frac{1}{p^{124}}$ \\
\addlinespace[4.5pt]
$F_4$ & $2\bZ$ & $-80-117U_p$ & $4$ & $0$ &
$\displaystyle\frac{2^{13}}{p^{26}}$ \\
\addlinespace[4.5pt]
$G_2$ & $3\bZ$ & $-30-28U_p$ & $2$ & $0$ &
$\displaystyle\frac{3^{7/2}}{p^7}$ \\
\addlinespace[2pt]
\midrule
\addlinespace[2pt]
$A_{n-1}$, $2\mid n$ & $n(2\bZ+1)$ &
$n-1-n(n+1)U_p$ &
$\displaystyle n-1-\frac{3n}{p}$ & $\displaystyle\frac{n^2}{4}$ &
$\displaystyle\frac{\sqrt{n}\,G(n/2+1)^2 X_p^{n^2/4}}{p^{(n^2-1)/2}\,G(n+1)}$ \\
\addlinespace[4.5pt]
$B_r$, $4\nmid r$ & $\begin{gathered}\frac{4(2\bZ+1)}{\gcd(r,4)}\\p>2\end{gathered}$ &
$\begin{gathered}-2r-(2r+1)\big[(r+1)U_p\\
 {}+r(r-2)(p-1)\big]\end{gathered}$ &
$\displaystyle r-\frac{12}{p}$ & $2r-1$ &
$\displaystyle\frac{2^{r+1}X_p^{2r-2}Y_p}{p^{r(2r+1)/2}(2r-1)!}$ \\
\addlinespace[4.5pt]
$C_r$ & $\begin{gathered}2(2\bZ+1)\\p>2\end{gathered}$ &
$\begin{gathered}-2r-(2r+1)\big[(r+1)U_p\\
 {}+r(r-2)(\tfrac{2}{p}-1)\big]\end{gathered}$ &
$\displaystyle r-\frac{6r}{p}$ & $\displaystyle\frac{r(r+1)}{2}$ &
$\displaystyle\frac{2^{r^2/2}X_p^r Y_p^{r(r-1)/2}}
 {p^{r(2r+1)/2}\prod_{j=1}^r(2j-1)!!}$ \\
\addlinespace[4.5pt]
$D_r$, $4\nmid r$ & $\displaystyle\frac{4(2\bZ+1)}{\gcd(r,4)}$ &
$r-2(r-1)(2r-1)U_p$ &
$\displaystyle r-\frac{12}{p}$ & $2r-2$ &
$\displaystyle\frac{2 X_p^{2r-2}}{p^{r(2r-1)/2}(r-1)(2r-3)!}$ \\
\addlinespace[4.5pt]
$E_7$ & $2(2\bZ+1)$ & $7-342U_p$ &
$\displaystyle 7-\frac{18}{p}$ & $27$ &
$\displaystyle\frac{8\sqrt{2}\,X_p^{27}}{3\,p^{133/2}\,13!\,17!}$ \\
\addlinespace[2pt]
\midrule
\addlinespace[2pt]
$B_{4k+2}$ & $2$ & $r^2(3-2r)$ & $r-6$ & $2r-2$ &
$\displaystyle\frac{2^{2-r(2r-1)/2}(4\pi)^{2r-2}}{(2r-2)!}$ \\
\addlinespace[4.5pt]
$C_r$ & $2$ & $-2r$ & $-2r$ & $r$ & $(2\pi)^r$ \\
\bottomrule
\end{tabular}}%
\par
\endgroup
\caption{Central charge and $\beta\to 0^+$ asymptotics $\chi_{\cA(\fkg,p)}(e^{-\beta})
  \sim C_{\fkg,p}\,\beta^{-M}\exp\!\left(\frac{\pi^2}{6\beta}\ceff\right)$ of the supercharacter series~\eqref{eq:character-general} for positive $ p \in p_{\fkg}^{\min} \bZ$. The top block has $\mu=0$ (even lattice $\sqrt{p}\,P$), the middle block has $\mu\ne 0$ with $p>r^\vee$, and the bottom two rows give the $p=r^\vee=2$ boundary cases via~\eqref{eq:doublet-M-long}--\eqref{eq:doublet-C-long}. Here $n=r+1$ in type $A_{n-1}$, $r=4k+2$ ($k\ge 0$) in $B_{4k+2}$, and $G(j+1)=\prod_{i=1}^{j-1}i!$ is the Barnes $G$-function.}
\label{ADEasym}
\end{table}

\section{SCFT/VOA correspondence between $(A_{2s}, D_{(2s+1)m+1})$ and $\cA(C_s, 4m+2)$}
\label{sec:scft-voa}


In the previous sections, we discussed extensively the $(A_{2s},D_N)$ AD theory and the higher-rank doublet algebra. Our goal is to argue that they are related under the SCFT/VOA correspondence. More precisely, we propose the following vertex operator superalgebra isomorphism
\be\label{CsVOA}
  \bV[\cT_{m,s}] \cong \cA(C_s, 4m+2),
\ee
where we use the notation $\bV[\cT]$ to denote the associated VOA   \cite{Beem:2013sza} of the 4d $\cN=2$ SCFT $\cT$.

We will justify this proposal by matching the central charges and checking the equality between the SCFT Schur index and the proposed VOA vacuum supercharacter series.

\subsection{Central charge}

Let us first evaluate the central charges. Following the proposal \eqref{CsVOA}, the VOA relevant here is the higher-rank doublet VOA $\cA(\fkg, p)$ with
\be
\fkg=C_s,\qquad p=4m+2.
\ee
  The corresponding central charge can be computed from \eqref{eq:central-universal} or~\eqref{eq:doublet-central-cases}, which gives
\be
  c_{\cA(C_s,4m+2)}
  = -\frac{2s\bigl[m(2s+1)+1\bigr]\bigl[4m(s+1)+1\bigr]}{2m+1},
\ee
where we used the Lie algebra data for $C_s$, including, for $s\ge 2$, $r^\vee=2$, $h_{C_s}=2s$, $h^\vee_{C_s}=s+1$, $h^\vee_{B_s}=2s-1$. For $s=1$, $C_1\simeq A_1$ has $r^\vee=1$ and $h^\vee=2$, giving the same formula.

We can also compute the effective central charge.
 Since $p=2(2m+1)>2$ for $m\ge 1$, $\cA(C_s,4m+2)$ lies in the middle-block odd-lattice $C_r$ row ($A_1$ row for $s=1$) of Table~\ref{ADEasym}, which gives the effective central charge
\be\label{eq:doublet-ad-ceff}
  c^\text{eff}_{\cA(C_s,4m+2)}
  = s - \frac{6s}{4m+2}
  = \frac{2s(m-1)}{2m+1}.
\ee

Comparing these values with the four-dimensional central charges in \eqref{accahrge}, we find that
\be\label{eq:doublet-ad-anomalies}
  c_{\cT_{m,s}} = -\frac{c_{\cA(C_s,4m+2)}}{12}, \qquad
  c_{\cT_{m,s}} - a_{\cT_{m,s}}
  = \frac{s( m-1)}{24(2m+1)}
  = \frac{  c^\text{eff}_{\cA(C_s,4m+2)}}{48}.
\ee
 They are thus in exact agreement with the expected 4d/2d relations $c_{\text{2d}}=-12c_{\text{4d}}$ and $\ceff=48(c_{\text{4d}}-a_{\text{4d}})$ in the SCFT/VOA correspondence \cite{Beem:2013sza,Beem:2017ooy}. This gives the first support for \eqref{CsVOA}.

\subsection{Character and index}

We now match the Schur index~\eqref{eq:sum22} of $\cT_{m,s}$ with the supercharacter series~\eqref{eq:character-general} of $\cA(C_s,4m+2)$ for all $m,s\ge 1$.

In an orthonormal basis $\{e_1,\dots,e_s\}$ with $(e_i,e_j)=\delta_{ij}$, the positive roots of $C_s$ are the long roots $\sqrt{2}\,e_i$ ($1\le i\le s$, $\alpha^\vee=\sqrt{2}\,e_i$) and the short roots $(e_i\pm e_j)/\sqrt{2}$ ($1\le i<j\le s$, $\alpha^\vee=\sqrt{2}(e_i\pm e_j)$).

The Weyl vector and its dual are
\be\label{rhorhov}
  \rho = \frac{1}{\sqrt{2}}\sum_{i=1}^s (s-i+1)e_i, \qquad
  \rho^\vee = \frac{1}{\sqrt{2}}\sum_{i=1}^s (2s-2i+1)e_i,
\ee
with coordinates
\be\label{eq:rhorhov-components}
  \rho_i = s-i+1, \qquad
  \rho_i^\vee = 2s-2i+1 = 2\rho_i - 1 .
\ee

The weight lattice $P(C_s)$ consists of all vectors $x=\frac{1}{\sqrt{2}}\sum_{i=1}^s x_i e_i$ with $(x_1,\dots,x_s)\in\bZ^s$, and the dominant cone is
\be
  P_+(C_s) = \left\{\frac{1}{\sqrt{2}}\sum_{i=1}^s \lambda_i e_i \;\middle|\;
             \lambda_1\ge\lambda_2\ge\cdots\ge\lambda_s\ge 0,\;\; \lambda_i\in\bZ\right\}.
\ee

With $d=2m+1$ and $p=4m+2=2d$, the multiplet conformal weight~\eqref{eq:multiplet-weight} for $\lambda\in P_+(C_s)$ reads
\be
  h_{s,m}(\lambda) \equiv h_p(\lambda)
  = (2m+1)(\lambda,\lambda) + (4m+2)(\lambda,\rho) - (\lambda,\rho^\vee)
  = d(\lambda,\lambda) + 2d(\lambda,\rho) - (\lambda,\rho^\vee).
\ee

Expanding $\lambda=\frac{1}{\sqrt{2}}\sum_{i=1}^s\lambda_i e_i$ gives $(\lambda,\lambda)=\frac{1}{2}\sum_{i=1}^s\lambda_i^2$. Then the fermion parity~\eqref{eq:parity} is
\be\label{epsilonlam}
  p(\lambda,\lambda) = d\sum_{i=1}^s \lambda_i^2 \equiv \sum_{i=1}^s \lambda_i \pmod{2}
  \quad\Longrightarrow\quad
  \epsilon_p(\lambda) = (-1)^{p(\lambda,\lambda)} = (-1)^{\sum_{i=1}^s\lambda_i},
\ee
where we used the fact that $d=p/2=2m+1$ is odd.

For any weight $x=\frac{1}{\sqrt{2}}\sum_{i=1}^s x_i e_i\in P(C_s)$, the coroot pairings $(x,\alpha^\vee)$ for $\alpha\in \Delta_+$ evaluate to $x_i$ on the long roots and $x_i\pm x_j$ on the short roots, so the Weyl polynomial~\eqref{eq:weyl-discriminant} is given by
\be\label{eq:C-Weyl-polynomial}
  \ssD_{C_s}(x)
  = \prod_{\al\in\Delta_+}(x,\al^\vee)
  = \prod_{\al\in\Delta_+}\frac{2(x,\al)}{(\al,\al)}
  = \prod_{i=1}^s x_i \prod_{1\le i<j\le s}(x_i^2-x_j^2),
\ee
and the Weyl dimension formula is
\be\label{eq:weyl-dimension}
  \dim V_\lambda = \frac{\ssD_{C_s}(\lambda+\rho)}{\ssD_{C_s}(\rho)}.
\ee

In dominant-weight form~\eqref{eq:character-general}, the supercharacter series is therefore
\be\label{eq:starting-character}
  \chi_{\cA(C_s,4m+2)}(q)
  = \frac{1}{(q;q)_\infty^s}
    \sum_{\lambda\in P_+(C_s)}
    \epsilon_p(\lambda)\,\dim V_\lambda\,
    q^{h_{s,m}(\lambda)}
    \prod_{\al\in\Delta_+(C_s)}\left(1 - q^{(\lambda+\rho,\al^\vee)}\right).
\ee

To write out the unfolded lattice sum~\eqref{eq:unfolded-general} explicitly, we note that the vacuum shift \eqref{phigs2} takes the form
\be
  \phi_{C_s,4m+2}
  = (2m+1)(\rho,\rho) - (\rho,\rho^\vee)
  = \frac{s(s+1)}{6}\bigl[m(2s+1) - s + 1\bigr],
\ee
where we have substituted
  $(\rho,\rho)=s(s+1)(2s+1)/12$ and $(\rho,\rho^\vee)=s(s+1)(4s-1)/12$ by using the explicit form in ~\eqref{rhorhov}. Using \eqref{epsilonlam}, we also have $\epsilon_p(\rho)=(-1)^{\sum_{i=1}^s\rho_i}=(-1)^{s(s+1)/2}$.

Meanwhile, evaluating the Weyl polynomial~\eqref{eq:C-Weyl-polynomial} at $\rho$ with coordinates $\rho_i=s-i+1$ gives
\be\label{eq:doublet-C-den}
  \ssD_{C_s}(\rho)
  = \prod_{i=1}^s i \prod_{1\le i<j\le s}(j^2-i^2)
   = \prod_{i=1}^s\left(i\prod_{j=1}^{i-1}(i-j)\prod_{j=1}^{i-1}(i+j)\right)
   = \prod_{j=1}^s (2j-1)!.
\ee
 Putting these results together, the supercharacter series \eqref{eq:unfolded-general} is given explicitly by
\beqn
  \chi_{\cA(C_s,4m+2)}(q)
  &=& \frac{(-1)^{s(s+1)/2}\,q^{-\phi_{C_s,4m+2}}}{(q;q)_\infty^s\,\prod_{j=1}^s(2j-1)!}
     \sum_{x\in P(C_s)} \epsilon_p(x)\,\ssD_{C_s}(x)\,q^{(2m+1)\|x\|^2 - (\rho^\vee,x)} \nonumber\\
  &=& \frac{(-1)^{s(s+1)/2}\,q^{-\frac{s(s+1)}{6}\bigl[m(2s+1) - s + 1\bigr] }}{(q;q)_\infty^s\,\prod_{j=1}^s(2j-1)!}
      \sum_{(x_1,\dots,x_s)\in\bZ^s} (-1)^{x_1+\cdots+x_s} \nonumber\\
  &&   \times
    \left(\prod_{i=1}^s x_i \prod_{1\le i<j\le s}(x_i^2-x_j^2)\right) q^{\frac{1}{2}\left[(2m+1)\sum_{i=1}^s x_i^2 - \sum_{i=1}^s(2s-2i+1)x_i\right]},  
  \label{eq:unfolded-character}\nonumber\\
\eeqn
 where $\|x\|^2=\frac{1}{2}\sum_{i=1}^s x_i^2$, and $(\rho^\vee,x)=\frac{1}{2}\sum_{i=1}^s(2s-2i+1)x_i$ for $x=\frac{1}{\sqrt{2}}\sum_{i=1}^s x_i e_i\in P(C_s)$.

The equivalence between the Schur index and the proposed supercharacter series   is immediate if we compare \eqref{eq:sum22} with the unfolded form~\eqref{eq:unfolded-general2}: identifying the integer coordinates $x_i=k_i$ and using $(x,y)=\tfrac{1}{2}\EV{x,y}$ together with $\rho_i^\vee=2\gamma_i$ gives term by term
\beqn
  \epsilon_p(x-\rho) &=& (-1)^{\sum_{i=1}^s (k_i-\rho_i)}, \nonumber\\
  \frac{p}{2}\big[(x,x)-(\rho,\rho)\big] - (x-\rho,\rho^\vee)
  &=& \frac{2m+1}{2}\big(\EV{k,k}-\EV{\rho,\rho}\big) - \EV{\gamma,k-\rho},
  \label{eq:doublet-schur-term}
\eeqn
which thus gives the equality
\be\label{eq:doublet-schur-index}
  \chi_{\cA(C_s,4m+2)}(q) = \mathcal{I}^S(q)
  \qquad \forall m,s\ge 1.
\ee
This   establishes an exact equality between the proposed vacuum supercharacter series of the VOA and the Schur index of the SCFT. The matching of an infinite amount of data thus provides strong support for the proposal \eqref{CsVOA}.

Note that for $s=1$, $C_1\simeq A_1$ and $\cA(C_1,4m+2)=\cA(4m+2)$, so \eqref{eq:doublet-range} holds for every $m\ge 1$. For $s\ge 2$, the sufficient condition~\eqref{eq:doublet-range} gives $m\ge s-1$, so for all $1\le s\le m+1$ the series $\chi_{\cA(C_s,4m+2)}(q)$ is rigorously the vacuum supercharacter of the simple doublet superalgebra~\eqref{eq:general-VOA}. For $s\ge m+2$, we conjecture that the formula \eqref{eq:character-general} still gives the supercharacter of the VOA, \footnote{We have verified this numerically in examples by enumerating the states in the screening kernel.} and \eqref{eq:doublet-schur-index} still  identifies the index with the screening kernel
supercharacter.

Below, we   present the supercharacter in the  $s=1,2$ case explicitly.
 For $s=1$, we hvae
\be
  \chi_{\cA(C_1,4m+2)}(q)=
{
 \frac{1}{(q;q)_\infty}
\sum_{r\in\bZ}
(-1)^{r-1}\, r\,
q^{\frac12 (r-1)\left[r+2m(r+1)\right]}.
}
\ee
For $s=2$, we hvae
\be
  \chi_{\cA(C_2,4m+2)}(q)=
{
 \frac{1}{6\,(q;q)_\infty^2}
\sum_{a,b\in\bZ}
(-1)^{a+b-1}\,ab(a^2-b^2)\,
q^{\frac{1}{2}[(2m+1)(a^2+b^2)-3a-b]-5m+1}.
}
\ee

 Following section \ref{HighTans}, the high-temperature asymptotics are
 \be\label{eq:Cs-high-T}
 \chi_{\cA(C_s,4m+2)}(e^{-\beta})
 \sim
 \frac{
 \sin^s\!\frac{\pi}{4m+2}\,
 \sin^{\binom{s}{2}}\!\frac{\pi}{2m+1}
 }{
 (2m+1)^{\frac{s(2s+1)}2}
 \displaystyle\prod_{j=1}^s(2j-1)!!
 }
 \left(\frac{2\pi}{\beta}\right)^{\binom{s+1}{2}}
 e^{\frac{\pi^2s(m-1)}{3(2m+1)\beta}}.
\ee


\section{Module character}\label{modchsdf}


In this section, we generalize the previous discussion about the vacuum character to the non-vacuum case.
We will propose closed-form expressions as   candidate characters for non-vacuum modules, encompassing both ordinary and logarithmic characters. We will test our proposal against MLDEs in several examples.

\subsection{Ordinary characters}

For $\beta\in P^\vee$ in the coweight lattice and $X\in G$, we introduce the candidate character series by generalizing \cite{Jiang:2026xmq}
\be\label{mc39:Fbetafm}
  \wh\sF_\beta^{(\fkg,p)}(q,X)
  = \frac{q^{-r/24}}{(q;q)_\infty^r}
    \sum_{\lambda\in P_+} \chi_\lambda(X)
    \sum_{w\in W}\det(w)\,q^{\frac{1}{2p}\|pu-w\beta\|^2}, \qquad
  u = \lambda+\rho,
\ee
where   $\chi_\lambda(X)=\operatorname{Tr}_{V_\lambda}(X)$ is the character of the finite-dimensional irreducible $G$-representation $V_\lambda$. While~\eqref{mc39:Fbetafm} defines auxiliary $q$-series for arbitrary $\beta\in P^\vee$, our primary labels lie in the  following set
\be\label{mc39:box}
  \cB = \left\{\beta\in\rho^\vee+Q^\vee \;\middle|\;
  1\le(\beta,\alpha_i^\vee)\le p,\quad 1\le i\le r\right\}, \qquad
  \beta_{\mathrm{vac}} = \rho^\vee.
\ee

Note that $\beta_{\mathrm{vac}}\in\cB$ because $1\le(\rho^\vee,\alpha_i^\vee)=\ell_{\alpha_i}\le r^\vee\le p$. Since $P^*=Q^\vee$, integrality of $p(P,P)$ is equivalent to $pP\subseteq Q^\vee$. Translating $\beta$ by $p\omega_j\in pP$  preserves $\rho^\vee+Q^\vee$ and shifts $(\beta,\alpha_i^\vee)$ by $p\,\delta_{ij}$, so $\cB$ contains a unique representative of each coset in $(\rho^\vee+Q^\vee)/pP$. Using $\operatorname{vol}(Q^\vee)=\operatorname{vol}(P)^{-1}$ and $\operatorname{vol}(P)^{-2}=|P/Q|\prod_{i=1}^r\ell_{\alpha_i}$, its cardinality is
\be\label{mc39:number}
  |\cB| = [Q^\vee : pP]
        = \frac{1}{|P/Q|}\prod_{i=1}^r\frac{p}{\ell_{\alpha_i}}.
\ee

For every $\beta\in\cB$, $\beta$ is strictly dominant ($(\beta,\alpha_i^\vee)\ge 1$) and $p\rho-\beta$ is dominant ($(p\rho-\beta,\alpha_i^\vee)=p-(\beta,\alpha_i^\vee)\ge 0$). Writing
\be\nonumber
  \|p(\lambda+\rho)-w\beta\|^2 - \|p\rho-\beta\|^2
  = p^2\|\lambda\|^2 + 2p(\lambda,p\rho-\beta) + 2p(\lambda+\rho,\beta-w\beta),
\ee
the first two terms on the RHS vanish simultaneously if and only if $\lambda=0$, and the last term vanishes if and only if $w=1$. Consequently, $(\lambda,w)=(0,1)$ is the unique contributor to the lowest power of $q$ in~\eqref{mc39:Fbetafm}, yielding a $G$-singlet ground state with  even  fermion parity.  Thus, for $\beta\in\cB$, \eqref{mc39:Fbetafm} admits an expansion of the following form
\be
  \wh\sF_\beta^{(\fkg,p)}(q,X)
  = q^{b_\beta}\left(1 + \sum_{n\ge 1} a_{n/2}(X)\,q^{n/2}\right),
\ee
with leading   exponent $b_\beta$ and associated conformal weight $h_\beta$ given by
\beqn
  b_\beta &=& \frac{\|p\rho-\beta\|^2}{2p} - \frac{r}{24}, \nonumber\\
  h_\beta &=& b_\beta + \frac{c_{\cA(\fkg,p)}}{24}
           = \frac{\|p\rho-\beta\|^2 - \|p\rho-\rho^\vee\|^2}{2p},
  \label{mc39:hw}
\eeqn
where $c_{\cA(\fkg,p)}=r-\frac{12}{p}\|p\rho-\rho^\vee\|^2$ is the   central charge of $\cA(\fkg,p)$ in~\eqref{eq:central-universal}.

We focus below on the central fermion-parity specialization $X=X_F$, where $\chi_\lambda(X_F)=\epsilon_p(\lambda)\dim V_\lambda$ with $\epsilon_p(\lambda)=(-1)^{p(\lambda,\lambda)}$. Using the Weyl dimension formula $\dim V_\lambda=\ssD_{\fkg}(\lambda+\rho)/\ssD_{\fkg}(\rho)$ with $\ssD_{\fkg}(x)=\prod_{\alpha\in\Delta_+}(x,\alpha^\vee)$, setting $x=w^{-1}(\lambda+\rho)$, and noting that $\ssD_{\fkg}$ vanishes on all Weyl walls while $\epsilon_p(\lambda)=\epsilon_p(\rho)\epsilon_p(x)$, the sum~\eqref{mc39:Fbetafm} unfolds for any $\beta\in P^\vee$ into a lattice sum over $P$:
\beqn
  \wh\chi_\beta(q)
  := \wh\sF_\beta^{(\fkg,p)}(q,X_F)
  &=& \frac{q^{-r/24}}{(q;q)_\infty^r}
     \sum_{\lambda\in P_+}\epsilon_p(\lambda)\,\dim V_\lambda
     \sum_{w\in W}\det(w)\,q^{\frac{1}{2p}\|p(\lambda+\rho)-w\beta\|^2} \nonumber\\
  &=& \frac{\epsilon_p(\rho)}{\eta(\tau)^r\,\ssD_{\fkg}(\rho)}
     \sum_{x\in P}\epsilon_p(x)\,\ssD_{\fkg}(x)\,q^{\frac{1}{2p}\|px-\beta\|^2},
  \label{chifsdfs2}
\eeqn
where $\eta(\tau)=q^{1/24}(q;q)_\infty$ with $q=e^{2\pi i\tau}$ is the Dedekind eta function. Note that for a generic fixed group element $X\in G$, the $|\cB|$ functions $\{\wh\sF_\beta^{(\fkg,p)}(q,X)\}_{\beta\in\cB}$ are expected to be linearly independent over $\bC$; specializing to $X=X_F$ may introduce linear relations among them.  

At the vacuum label $\beta=\beta_{\mathrm{vac}}=\rho^\vee$, \eqref{chifsdfs2} reproduces the reduced vacuum supercharacter series $\chi_{\cA(\fkg,p)}(q)$ of~\eqref{eq:unfolded-general} dressed by the standard modular prefactor:
\be
  \wh\chi_{\rho^\vee}(q) = q^{-c_{\cA(\fkg,p)}/24}\,\chi_{\cA(\fkg,p)}(q).
\ee

\subsection{Logarithmic characters}
\label{mc39:logsec}

Because an ordinary graded trace or supertrace is insensitive to the nilpotent Jordan part of $L_0$, modular closure of the characters of logarithmic VOAs can require additional logarithmic torus amplitudes containing powers of $\log q = 2\pi i\tau$ \cite{Miyamoto:2004}. 

 To construct candidate logarithmic amplitudes at the parity specialization $X=X_F$, we introduce   the following  deformation of \eqref{chifsdfs2}  for each $\beta\in\cB$ 
\be\label{Psizeq}
  \Psi_\beta(z;q)
  = \frac{\epsilon_p(\rho)}{\ssD_{\fkg}(\rho)\,\eta(\tau)^r}
    \sum_{x\in P}\epsilon_p(x)\,
    \ssD_{\fkg}\!\left(x+\frac{z-1}{p}\beta\right)
    q^{\frac{1}{2p}\|px-\beta\|^2}
\ee
and the finite combinations
\be\label{cGjkv}
  \wh\cG_{\beta,j,k}(q)
  = (\log q)^j \sum_{a=0}^j
    (-1)^{j-a+p(\beta,\beta)(k+a)}
    \binom{j}{a}
    \frac{\wh\chi_{(1+p(k+a))\beta}(q)}{\bigl(1+p(k+a)\bigr)^{M-j+1}}.
\ee

Since $\beta\in P^\vee\subseteq P$ and $p(P,P)\subset\bZ$, shifting $x\mapsto x+m\beta$ in the lattice sum~\eqref{chifsdfs2} for $\wh\chi_{z_m\beta}(q)$ at $z_m:=1+pm$, $m\in\bZ_{\ge 0}$, gives $\Psi_\beta(z_m;q)=(-1)^{m\,p(\beta,\beta)}\wh\chi_{z_m\beta}(q)$. Consequently, $\wh\cG_{\beta,j,k}(q)$ is compactly expressed via the $j$-th forward difference in $k$:
\be\label{Gjkbts}
  \wh\cG_{\beta,j,k}(q)
  = (\log q)^j\,\nabla_k^j\!\left(\frac{\Psi_\beta(z_k;q)}{z_k^{M-j+1}}\right), \qquad
  z_k \equiv 1+pk,\qquad M=|\Delta_+|.
\ee
where $\nabla f(k)=f(k+1)-f(k)$ is the  forward difference. 

Genuine logarithmic terms arise for $j\ge 1$, and it suffices to restrict $(j,k)$ to the finite triangle%
\footnote{Because $\Psi_\beta(z;q)$ is a polynomial in $z$ of degree at most $M$, $\Psi_\beta(z_k;q)/z_k^{M-j+1}$ is a polynomial in $k$ of degree at most $j-1$ whenever $j>M$, so~\eqref{Gjkbts} vanishes identically for $j>M$. For fixed $0\le j\le M$, view $P(z)\mapsto\nabla_k^j\bigl(P(z_k)/z_k^{M-j+1}\bigr)$ as linear functionals on the space of polynomials $P(z)$ of degree at most $M$. If these differences vanish for $0\le k\le M-j$, then $P(z_m)/z_m^{M-j+1}$ agrees with $Q(z_m)$  at the $M+1$ distinct nonzero points $z_0,\dots,z_{M}$, where $Q(z_m)$  is a polynomial  of degree strictly less than $j$ ($Q=0$ for $j=0$). Hence $P(z)=z^{M-j+1}Q(z)$ identically, and all differences  $\nabla_k^j\bigl(P(z_k)/z_k^{M-j+1})=\nabla_k^j Q(z_k) $   vanish for   $k>M-j$ as well.
This means that we only need to restrict to the range $0\le k\le M-j$, and the differences at larger $k$ are linear combinations of these.}
\be
  0 \le j \le M, \qquad
  0 \le k \le M-j.
\ee

At $z=1$, $\Psi_\beta(1;q)=\wh\chi_\beta(q)=\wh\sF_\beta^{(\fkg,p)}(q,X_F)$, so $\Psi_\beta(z;q)$ provides a one-parameter deformation of the supercharacter. A key property of this construction is that any scalar $SL(2,\bZ)$ modular linear differential operator $\scD_q$  acting on weight-zero functions that annihilates $\wh\chi_\beta(q)$ automatically annihilates both $\Psi_\beta(z;q)$ and $\wh\cG_{\beta,j,k}(q)$:
\be
  \scD_q\wh\chi_\beta(q) = 0
  \quad\Longrightarrow\quad
  \scD_q\Psi_\beta(z;q) = 0 \;\;(\forall\,z\in\bC)
  \quad\Longrightarrow\quad
  \scD_q\wh\cG_{\beta,j,k}(q) = 0.
\ee
This essentially comes from the modular covariance and harmonicity  of $\ssD_{\fkg}$. We will present the proof and its application in~\cite{Jiang2027HR2}.

 Note that   identifying these candidate series with actual irreducible and logarithmic modules of $\cA(\fkg,p)$ requires a detailed representation-theoretic analysis which is generally complicated and  falls outside     the    scope of this paper. Instead, we will test the proposal quantitatively in several Argyres-Douglas examples below using the modular linear differential equation,  and defer a systematic study to the future.

\subsection{Specialization to $C_s$ at $p=4m+2$}
\label{mc39:cs}

Specialize now to $\fkg=C_s$ and $p=2d=4m+2$ with $d=2m+1$ and $m,s\ge 1$. In an orthonormal basis $\{e_1,\dots,e_s\}$, we  expand $  \beta = \frac{1}{\sqrt{2}}\sum_{i=1}^s \beta_i e_i$. 
Since the simple coroots are $\alpha_i^\vee=\sqrt{2}(e_i-e_{i+1})$ for $1\le i<s$ and $\alpha_s^\vee=\sqrt{2}e_s$, we have $(\beta,\alpha_i^\vee)=\beta_i-\beta_{i+1}$ ($i<s$) and $(\beta,\alpha_s^\vee)=\beta_s$. The   condition in   \eqref{mc39:box} therefore parameterizes all $\beta_i$ as positive odd integers of the form
\be\label{mc39:csbox}
  \beta_i = \rho_i^\vee + 2\sum_{a=i}^s n_a, \qquad
  \rho_i^\vee = 2(s-i)+1, \qquad
  n_1,\dots,n_s \in \{0,1,\dots,2m\},
\ee
Therefore, we have $  |\cB| = (2m+1)^s$, in agreement with \eqref{mc39:number}.

Substituting $\rho_i=s-i+1$ and $(x,y)=\frac{1}{2}\sum_{i=1}^s x_i y_i$ into~\eqref{mc39:hw} yields the conformal weights
\be
  h_\beta = \frac{1}{8d}\sum_{i=1}^s
  \Bigl[(2d\rho_i-\beta_i)^2 - (2d\rho_i-\rho_i^\vee)^2\Bigr]. 
\ee

Writing $x=\frac{1}{\sqrt{2}}\sum_{i=1}^s x_i e_i\in P(C_s)$, the module sueprcharacter~\eqref{chifsdfs2} takes the explicit form
\be\label{mc39:cs-lattice} 
  \wh\chi_\beta(q)
  = \frac{1}{\eta(\tau)^s}\sum_{x\in\bZ^s}(-1)^{\sum_{i=1}^s(x_i-\rho_i)}
    \frac{\ssD(x)}{\ssD(\rho)}\,
    q^{\sum_{i=1}^s(2dx_i-\beta_i)^2/(8d)}, 
\ee
where $\ssD(x) = \prod_{i=1}^s x_i \prod_{1\leq i<j\leq s}(x_i^2-x_j^2)$. The  polynomial deformation \eqref{Psizeq} reads
\be
  \Psi_\beta(z;q)
  = \frac{1}{\eta(\tau)^s}\sum_{x\in\bZ^s}(-1)^{\sum_{i=1}^s(x_i-\rho_i)}
    \frac{\ssD\!\left(x+\frac{z-1}{2d}\beta\right)}{\ssD(\rho)}\,
    q^{\sum_{i=1}^s(2dx_i-\beta_i)^2/(8d)}.
\ee

The logarithmic series $\wh\cG_{\beta,j,k}(q)$  in \eqref{cGjkv}  specialize to
\be\label{Psijkbt}
   \wh\cG_{\beta,j,k}(q)
  = (\log q)^j \sum_{a=0}^j
    (-1)^{j-a+s(k+a)}
    \binom{j}{a}
    \frac{\wh\chi_{(1+p(k+a))\bt}(q)}{\bigl(1+p(k+a)\bigr)^{s^2-j+1}}
\ee
for
\be\label{jkragne}
  \bt\in\cB, \qquad
  1 \le j \le s^2, \qquad
  0 \le k \le s^2-j.
\ee

\subsection{$(A_2,D_{3m+1})$}

For $s=1$, $\mathcal{T}_{m,1}=(A_2,D_{3m+1})$ corresponds to the rank-one doublet algebra $\cA(C_1,4m+2)=\cA(p)$ with $p=4m+2$.
 We can label $\beta$ with the  a single coordinate $\beta_1\in\{1,3,\dots,p-1\}$, then  the $2m+1$ ordinary series $\wh\chi_\beta(q)$ have distinct conformal weights
\be\nonumber
  h_\beta = \frac{(p-\beta_1)^2-(p-1)^2}{4p}.
\ee
The ordinary characters are given by \eqref{mc39:cs-lattice}.

Below we focus on  the logarithmic characters, which occur only for $(j,k)=(1,0)$. In this case \eqref{Psijkbt} simplifies to
\be\label{Psistt}
\wh  \cG_{\beta,1,0}(q)
  = -\frac{\log q}{p+1}\Bigl[(p-\beta_1)\wh\chi_\beta(q) + \beta_1\wh\chi_{p-\beta}(q)\Bigr].
\ee

This expression is manifestly symmetric under $\beta_1\mapsto p-\beta_1$ \eqref{jkragne}. For each of the $m+1$ odd labels $\beta_1\in\{1,3,\dots,2m+1\}$, $\Psi_{\beta,1,0}(q)$ starts at leading order with a nonzero multiple of $q^{\beta_1^2/(4p)-1/24}\log q$, corresponding to conformal weight $h_{p-\beta_1}=\bigl(\beta_1^2-(p-1)^2\bigr)/(4p)$. Together with the $2m+1$ ordinary series $\wh\chi_\beta(q)$, we thus obtain $(2m+1)+(m+1)=3m+2$ linearly independent torus amplitudes. Indeed, for $m=1$ and $m=2$, corresponding to  $(A_2,D_4)$   and $(A_2,D_7)$, all ordinary and logarithmic functions satisfy a common monic $SL(2,\bZ)$ MLDE of order $5$ and $8$, respectively. We have verified this explicitly. Actually, the MLDEs in these two cases have been studied in  \cite{Jiang:2024baj} and \cite{Jiang:2026keq}, respectively.  The characters   \eqref{mc39:cs-lattice} and \eqref{Psistt} agree with the two references up to a change of basis. 

 For the larger values of  $m$ tested, we also verify that our characters solve the corresponding MLDE of order $3m+2$. \footnote{Note that this is not necessarily the minimal order of an MLDE satisfied by the vacuum character. }

\subsection{$(A_4,D_6)$}

Consider next $m=1$ and $s=2$, namely $\mathcal{T}_{1,2}=(A_4,D_6)$, whose associated VOA is  $\cA(C_2,6)$ with $p=6$ and central charge $c_{\cA(C_2,6)}=-104$. From  \eqref{mc39:csbox} or more directly \eqref{mc39:csbox}, we find
\be\label{cBA4D6}
  \cB = \Bigl\{(\beta_1,\beta_2) = (3+2n_1+2n_2,\,1+2n_2) \;\Big|\; n_1,n_2\in\{0,1,2\}\Bigr\}.
\ee
therefore $|\cB|=9$.

The normalized vacuum supercharacter $\wh\chi_{(3,1)}(q)=q^{13/3}\chi_{\cA(C_2,6)}(q)$ satisfies a non-monic $SL(2,\bZ)$ MLDE of order $26$,
\be
  \cD_{26}\Bigl[q^{13/3}\chi_{\cA(C_2,6)}(q)\Bigr]
  = \cD_{26}\wh\chi_{(3,1)}(q) = 0,
\ee
The explicit form of $  \cD_{26}$ is complicated and  we omit it for brevity. Nevertheless, we find the   indicial equation  $  J_{26}(b)=0$ where
 \beqn
  J_{26}(b)
  &=& b^4(b-1)^3(b-2)^2
     \bigl(b-\tfrac{1}{3}\bigr)^5\bigl(b-\tfrac{4}{3}\bigr)^4
     \bigl(b-\tfrac{7}{3}\bigr)^3\bigl(b-\tfrac{13}{3}\bigr)^2\bigl(b-\tfrac{2}{3}\bigr)^3.
\eeqn

In Table~\ref{A4D6mty}, we list the modular exponents $ b_\beta$, conformal weights $ h_\beta=b_\beta-13/3$, and indicial multiplicities for all nine labels in $\cB$.
\begin{table}[htbp]
\centering
\renewcommand{\arraystretch}{1.18}
\setlength{\tabcolsep}{12pt}
\begin{tabular}{@{}ccccc@{}}
\toprule
$(\beta_1,\beta_2)$ & $b_\beta$ & $h_\beta$ & $m_{26}$ & $m_{27}$\\
\midrule
$(11,5)$ & $0$ & $-13/3$ & $4$ & $4$\\
$(9,5)$ & $1/3$ & $-4$ & $5$ & $5$\\
$(9,3)$ & $2/3$ & $-11/3$ & $3$ & $3$\\
$(7,5)$ & $1$ & $-10/3$ & $3$ & $3$\\
$(7,3)$ & $4/3$ & $-3$ & $4$ & $4$\\
$(7,1)$ & $2$ & $-7/3$ & $2$ & $2$\\
$(5,3)$ & $7/3$ & $-2$ & $3$ & $3$\\
$(5,1)$ & $3$ & $-4/3$ & $0$ & $1$\\
$(3,1)$ & $13/3$ & $0$ & $2$ & $2$\\
\midrule
Total & & & $26$ & $27$\\
\bottomrule
\end{tabular}
\caption{Modular exponents $b=h+13/3$, conformal weights $h$, and indicial-root multiplicities $m_{26},m_{27}$ of $\cD_{26}$ and $\cD_{27}$ for $(A_4,D_6)$.  }
\label{A4D6mty}
\end{table}

Applying $\cD_{26}$ to the   ordinary series   \eqref{mc39:cs-lattice} for all $\beta\in \cB$ in \eqref{cBA4D6}, we find that
\be
  \cD_{26}\wh\chi_\beta = 0 \qquad \Longleftrightarrow \qquad b_\beta \notin \bZ,
\ee
which holds for the five fractional-exponent labels $(9,5),(9,3),(7,3),(5,3),(3,1)$. For the four integer-exponent labels, let $A(\tau):=\cD_{26}[1]\ne 0$ denote the zeroth-order modular-form coefficient of $\cD_{26}$.  We find that
\be
 \cD_{26}
 \left(
 \wh\chi_{(11,5)},\,
 \wh\chi_{(7,5)},\,
 \wh\chi_{(7,1)},\,
 \wh\chi_{(5,1)}
 \right)
 =\frac{A}{324}\,(220,-35,14,5).
\ee
The four integer-exponent series satisfy the exact identity $\wh\chi_{(11,5)}-2\wh\chi_{(7,5)}+\wh\chi_{(7,1)}+4\wh\chi_{(5,1)}=1$. Moreover, for these four labels in the order shown,
\be
\cD_{26}(\wh\chi_\beta-c_\beta)=0, \qquad (c_\beta)=\frac{1}{324}(220,-35,14,5).
\ee

Eliminating the inhomogeneous term $A(\tau)$ yields an $SL(2,\bZ)$ MLDE of order $27$ that annihilates all nine signed characters simultaneously: %
\footnote{Explicitly, since $(\cD_{26}f)/A$ has modular weight zero for any weight-zero   function $f$, one may choose the holomorphic non-monic operator $\cD_{27}f := A^2\,q\p_q\bigl((\cD_{26}f)/A\bigr) = A\,q\p_q(\cD_{26}f) - (q\p_q A)\,\cD_{26}f$. Then $\cD_{27}$ enlarges the solution space of $\cD_{26}$ by one dimension: both $1$ and $\wh\chi_{(5,1)}$ solve $\cD_{27}f=0$, whereas $\cD_{26}$ annihilates only their combination $\wh\chi_{(5,1)}-5/324$.}
\be
  \cD_{27}\wh\chi_\beta = 0 \qquad (\forall\,\beta\in\cB),
\ee
with   indicial polynomial $J_{27}(b)=(b-3)J_{26}(b)$ up to a constant overall factor. By the modular-covariance result of Section~\ref{mc39:logsec}, all logarithmic combinations~\eqref{Psijkbt} also solve the same order-$27$ equation:
\be
  \cD_{27}\Psi_{\beta,j,k} = 0 , \qquad
  (\beta\in\cB,\quad 1\le j\le 4,\quad 0\le k\le 4-j).
\ee
However, these logarithmic series $\{\Psi_{\beta,j,k}\}$ are not all linearly independent.  For fixed $j=1,2,3,4$, we find that  the linear ranks of $\{\Psi_{\beta,j,k}\}_{\beta\in\cB,\,0\le k\le 4-j}$ are given by $8,6,3,1$, respectively. Together with the $9$ linearly independent ordinary series $\wh\chi_\beta$ ($\beta\in\cB$), these $9+8+6+3+1=27$ functions span the entire $27$-dimensional solution space of $\cD_{27}$.

In many other examples we tested  with larger $s$ or $m$, we also verify that the ordinary and logarithmic characters   \eqref{Psijkbt} satisfy  a common MLDE, and span its full solution space.


\section{Macdonald index}\label{macfews}


In this section, we conjecture a closed-form expression for the Macdonald index and test it using the gauge integral of the $\cN=1$ Lagrangian realization.

\subsection{General formula}

In \cite{Jiang:2026xmq}, a closed-form expression for the Macdonald index was proposed for simply laced Lie algebras. We now     put forward the following extension for general simple Lie algebras:
\beqn
  \scS_\zeta^{(\fkg,p)}(q,t)
  &=& \frac{1}{\displaystyle\prod_{l\in\mathrm{Cas}(\fkg)}(qt^{l-1};q)_\infty}
     \sum_{\lambda\in P_+(\fkg)} \epsilon_p(\lambda)
     \left(q^{(\lambda,\lambda)/2}t^{(\rho,\lambda)}\right)^p
     \frac{P_\lambda(T^\zeta;q,t)\,P_\lambda(t^{\rho^\vee};q,t)}{N_\lambda(q,t)}
     \nonumber\\
  &=& \frac{1}{\displaystyle\prod_{l\in\mathrm{Cas}(\fkg)}(qt^{l-1};q)_\infty}
     \sum_{\lambda\in P_+(\fkg)} \epsilon_p(\lambda)\,
     q^{\frac{p(\lambda,\lambda)}{2}} t^{(p\rho-\rho^\vee,\lambda)}
     P_\lambda(T^\zeta;q,t)\,\cR_\lambda(q,t),
  \label{MacFcn-nonADE}
\eeqn
where $T\equiv t/q$. 
Here $\mathrm{Cas}(\fkg)$ is the  set of  degrees of Casimirs of $\fkg$, and $P_\lambda$ denotes the monic Macdonald polynomial \cite{Macdonald2000Root}.
The dual principal specialization and relative norm take the following product forms~\cite{Macdonald2000Root}
\beqn
  P_\lambda(t^{\rho^\vee};q,t)
  &=& t^{-(\rho^\vee,\lambda)}
     \prod_{\alpha>0}\frac{(t^{\rho_\alpha+1};q)_{\lambda_\alpha}}
                          {(t^{\rho_\alpha};q)_{\lambda_\alpha}}, \qquad
                          \rho_\alpha=(\rho,\alpha^\vee), \qquad
                          \lambda_\alpha=(\lambda,\alpha^\vee)\in\bZ_{\ge 0},
  \label{eq:dual-principal}\\
  N_\lambda(q,t)
  &=& \prod_{\alpha>0}
     \frac{(t^{\rho_\alpha+1};q)_{\lambda_\alpha}(qt^{\rho_\alpha-1};q)_{\lambda_\alpha}}
          {(t^{\rho_\alpha};q)_{\lambda_\alpha}(qt^{\rho_\alpha};q)_{\lambda_\alpha}}.
  \label{eq:norm}
\eeqn
 Taking their ratio yields the second line of~\eqref{MacFcn-nonADE}, with
\be\label{eq:macdonald-ratio}
  \frac{P_\lambda(t^{\rho^\vee};q,t)}{N_\lambda(q,t)}
  = t^{-(\rho^\vee,\lambda)}\cR_\lambda(q,t),
  \qquad
  \cR_\lambda(q,t)
  = \prod_{\alpha>0}\frac{(qt^{\rho_\alpha};q)_{\lambda_\alpha}}
                         {(qt^{\rho_\alpha-1};q)_{\lambda_\alpha}}.
\ee

For simply laced Lie algebras, $\alpha^\vee=\alpha$ and $\rho^\vee=\rho$, so \eqref{MacFcn-nonADE} reduces to the formula of~\cite{Jiang:2026xmq}. Moreover, in the Schur limit $t=q$, one has $P_\lambda(1;q,q)=\dim V_\lambda$ and
\be
\cR_\lambda( q,q)
=
\prod_{\alpha>0}
\frac{(q^{\rho_\alpha+1};q)_{\lambda_\alpha}}
{(q^{\rho_\alpha};q)_{\lambda_\alpha}}
=
 \prod_{\alpha>0}
\frac{1-q^{(\rho+\lambda,\alpha^\vee)}}
{1-q^{(\rho,\alpha^\vee)}}.
\ee

The Casimir prefactor can also be simplified
\be
 \prod_{l\in\mathrm{Cas}(\fkg)}(q^{l };q)_\infty=\frac{(q;q)_\infty^r}{ \prod_{l\in\mathrm{Cas}(\fkg)}(q;q)_{l-1}}
 =\frac{(q;q)_\infty^r}{ \prod_{\alpha>0}(1-q^{\rho_\alpha})}
  =\frac{(q;q)_\infty^r}{ \prod_{\alpha>0}(1-q^{(\rho,\alpha^\vee)})},
\ee
where the second equality follows from the coroot-height identity. Putting this all together, we see that $\scS_\zeta^{(\fkg,p)}(q,q)$ reduces to the vacuum supercharacter series $\chi_{\cA(\fkg,p)}(q)$ \eqref{eq:character-general} for any $\zeta$.
%
%
%

Our proposal is that \eqref{MacFcn-nonADE} with a suitable choice of $\zeta$ gives the Macdonald index for SCFTs whose associated VOAs are higher-rank doublet algebras. This proposal has been tested for the ADE case \cite{Jiang:2026xmq}.

\subsection{Specialization to $C_s$, $p=4m+2$ }

We now specialize to $\fkg=C_s$ with $p=4m+2=2d$ and $d=2m+1$ ($m,s\in\bZ_{\ge 1}$). Choose an orthonormal basis $\{e_1,\dots,e_s\}$ with $(e_i,e_j)=\delta_{ij}$, so that the positive roots are $\sqrt{2}\,e_i$ ($1\le i\le s$) and $(e_i\pm e_j)/\sqrt{2}$ ($1\le i<j\le s$). Setting $\rho_i=s-i+1$, we have
\be
  \rho = \frac{1}{\sqrt{2}}\sum_{i=1}^s \rho_i e_i, \qquad
  \rho^\vee = \frac{1}{\sqrt{2}}\sum_{i=1}^s (2\rho_i-1)e_i, \qquad
  \omega_s = \frac{1}{\sqrt{2}}\sum_{i=1}^s e_i.
\ee

Writing each dominant weight $\lambda\in P_+(C_s)$ as $\lambda=\frac{1}{\sqrt{2}}\sum_{i=1}^s\lambda_i e_i$ with integers $\lambda_1\ge\cdots\ge\lambda_s\ge 0$, we find
\be
  |\lambda| = \sum_{i=1}^s\lambda_i, \qquad
  (\lambda,\lambda) = \frac{1}{2}\sum_{i=1}^s\lambda_i^2, \qquad
  \beta_\lambda := (p\rho-\rho^\vee,\lambda)
  = \sum_{i=1}^s\bigl(2m\rho_i+\tfrac{1}{2}\bigr)\lambda_i.
\ee
The fermion parity simplifies to $\epsilon_p(\lambda)=(-1)^{|\lambda|}$.

Now we choose $\zeta=\omega_s$. Then in~\eqref{MacFcn-nonADE} the arguments of the Macdonald polynomial are $z_i= T^{(\omega_s,e_i)/\sqrt{2}}=\sqrt{T}$. Using $\mathrm{Cas}(C_s)=\{2,4,\dots,2s\}$, \eqref{MacFcn-nonADE} reduces to
\be\label{eq:proposal}
  \scS_{\omega_s}^{(C_s,\,4m+2)}(q,t)
  = \frac{1}{\displaystyle\prod_{j=1}^s(qt^{2j-1};q)_\infty}
    \sum_{\lambda_1\ge\cdots\ge\lambda_s\ge 0}
    (-1)^{|\lambda|}\,q^{d(\lambda,\lambda)} t^{\beta_\lambda}
    P_\lambda(\sqrt{T},\dots,\sqrt{T};q,t)\,\cR_\lambda(q,t).
\ee

For the Argyres-Douglas theories $\cT_{m,s}=(A_{2s},D_{(2s+1)m+1})$, we conjecture that the Macdonald index is given by~\eqref{eq:proposal} with $\zeta=\omega_s$:
\be
  \cI^M(q,t) = \scS_{\omega_s}^{(C_s,\,4m+2)}(q,t).
\ee

Let us first consider the HL limit by setting  $q\to 0$ with $t$ fixed. Then in \eqref{eq:proposal}, $\cR \to 1$, and $P_\lambda =O(  q^{-|\lambda|/2} )$. As a result the power of $q$ in each summand is \(\bigl((2m+1)\|\lambda\|^2-|\lambda| /2 \bigr) \ge m|\lambda|\), which is  non-zero for $\lambda \neq 0$. 
Therefore, only $\lambda=0$ contributes in the HL limit and the HL index is trivial $\cI^\text{HL}=1$.

To evaluate $P_\lambda(z;q,t)$ explicitly for $C_s$, let $m_\lambda(z)$ denote the signed monomial symmetric Laurent polynomial, defined as the sum of all distinct signed permutations of $z_1^{\lambda_1}\cdots z_s^{\lambda_s}$. Let $B_\lambda$ consist of all dominant weights $\mu=\frac{1}{\sqrt{2}}\sum_{i=1}^s\mu_i e_i\in P_+(C_s)\setminus\{\lambda\}$ (so $\mu_1\ge\cdots\ge\mu_s\ge 0$ are integers) satisfying $|\lambda|-|\mu|\in 2\bZ$ and $\sum_{i=1}^j\mu_i\le\sum_{i=1}^j\lambda_i$ for every $1\le j\le s$. For generic $q,t$, $P_\lambda(z;q,t)$ is obtained from $m_\lambda(z)$ as follows ~\cite{Macdonald2000Root}
\be\label{eq:all-rank-projector}
  P_\lambda(z;q,t)
  = \left[\prod_{\mu\in B_\lambda}
    \frac{\mathcal{D}_s-d_\mu}{d_\lambda-d_\mu}\right] m_\lambda(z),
  \qquad
  d_\nu = q^{-|\nu|/2}\prod_{i=1}^s\bigl(1+t^{\rho_i}q^{\nu_i}\bigr),
\ee
where the $q$-difference operator is
\be\label{eq:all-rank-shift}
  \mathcal{D}_s f(z)
  = \sum_{\sigma\in\{\pm 1\}^s}
    \prod_{i=1}^s \frac{1-tz_i^{2\sigma_i}}{1-z_i^{2\sigma_i}}
    \prod_{1\le i<j\le s} \frac{1-tz_i^{\sigma_i}z_j^{\sigma_j}}{1-z_i^{\sigma_i}z_j^{\sigma_j}}\,
    f\bigl(q^{\sigma_1/2}z_1,\dots,q^{\sigma_s/2}z_s\bigr).
\ee

Because $\mathcal{D}_s$ shifts the individual coordinates and contains apparent poles along $z_i=z_j^{\pm 1}$, one must apply the projector~\eqref{eq:all-rank-projector} prior to taking the coincident-coordinate specialization $z_1=\cdots=z_s=\sqrt{T}$.

The $s=1$ case has been studied in \cite{Jiang:2026xmq}, where several equivalent expressions for the Macdonald index were
proposed.   With the $\cN = 1$ Lagrangian realization, we can now also compute the Macdonald index
from gauge integrals, and we find    agreement with the results in \cite{Jiang:2026xmq}.

Below we focus on the $s=2$ case. We first write $\lambda=(a e_1+b e_2)/\sqrt{2}$ with integers $a\ge b\ge 0$, and abbreviate $P_{ab}=P_\lambda$ and $\chi_{ab}=\chi_\lambda$, where $\chi_{ab}$ is the Weyl character of the irreducible $C_2$ representation of highest weight $\lambda$. Beyond $P_{00}=1$, the lowest Macdonald polynomials read
\beqn
  P_{10} &=& \chi_{10}, \nonumber\\
  P_{11} &=& \chi_{11} + \frac{t(q-t)}{1-qt^3}, \nonumber\\
  P_{20} &=& \chi_{20} + \frac{q-t}{1-qt}\bigl(\chi_{11}+1\bigr), \nonumber\\
  P_{21} &=& \chi_{21} + \frac{(1+t)(q-t)(1+qt)}{1-q^2 t^3}\,\chi_{10}, \label{eq:polys}\\
         &&\;\;\vdots \nonumber
\eeqn

For $(s,m)=(2,1)$, corresponding to $\cT_{1,2}=(A_4,D_6)$, only $(a,b)\in\{(0,0),\allowbreak(1,0),\allowbreak(1,1),\allowbreak(2,0),\allowbreak(2,1)\}$ enter below $q^{26}$ at fixed $T$. Evaluating~\eqref{eq:proposal} at $t=qT$ yields the following expansion
{ \allowdisplaybreaks
\beqn
  \cI^M_{(A_4,D_6)}(q,qT)
  &=& 1 + T(q^2+q^3) + (T+T^2+T^3)(q^4+q^5) \nonumber\\
  &&\quad + (T+2T^2+2T^3-T^4-2T^5)q^6
         + (T+2T^2+2T^3-2T^5)q^7 \nonumber\\
  &&\quad + (T+3T^2+3T^3+2T^4-3T^5-T^6)q^8 \nonumber\\
  &&\quad + (T+3T^2+4T^3+3T^4-4T^5-3T^6)q^9 \nonumber\\
  &&\quad + (T+4T^2+5T^3+5T^4-3T^5-4T^6+2T^7+T^8)q^{10} \nonumber\\
  &&\quad + (T+4T^2+6T^3+7T^4-3T^5-7T^6-T^7-T^8)q^{11} \nonumber\\
  &&\quad + (T+5T^2+8T^3+10T^4-T^5-9T^6-5T^7+T^9)q^{12} \nonumber\\
  &&\quad + (T+5T^2+9T^3+12T^4+T^5-12T^6-9T^7-2T^8)q^{13} \nonumber\\
  &&\quad + \bigl(T+6T^2+11T^3+16T^4+5T^5-14T^6-14T^7
         - 5T^8+4T^9+2T^{10}\bigr)q^{14} \nonumber\\
  &&\quad + \bigl(T+6T^2+13T^3+19T^4+9T^5-16T^6-21T^7
         - 10T^8+5T^9+4T^{10}\bigr)q^{15} \nonumber\\
  &&\quad + \bigl(T+7T^2+15T^3+24T^4+15T^5-16T^6-28T^7
         - 17T^8+6T^9+8T^{10}\bigr)q^{16} \nonumber\\
  &&\quad + O(q^{17}). \nonumber
\eeqn}%
We can also compute the Macdonald index by performing the gauge integral \eqref{eq:tmix-pe2} in the limit $p\to0$ at fixed $q,t$ based on the $\cN=1$ Lagrangian realization. By comparing the two series in $q,T$, we verify that they are in perfect agreement up to order $q^{80}$.

 For $(A_4,D_6)$, we also propose the following simple and explicit infinite sum for the Macdonald index
 \footnote{Here $(z_1,\ldots,z_k)_n=\prod_{i=1}^k(z_i;q)_n$.}
 \be
\mathcal I^M_{(A_4,D_6)}(q,t)=
\frac{(qt^4)_\infty}{(qt)_\infty}
\sum_{r\ge j\ge\ell\ge0}
q^{r^2+\ell^2+j-\ell}t^{3(r+\ell)}
\frac{
 (q^{r-\ell}t)_1(qt^2,t^2,t^2)_r(t,t)_j
 (q,qt)_\ell(t^2/q)_{j-\ell}
}{
 (qt^4)_{2r}(t)_{r+1}(t^2,t^2)_j
 (qt^2)_{2\ell}(q)_{j-\ell}
}.
\ee
Again, we have verified that it agrees with the previous gauge integral and \eqref{eq:proposal} up to order $q^{80}$, after transforming the fugacities to $q,T$.

We have also tested our conjecture \eqref{eq:proposal} in other $\cT_{m,s}$ theories, and  we find agreement with the gauge integral
in every   tested example.

 \section{Higgsful parent SCFT and VOA}\label{Hgsfulparents}

In the previous sections, we focused on the Higgsless AD theories
$\cT_{m,s}$ and their associated VOAs. We now propose a natural
family of parent SCFTs with nontrivial Higgs branches. We conjecture
that principal Drinfeld--Sokolov (DS) reduction of their associated
VOAs yields the higher-rank doublet algebras. We outline the main
results here and defer the details to \cite{Jiang20272}.

For $s,m\geq 1$, our proposed picture is summarized by the diagram
\be\label{Hgsfpic}
\begin{tikzcd}[column sep=3.5em, row sep=3.2em]
\wh{\cT}_{m,s} \arrow[r, "\bV"] \arrow[d, "\mathrm{Higgsing}"]
  & \mathcal V^{(4m+2)}(C_s) \arrow[d, "\text{DS reduction}"] \\
\cT_{m,s} \arrow[r, "\bV"]
  & \cA(C_s,4m+2) .
\end{tikzcd}
\ee

We propose that the parent is a twisted class-$\cS$ AD theory of
the type studied in \cite{Wang:2018gvb}. It is obtained by
compactifying the six-dimensional $(2,0)$ theory of type $A_{2s}$
on a sphere with two $\bZ_2$-twisted punctures, one irregular and
one full regular. In the notation of \cite {Carta:2021whq}, we write
\be
\wh{\cT}_{m,s}
= D_{\frac{(2s+1)d}{2}}\!\left(\mathrm{USp}'(2s)\right),
\qquad d\equiv 2m+1 .
\ee
The flavor algebra is $\mathfrak{sp}_{2s}$. The prime indicates
that the $\mathrm{USp}(2s)$ flavor symmetry has a Witten anomaly.
The Coulomb branch has rank
$r_{\mathrm{CB}}=s^2+ms(2s+1)$, and the conformal manifold has
complex dimension $2s-1$. The flavor central charge is
$k_{\mathrm{4d}}=2(s+1)-1/d$, and the conformal central charges are
\be\label{cafsdf}
\begin{aligned}
c_{\mathrm{4d}} &=
\frac{s(2s+1)\bigl[2d(s+1)-1\bigr]}{12}, \qquad
a_{\mathrm{4d}}  =
\frac{s}{48d}\Bigl[(2s+1)d\bigl(8d(s+1)-5\bigr)+3\Bigr].
\end{aligned}
\ee
As shown in \cite {Carta:2021whq}, closing
the full twisted puncture yields the Coulomb branch spectrum of
$\cT_{m,s}=(A_{2s},D_{(2s+1)m+1})$. We thus propose to identify $\cT_{m,s}$
with the interacting IR theory obtained by principal nilpotent
Higgsing of the $\mathrm{USp}(2s)$ flavor symmetry.

To identify the associated VOA, let us first consider $s=1$.
A natural candidate is the algebra $\mathcal V^{(p)}$  \cite{Adamovic:2020lvj}. Its central charge is
$c_{\mathrm{2d}}=3-6p$.
For $p=4m+2$, this gives $c_{\mathrm{2d}}=-24m-9=-12c_{\mathrm{4d}}$,
in agreement with \eqref{cafsdf}.   This VOA also admits the following decomposition   \cite[Thm.~1]{Adamovic:2020lvj}
\be\label{Vpdecomp}
\mathcal V^{(p)}(A_1)\equiv\mathcal V^{(p)}
\cong\bigoplus_{n\geq 0} V_n\otimes L_k(n\omega_1),
\qquad k=-2+\frac1p .
\ee
Here $V_n$ is the $(n+1)$-dimensional irreducible representation of
$\mathfrak{sl}_2$, and $L_k(n\omega_1)$ is the irreducible affine
highest-weight module at level $k$ with lowest conformal weight $h_n=\frac{n(n+2)}{4(k+2)}$.

We therefore propose that $\bV[\wh{\cT}_{m,1}]\cong
\mathcal V^{(4m+2)}$. In particular, the principal DS reduction of $\mathcal V^{(p)} $ gives precisely $\cA(p)$, as shown in   \cite[Thm.~14]{Adamovic:2020lvj}. This is in agreement with the four-dimensional
Higgsing in \eqref{Hgsfpic}.

For $s>1$, we propose a higher-rank generalization of
$\mathcal V^{(p)}$, which we denote by $\mathcal V^{(p)}(C_s)$ and call the higher-rank affine
doublet algebra. We set $p=4m+2=2d$.
In analogy with \eqref{Vpdecomp}, we conjecture that this vertex
operator superalgebra is a conformal extension of the affine
$C_s$ algebra with the decomposition
\be\label{VpCsdecomposition}
\mathcal V^{(p)}(C_s)
\cong\bigoplus_{\lambda\in P_+(C_s)}
V_\lambda\otimes L_k(\lambda),
\ee
where
\be\label{VpCslevel}
k =-(s+1)+\frac1p,\qquad
c_{\mathrm{2d}}=s(2s+1)\bigl[1-p(s+1)\bigr].
\ee
Here $V_\lambda$ is the finite-dimensional irreducible $C_s$-module
of highest weight $\lambda$, and $L_k(\lambda)$ is the affine Weyl
module induced from $V_\lambda$ at level $k$.  

This proposal is motivated by the conjectural large-level limit
of the corner vertex algebras discussed in \cite{Adamovic:2020lvj}.%
\footnote{See Sec.~1.7, page~6 of \cite{Adamovic:2020lvj}. Here we
take $\mathfrak g=C_s$, $n=p$.}
The level and central charge in \eqref{VpCslevel} satisfy
$k=-k_{\mathrm{4d}}/2$ and $c_{\mathrm{2d}}=-12c_{\mathrm{4d}}$,
respectively.

We thus propose the VOA isomorphism
\be
\bV[\wh{\cT}_{m,s}]\cong\mathcal V^{(4m+2)}(C_s).
\ee

In particular, we predict the following equality between the Schur index and the vacuum supercharacter:
 
\beqn
\cI^S_{\wh{\cT}_{m,s}}(q,y)&=&\chi_{\mathcal V^{(p)}(C_s)}(q,y)\nonumber\\
&=&\mathrm{PE}\!\left[\frac{q}{1-q}
  \chi^{C_s}_{\mathrm{adj}}(y)\right]
  \sum_{\lambda\in P_+(C_s)}
  (-1)^{|\lambda|}\,\dim V_\lambda\,
  \chi_\lambda(y)\,q^{(2m+1)(\lambda,\lambda+2\rho)} . \label{ChatTindx}
\eeqn 
Here $y$ denotes the flavor fugacities for $\mathfrak{sp}_{2s}$,
$\chi_\lambda(y)$ is the character of $V_\lambda$, and
$\dim V_\lambda=\chi_\lambda(1)$. On the SCFT side, the Schur index can be derived from a conformal gauging realization of $\wh{\cT}_{m,s}$. On the VOA side, the character can be computed from the decomposition \eqref{VpCsdecomposition}. We assign parity $|\lambda|\bmod 2$ to the $\lambda$-summand. Its lowest conformal weight is $(\lambda,\lambda+2\rho)/[2(k+s+1)]=(2m+1)(\lambda,\lambda+2\rho)$.  One can show that performing the Higgsing procedure on \eqref{ChatTindx} gives precisely \eqref{eq:starting-character}.

We will present the details and further generalizations in
\cite{Jiang20272}.

\section{Conclusion}\label{conlsfs}

 In this paper, we have proposed a correspondence between the two-parameter family of Argyres-Douglas theories $(A_{2s}, D_{(2s+1)m+1})$ and the higher-rank doublet algebras $\cA(C_s, 4m+2)$. Our proposal is supported by compelling evidence: we not only match both types of central charges on the two sides, but also prove the exact equality between the proposed VOA vacuum supercharacter series and the 4d Schur index computed from the $\cN=1$ Lagrangian realization.

The Higgsless AD SCFTs studied here are complementary to the Higgsless Lagrangian SCFTs \cite{Chen:2026vyz,Jiang20273}. In both cases, the associated VOAs are expected to be strongly finite yet non-rational. Moreover, higher-rank doublet algebras also account for the VOAs of almost all Higgsless Lagrangian SCFTs, with only two exceptions \cite{Jiang:2026xmq}.

The emergence of higher-rank doublet algebras from 4d SCFTs motivates a deeper investigation of their mathematical structure. A prominent open question concerns the simplicity of $\cA(\fkg, p)$ and the validity of its character formula, which have so far been proved only within the range~\eqref{eq:doublet-range}. In our analysis of $\cA(C_s, 4m+2)$, applying the character formula relies on an additional assumption regarding its extrapolation to $m<s-1$, which we have tested numerically in examples. Based on the accumulated evidence, we conjecture that for all $p > r^\vee$ and $p \in p_{\fkg}^{\min}\bZ_{>0}$, the higher-rank doublet algebra $\cA(\fkg, p)$ is always simple and its supercharacter is given by $\chi_{\cA(\fkg, p)}$ in~\eqref{eq:character-general}. We defer a complete analysis and proof to future work~\cite{Jiang2027HR2}.

Given the central role of higher-rank doublet algebras, it is also essential to develop a better understanding of their representation theory. In Section~\ref{modchsdf}, we proposed simple closed-form expressions as candidate characters for the non-vacuum modules, encompassing both ordinary and logarithmic characters, and tested them against MLDEs in several examples. Demonstrating that these expressions indeed arise as characters   of actual modules is a natural next step, requiring a systematic study of their module categories. While the representation theory of non-rational VOAs is notoriously intricate in general, higher-rank doublet algebras may offer a concrete and tractable starting point. We hope to report progress in this direction in~\cite{Jiang2027HR2}.

From the broader perspective of the SCFT/VOA correspondence, it would be very significant to obtain a unified and complete picture of the Higgsless landscape. As conjectured in~\cite{Jiang:2026keq}, Higgsless SCFTs naturally divide into two subclasses according to their Coulomb branch dimensions: theories whose Coulomb branch dimensions are all fractional should correspond to rational VOAs, whereas those involving at least one integer Coulomb branch dimension should correspond to strongly finite, non-rational VOAs. Both regimes merit deeper exploration toward a complete SCFT/VOA framework, at least within the Higgsless world. On the 4d side, it would be natural to classify the remaining Higgsless AD theories and identify their associated VOAs. Conversely, on the 2d side, it is tempting to ask which subclass of higher-rank doublet algebras $\cA(\fkg, p)$ admits a 4d SCFT origin. An illustrative example beyond Argyres-Douglas and Lagrangian SCFTs is given by the rank-one frozen theory, whose associated VOA is given by $\cA(A_1, 4)\equiv \cA(4)$ \cite{Jiang:2026nby}. Identifying the full set of pairs $(\fkg, p)$ with a 4d realization could reveal deeper connections between the two sides and uncover new structures in strongly coupled quantum field theories.

\acknowledgments

   This work was supported by the startup grant at SIMIS and the Shanghai Pujiang Program (No. 25PJA128).
We acknowledge the assistance of AI tools with computations and language improvement.

\bigskip

   \appendix

\section{Simple Lie algebra data}\label{Liealgs}

\subsection{General properties}

Consider a simple Lie algebra $\fkg$ of rank $r \equiv \operatorname{rank} \fkg$. We collect the basic invariants for all simple Lie algebras ($A, B, C, D, E, F, G$) in Table~\ref{tab:simple-data}.

\begin{table}[htbp]
\centering\ADLinactivate
\renewcommand{\arraystretch}{1.5}
\setlength{\tabcolsep}{4pt}
\resizebox{\linewidth}{!}{%
\begin{tabular}{|c|c|c|c|c|c|c|c|c|}
\hline
$\fkg$ & $r^\vee$ & $\dim \fkg$ & $r$ & $h$ & $h^\vee$ & Cas & $Z$ & $W$ \\
\hline
$A_{N-1}$ & 1 & $N^2-1$ & $N-1$ & $N$ & $N$ & $2, 3, \dots, N$ & $\bZ_N$ & $S_N$ \\
$B_K$ & 2 & $2K^2+K$ & $K$ & $2K$ & $2K-1$ & $2, 4, \dots, 2K$ & $\bZ_2$ & $S_K \ltimes (\bZ_2)^K$ \\
$C_K$ & 2 & $2K^2+K$ & $K$ & $2K$ & $K+1$ & $2, 4, \dots, 2K$ & $\bZ_2$ & $S_K \ltimes (\bZ_2)^K$ \\
$D_K$ & 1 & $2K^2-K$ & $K$ & $2K-2$ & $2K-2$ & $2, 4, \dots, 2K-2, K$ &
$\begin{cases}
\bZ_2 \times \bZ_2, & K \text{ even} \\
\bZ_4, & K \text{ odd}
\end{cases}$ & $S_K \ltimes (\bZ_2)^{K-1}$ \\
$E_6$ & 1 & 78 & 6 & 12 & 12 & $2, 5, 6, 8, 9, 12$ & $\bZ_3$ & $W(E_6)$ \\
$E_7$ & 1 & 133 & 7 & 18 & 18 & $2, 6, 8, 10, 12, 14, 18$ & $\bZ_2$ & $W(E_7)$ \\
$E_8$ & 1 & 248 & 8 & 30 & 30 & $2, 8, 12, 14, 18, 20, 24, 30$ & $1$ & $W(E_8)$ \\
$F_4$ & 2 & 52 & 4 & 12 & 9 & $2, 6, 8, 12$ & $1$ & $W(F_4)$ \\
$G_2$ & 3 & 14 & 2 & 6 & 4 & $2, 6$ & $1$ & $W(G_2) \cong D_6$ \\
\hline
\end{tabular}%
}
\caption{Basic data for all simple Lie algebras. Here $r$ is the rank, $h,h^\vee$ are the Coxeter and dual Coxeter numbers, $r^\vee$ is the lacing number, Cas lists the degrees of the Casimir invariants, $Z$ is the center of the simply connected group, and $W$ denotes the Weyl group.}
\label{tab:simple-data}
\end{table}

Let $\alpha_i$ ($1 \le i \le r$) be the simple roots and define the corresponding simple coroots by
\be
\alpha_i^\vee = \frac{2\alpha_i}{(\alpha_i, \alpha_i)}.
\ee
Here we normalize the invariant inner product so that every long root has length squared $2$, and write $\|x\|^2 = (x,x)$ for weights and roots. For non-simply-laced algebras, short roots have length squared $2/r^\vee$, where the lacing number is $r^\vee=2$ for $B_K, C_K, F_4$ and $r^\vee=3$ for $G_2$ (while $r^\vee=1$ and $\alpha_i^\vee = \alpha_i$ for simply-laced $A, D, E$). The Cartan matrix $C$, fundamental weights $\omega_i$, and fundamental coweights $\omega_i^\vee$ satisfy
\be
C_{ij} = (\alpha_i, \alpha_j^\vee) = \frac{2(\alpha_i, \alpha_j)}{(\alpha_j, \alpha_j)}, \qquad
(\omega_i, \alpha_j^\vee) = \delta_{ij}, \qquad
(\omega_i^\vee, \alpha_j) = \delta_{ij},
\ee
with $\omega_i^\vee = \frac{2}{(\alpha_i, \alpha_i)}\,\omega_i$. They are related by
\be
\alpha_i = \sum_{j=1}^r C_{ij}\,\omega_j, \qquad
\alpha_i^\vee = \sum_{j=1}^r C_{ji}\,\omega_j^\vee.
\ee

The matrix $A = 2I - C$ has eigenvalues $2\cos\!\big(\pi(d_i - 1)/h\big)$, where $d_i$ are the degrees of the fundamental Casimir invariants, whose multiset is denoted by $\operatorname{Cas}(\fkg)$. The Weyl group $W$, generated by the simple reflections $s_i(x) = x - (x, \alpha_i^\vee)\alpha_i$, has order
\be
|W| = \prod_{i=1}^r d_i.
\ee

The root, coroot, weight, and coweight lattices are defined by
\beqn
Q(\fkg) &=& \sum_{i=1}^r \bZ \alpha_i, \qquad
Q^\vee(\fkg) = \sum_{i=1}^r \bZ \alpha_i^\vee, \\
P(\fkg) &=& \sum_{i=1}^r \bZ \omega_i, \qquad
P^\vee(\fkg) = \sum_{i=1}^r \bZ \omega_i^\vee,
\eeqn
with non-negative cones
\be
Q_+(\fkg) = \sum_{i=1}^r \bZ_{\ge 0} \alpha_i, \qquad
P_+(\fkg) = \sum_{i=1}^r \bZ_{\ge 0} \omega_i,
\ee
corresponding to the positive root cone and the set of dominant integral weights, respectively.

The root system $\Delta(\fkg)$ consists of all vectors obtained from the simple roots via Weyl reflections, and the set of positive roots is $\Delta_+(\fkg) = \Delta(\fkg) \cap Q_+(\fkg)$ (for simply-laced $\fkg$, this reduces to $\Delta(\fkg) = \{\alpha \in Q(\fkg) \mid (\alpha, \alpha) = 2\}$). We write $\alpha > 0$ as shorthand for $\alpha \in \Delta_+(\fkg)$.

These lattices and root counts satisfy
\be
P/Q \cong P^\vee/Q^\vee \cong Z, \qquad
|Z| = \det C, \qquad
|\Delta| = \dim \fkg - \operatorname{rank} \fkg = r h, \qquad
|\Delta_+| = \frac{r h}{2},
\ee
where $Z$ is the center of the simply connected Lie group associated to $\fkg$, and we have used the identity
\be
\dim \fkg = r(h+1).
\ee

The Weyl vector $\rho$ and dual Weyl vector $\rho^\vee$ are defined by
\be
\rho = \frac{1}{2} \sum_{\alpha \in \Delta_+} \alpha = \sum_{i=1}^r \omega_i, \qquad
\rho^\vee = \frac{1}{2} \sum_{\alpha \in \Delta_+} \alpha^\vee = \sum_{i=1}^r \omega_i^\vee,
\ee
so that $(\rho, \alpha_i^\vee) = 1$ and $(\rho^\vee, \alpha_i) = 1$. The Weyl vector obeys the Freudenthal--de Vries strange formula,
\be
12(\rho, \rho) = {h^\vee \dim \fkg}{ } = {r h^\vee(h+1)}{ },\quad
12(\rho^\vee,\rho^\vee) = r^\vee\,{}^L h^\vee\dim\mathfrak{g} = r r^\vee\,{}^L h^\vee(h+1), \qquad
\ee
and
\be
24(\rho,\rho^\vee) = r\bigl(h(h+2) + r^\vee h^\vee\,{}^L h^\vee\bigr) ,
\ee
where ${}^L h^\vee$ is the dual Coxeter number of the Langlands dual of $\fkg$.

Expanding any positive root $\alpha \in \Delta_+$ in the simple root basis yields
\be
\alpha = \sum_{i=1}^r c_i \alpha_i, \qquad \operatorname{ht}(\alpha) = \sum_{i=1}^r c_i = (\alpha, \rho^\vee),
\ee
where $c_i \in \bZ_{\ge 0}$ and $\operatorname{ht}(\alpha)$ is the height of $\alpha$. The \emph{highest root} $\theta \in \Delta_+$ is the unique root of maximal height; it is the highest weight of the adjoint representation and is always a long root, so $(\theta, \theta) = 2$ and $\theta^\vee = \theta$. Expanding $\theta$ in simple roots and simple coroots defines the Kac marks $a_i$ and comarks (dual Kac labels) $a_i^\vee$:
\be
\theta = \sum_{i=1}^r a_i \alpha_i = \sum_{i=1}^r a_i^\vee \alpha_i^\vee, \qquad
a_i^\vee = \frac{(\alpha_i, \alpha_i)}{2}\, a_i,
\ee
which determine the Coxeter number $h$ and dual Coxeter number $h^\vee$ via
\be
\operatorname{ht}(\theta) = (\theta, \rho^\vee) = \sum_{i=1}^r a_i = h - 1, \qquad
(\theta, \rho) = \sum_{i=1}^r a_i^\vee = h^\vee - 1.
\ee

In the following subsection, we realize the simple roots explicitly by embedding them into Euclidean space with an orthonormal basis $(e_i, e_j) = \delta_{ij}$. In the Dynkin diagrams below, arrows point from long roots to short roots.

\bigskip

\tikzset{
  dynkin/.style={
    circle,
    draw=black,
    fill=white,
    thick,
    inner sep=0pt,
    minimum size=6pt
  },
  dynkin line/.style={thick},
  dynkin label/.style={font=\small}
}

\subsection{Detailed properties for $ABCDEFG$}

\subsubsection{$\fkg = A_{N-1}$ ($N \ge 2$)}

The simple roots are
\be\nonumber
\alpha_i = e_i - e_{i+1}, \qquad (1 \le i \le N-1).
\ee

The fundamental weights are
\be\nonumber
\omega_j = e_1 + \dots + e_j - \frac{j}{N}(e_1 + \dots + e_N), \qquad (1 \le j \le N-1).
\ee

The Weyl vector and highest root are
\be\nonumber
\rho = \frac{1}{2} \sum_{\alpha \in \Delta_+} \alpha = \left( \frac{N-1}{2}, \frac{N-3}{2}, \dots, \frac{1-N}{2} \right) = \sum_{i=1}^N \left( \frac{N+1}{2} - i \right) e_i,
\ee
\be
\theta = \alpha_1 + \alpha_2 + \dots + \alpha_{N-1} = \omega_1 + \omega_{N-1} = e_1 - e_N,
\ee
where for $N=2$ ($A_1$) this reads $\theta = \alpha_1 = 2\omega_1 = e_1 - e_2$. The root system and positive roots are
\be\nonumber
\Delta = \big\{ e_i - e_j \mid 1\le i,j\le N,\ i\ne j \big\}, \qquad
\Delta_+ = \big\{ e_i - e_j \mid 1 \le i < j \le N \big\}.
\ee

The Dynkin diagram and Cartan matrix are
\be
\begin{tikzpicture}[baseline=(current bounding box.center), x=1.0cm, y=1.0cm]
  \node[dynkin, label={[dynkin label]below:$1$}] (1) at (0,0) {};
  \node[dynkin, label={[dynkin label]below:$2$}] (2) at (1,0) {};
  \node[inner sep=4pt] (dots) at (2,0) {$\cdots$};
  \node[dynkin, label={[dynkin label]below:$\scriptstyle N-2$}] (n2) at (3,0) {};
  \node[dynkin, label={[dynkin label]below:$\scriptstyle N-1$}] (n1) at (4,0) {};

  \draw[dynkin line] (1) -- (2) -- (dots) -- (n2) -- (n1);
\end{tikzpicture}
\qquad
C_{A_{N-1}} =
\begin{pmatrix}
 2 & -1 & 0 & \cdots & 0 & 0 \\
-1 & 2 & -1 & \cdots & 0 & 0 \\
 0 & -1 & 2 & \cdots & 0 & 0 \\
 \vdots & \vdots & \vdots & \ddots & \vdots & \vdots \\
 0 & 0 & 0 & \cdots & 2 & -1 \\
 0 & 0 & 0 & \cdots & -1 & 2
\end{pmatrix}.
\ee

\subsubsection{$\fkg = B_K$ ($K \ge 2$)}

The simple roots are ($\alpha_1, \dots, \alpha_{K-1}$ long with $\|\alpha_i\|^2 = 2$; $\alpha_K$ short with $\|\alpha_K\|^2 = 1$)
\be\nonumber
\alpha_i = e_i - e_{i+1}, \qquad (1 \le i \le K-1), \qquad
\alpha_K = e_K,
\ee
with coroots $\alpha_i^\vee = \alpha_i$ ($1 \le i \le K-1$) and $\alpha_K^\vee = 2e_K$. The fundamental weights are
\be\nonumber
\omega_j = e_1 + \dots + e_j, \qquad (1 \le j \le K-1), \qquad
\omega_K = \frac{1}{2}(e_1 + \dots + e_K).
\ee

The Weyl vector and highest root are
\be\nonumber
\rho = \frac{1}{2} \sum_{\alpha \in \Delta_+} \alpha = \left( K - \frac{1}{2}, K - \frac{3}{2}, \dots, \frac{3}{2}, \frac{1}{2} \right) = \sum_{i=1}^K \left( K - i + \frac{1}{2} \right) e_i,
\ee
\be
\theta = \alpha_1 + 2\alpha_2 + \dots + 2\alpha_{K-1} + 2\alpha_K = \alpha_1^\vee + 2\alpha_2^\vee + \dots + 2\alpha_{K-1}^\vee + \alpha_K^\vee = \omega_2 = e_1 + e_2\quad(K\ge3),
\ee
where for $K=2$ ($B_2$) this reads $\theta = \alpha_1 + 2\alpha_2 = 2\omega_2 = e_1 + e_2$. The root system and positive roots are
\be\nonumber
\begin{aligned}
\Delta &= \big\{ \pm e_i \pm e_j \mid 1 \le i < j \le K \big\} \cup \big\{ \pm e_i \mid 1 \le i \le K \big\}, \\
\Delta_+ &= \big\{ e_i \pm e_j \mid 1 \le i < j \le K \big\} \cup \big\{ e_i \mid 1 \le i \le K \big\}.
\end{aligned}
\ee

The Dynkin diagram and Cartan matrix are
\be
\begin{tikzpicture}[baseline=(current bounding box.center), x=1.0cm, y=1.0cm]
  \node[dynkin, label={[dynkin label]below:$1$}] (1) at (0,0) {};
  \node[dynkin, label={[dynkin label]below:$2$}] (2) at (1,0) {};
  \node[inner sep=4pt] (dots) at (2,0) {$\cdots$};
  \node[dynkin, label={[dynkin label]below:$\scriptstyle K-1$}] (k1) at (3,0) {};
  \node[dynkin, label={[dynkin label]below:$\scriptstyle K$}] (k) at (4,0) {};

  \draw[dynkin line] (1) -- (2) -- (dots) -- (k1);
  \draw[dynkin line] (k1.30) -- (k.150);
  \draw[dynkin line] (k1.-30) -- (k.-150);
  \draw[dynkin line] (3.42,0.14) -- (3.58,0) -- (3.42,-0.14);
\end{tikzpicture}
\qquad
C_{B_K} =
\begin{pmatrix}
 2 & -1 & 0 & \cdots & 0 & 0 \\
-1 & 2 & -1 & \cdots & 0 & 0 \\
 0 & -1 & 2 & \cdots & 0 & 0 \\
 \vdots & \vdots & \vdots & \ddots & \vdots & \vdots \\
 0 & 0 & 0 & \cdots & 2 & -2 \\
 0 & 0 & 0 & \cdots & -1 & 2
\end{pmatrix}.
\ee

\subsubsection{$\fkg = C_K$ ($K \ge 2$)}

The simple roots are ($\alpha_1, \dots, \alpha_{K-1}$ short with $\|\alpha_i\|^2 = 1$; $\alpha_K$ long with $\|\alpha_K\|^2 = 2$)
\be\nonumber
\alpha_i = \frac{1}{\sqrt{2}}(e_i - e_{i+1}), \qquad (1 \le i \le K-1), \qquad
\alpha_K = \sqrt{2}\, e_K,
\ee
with coroots $\alpha_i^\vee = \sqrt{2}(e_i - e_{i+1})$ ($1 \le i \le K-1$) and $\alpha_K^\vee = \sqrt{2}\, e_K$. The fundamental weights are
\be\nonumber
\omega_j = \frac{1}{\sqrt{2}}(e_1 + \dots + e_j), \qquad (1 \le j \le K).
\ee

The Weyl vector and highest root are
\be\nonumber
\rho = \frac{1}{2} \sum_{\alpha \in \Delta_+} \alpha = \frac{1}{\sqrt{2}}(K, K-1, \dots, 2, 1) = \frac{1}{\sqrt{2}} \sum_{i=1}^K (K + 1 - i) e_i,
\ee
\be
\theta = 2\alpha_1 + 2\alpha_2 + \dots + 2\alpha_{K-1} + \alpha_K = \alpha_1^\vee + \alpha_2^\vee + \dots + \alpha_K^\vee = 2\omega_1 = \sqrt{2}\, e_1.
\ee

The root system and positive roots are
\be\nonumber
\begin{aligned}
\Delta &= \big\{ \tfrac{1}{\sqrt{2}}(\pm e_i \pm e_j) \mid 1 \le i < j \le K \big\} \cup \big\{ \pm \sqrt{2}\, e_i \mid 1 \le i \le K \big\}, \\
\Delta_+ &= \big\{ \tfrac{1}{\sqrt{2}}(e_i \pm e_j) \mid 1 \le i < j \le K \big\} \cup \big\{ \sqrt{2}\, e_i \mid 1 \le i \le K \big\}.
\end{aligned}
\ee

The Dynkin diagram and Cartan matrix are
\be
\begin{tikzpicture}[baseline=(current bounding box.center), x=1.0cm, y=1.0cm]
  \node[dynkin, label={[dynkin label]below:$1$}] (1) at (0,0) {};
  \node[dynkin, label={[dynkin label]below:$2$}] (2) at (1,0) {};
  \node[inner sep=4pt] (dots) at (2,0) {$\cdots$};
  \node[dynkin, label={[dynkin label]below:$\scriptstyle K-1$}] (k1) at (3,0) {};
  \node[dynkin, label={[dynkin label]below:$ \scriptstyle K$}] (k) at (4,0) {};

  \draw[dynkin line] (1) -- (2) -- (dots) -- (k1);
  \draw[dynkin line] (k1.30) -- (k.150);
  \draw[dynkin line] (k1.-30) -- (k.-150);
  \draw[dynkin line] (3.58,0.14) -- (3.42,0) -- (3.58,-0.14);
\end{tikzpicture}
\qquad
C_{C_K} =
\begin{pmatrix}
 2 & -1 & 0 & \cdots & 0 & 0 \\
-1 & 2 & -1 & \cdots & 0 & 0 \\
 0 & -1 & 2 & \cdots & 0 & 0 \\
 \vdots & \vdots & \vdots & \ddots & \vdots & \vdots \\
 0 & 0 & 0 & \cdots & 2 & -1 \\
 0 & 0 & 0 & \cdots & -2 & 2
\end{pmatrix}.
\ee

\subsubsection{$\fkg = D_K$ ($K \ge 4$)}

The simple roots are
\be\nonumber
\alpha_i = e_i - e_{i+1}, \qquad (1 \le i \le K-1), \qquad
\alpha_K = e_{K-1} + e_K.
\ee

The fundamental weights are
\begingroup
\small
\be\nonumber
\omega_j = e_1 + \dots + e_j, \quad (1 \le j \le K-2), \qquad
\omega_{K-1} = \frac{1}{2}(e_1 + \dots + e_{K-1} - e_K), \qquad
\omega_K = \frac{1}{2}(e_1 + \dots + e_K).
\ee
\endgroup
The Weyl vector and highest root are
\be\nonumber
\rho = \frac{1}{2} \sum_{\alpha \in \Delta_+} \alpha = (K-1, K-2, \dots, 1, 0) = \sum_{i=1}^{K-1} (K-i)e_i,
\ee
\be
\theta = \alpha_1 + 2\alpha_2 + \dots + 2\alpha_{K-2} + \alpha_{K-1} + \alpha_K = \omega_2 = e_1 + e_2.
\ee

The root system and positive roots are
\be\nonumber
\Delta = \big\{ \pm e_i \pm e_j \mid 1 \le i < j \le K \big\}, \qquad
\Delta_+ = \big\{ e_i - e_j, \; e_i + e_j \mid 1 \le i < j \le K \big\}.
\ee

The Dynkin diagram and Cartan matrix are
\be
\begin{tikzpicture}[baseline=(current bounding box.center), x=1.0cm, y=1.0cm]
  \node[dynkin, label={[dynkin label]below:$1$}] (1) at (0,0) {};
  \node[dynkin, label={[dynkin label]below:$2$}] (2) at (1,0) {};
  \node[inner sep=4pt] (dots) at (2,0) {$\cdots$};
  \node[dynkin, label={[dynkin label]below:$\scriptstyle K-3$}] (k3) at (3,0) {};
  \node[dynkin, label={[dynkin label, xshift=-5pt]below:$\scriptstyle K-2$}] (k2) at (4,0) {};
  \node[dynkin, label={[dynkin label]right:$\scriptstyle K-1$}] (k1) at (4.8,0.65) {};
  \node[dynkin, label={[dynkin label]right:$\scriptstyle K$}] (k) at (4.8,-0.65) {};

  \draw[dynkin line] (1) -- (2) -- (dots) -- (k3) -- (k2);
  \draw[dynkin line] (k2) -- (k1);
  \draw[dynkin line] (k2) -- (k);
\end{tikzpicture}
\qquad
C_{D_K} =
\begin{pmatrix}
 2 & -1 & 0 & \cdots & 0 & 0 & 0 \\
-1 & 2 & -1 & \cdots & 0 & 0 & 0 \\
 0 & -1 & 2 & \cdots & 0 & 0 & 0 \\
 \vdots & \vdots & \vdots & \ddots & \vdots & \vdots & \vdots \\
 0 & 0 & 0 & \cdots & 2 & -1 & -1 \\
 0 & 0 & 0 & \cdots & -1 & 2 & 0 \\
 0 & 0 & 0 & \cdots & -1 & 0 & 2
\end{pmatrix}.
\ee

\subsubsection{$\fkg = E_6$}

Embedding the root system into the subspace $x_6 = x_7 = -x_8$ of $\mathbb{R}^8$, the simple roots are
\be\nonumber
\begin{aligned}
\alpha_1 &= \frac{1}{2}(e_1 - e_2 - e_3 - e_4 - e_5 - e_6 - e_7 + e_8), \\
\alpha_2 &= e_1 + e_2, \qquad
\alpha_3 = e_2 - e_1, \qquad
\alpha_4 = e_3 - e_2, \\
\alpha_5 &= e_4 - e_3, \qquad
\alpha_6 = e_5 - e_4.
\end{aligned}
\ee

The fundamental weights are
\be\nonumber
\begin{aligned}
\omega_1 &= \frac{2}{3}(e_8 - e_7 - e_6), \\
\omega_2 &= \frac{1}{2}(e_1 + e_2 + e_3 + e_4 + e_5 - e_6 - e_7 + e_8), \\
\omega_3 &= \frac{1}{2}(-e_1 + e_2 + e_3 + e_4 + e_5) + \frac{5}{6}(e_8 - e_7 - e_6), \\
\omega_4 &= e_3 + e_4 + e_5 + (e_8 - e_7 - e_6), \\
\omega_5 &= e_4 + e_5 + \frac{2}{3}(e_8 - e_7 - e_6), \\
\omega_6 &= e_5 + \frac{1}{3}(e_8 - e_7 - e_6).
\end{aligned}
\ee

The Weyl vector and highest root are
\be\nonumber
\rho = \sum_{i=1}^6 \omega_i = (0, 1, 2, 3, 4, -4, -4, 4),
\ee
\be
\theta = \alpha_1 + 2\alpha_2 + 2\alpha_3 + 3\alpha_4 + 2\alpha_5 + \alpha_6 = \omega_2 = \frac{1}{2}(e_1 + e_2 + e_3 + e_4 + e_5 - e_6 - e_7 + e_8).
\ee

The root system and positive roots are
\begingroup
\footnotesize
\be\nonumber
\begin{aligned}
\Delta(E_6) &= \big\{ \pm e_i \pm e_j \mid 1 \le i < j \le 5 \big\} \\
&\quad \cup \Big\{ \pm \tfrac{1}{2}(e_8 - e_7 - e_6 \pm e_1 \pm e_2 \pm e_3 \pm e_4 \pm e_5) \;\Big|\; \text{even number of minus signs among } e_1,\dots,e_5 \Big\}, \\
\Delta_+(E_6) &= \big\{ e_j \pm e_i \mid 1 \le i < j \le 5 \big\} \\
&\quad \cup \Big\{ \tfrac{1}{2}(e_8 - e_7 - e_6 \pm e_1 \pm e_2 \pm e_3 \pm e_4 \pm e_5) \;\Big|\; \text{even number of minus signs among } e_1,\dots,e_5 \Big\}.
\end{aligned}
\ee
\endgroup
The Dynkin diagram and Cartan matrix are
\be
\begin{tikzpicture}[baseline=(current bounding box.center), x=0.9cm, y=0.9cm]
  \node[dynkin, label={[dynkin label]below:$1$}] (1) at (0,0) {};
  \node[dynkin, label={[dynkin label]below:$3$}] (3) at (1,0) {};
  \node[dynkin, label={[dynkin label]below:$4$}] (4) at (2,0) {};
  \node[dynkin, label={[dynkin label]below:$5$}] (5) at (3,0) {};
  \node[dynkin, label={[dynkin label]below:$6$}] (6) at (4,0) {};
  \node[dynkin, label={[dynkin label]above:$2$}] (2) at (2,1) {};

  \draw[dynkin line] (1) -- (3) -- (4) -- (5) -- (6);
  \draw[dynkin line] (4) -- (2);
\end{tikzpicture}
\qquad\qquad
C_{E_6} =
\begin{pmatrix}
 2 & 0 & -1 & 0 & 0 & 0 \\
 0 & 2 & 0 & -1 & 0 & 0 \\
-1 & 0 & 2 & -1 & 0 & 0 \\
 0 & -1 & -1 & 2 & -1 & 0 \\
 0 & 0 & 0 & -1 & 2 & -1 \\
 0 & 0 & 0 & 0 & -1 & 2
\end{pmatrix}.
\ee

\subsubsection{$\fkg = E_7$}

Embedding the root system into the subspace $x_7 + x_8 = 0$ of $\mathbb{R}^8$, the simple roots are
\be\nonumber
\begin{aligned}
\alpha_1 &= \frac{1}{2}(e_1 - e_2 - e_3 - e_4 - e_5 - e_6 - e_7 + e_8), \\
\alpha_2 &= e_1 + e_2, \qquad
\alpha_3 = e_2 - e_1, \qquad
\alpha_4 = e_3 - e_2, \\
\alpha_5 &= e_4 - e_3, \qquad
\alpha_6 = e_5 - e_4, \qquad
\alpha_7 = e_6 - e_5.
\end{aligned}
\ee

The fundamental weights are
\be\nonumber
\begin{aligned}
\omega_1 &= e_8 - e_7, \\
\omega_2 &= \frac{1}{2}(e_1 + e_2 + e_3 + e_4 + e_5 + e_6) + (e_8 - e_7), \\
\omega_3 &= \frac{1}{2}(-e_1 + e_2 + e_3 + e_4 + e_5 + e_6) + \frac{3}{2}(e_8 - e_7), \\
\omega_4 &= e_3 + e_4 + e_5 + e_6 + 2(e_8 - e_7), \\
\omega_5 &= e_4 + e_5 + e_6 + \frac{3}{2}(e_8 - e_7), \\
\omega_6 &= e_5 + e_6 + (e_8 - e_7), \\
\omega_7 &= e_6 + \frac{1}{2}(e_8 - e_7).
\end{aligned}
\ee

The Weyl vector and highest root are
\be\nonumber
\rho = \sum_{i=1}^7 \omega_i = \left(0, 1, 2, 3, 4, 5, -\frac{17}{2}, \frac{17}{2}\right),
\ee
\be
\theta = 2\alpha_1 + 2\alpha_2 + 3\alpha_3 + 4\alpha_4 + 3\alpha_5 + 2\alpha_6 + \alpha_7 = \omega_1 = e_8 - e_7.
\ee

The root system and positive roots are \footnote{Equivalently, the parity condition on the half-integer roots requires an even total number of minus signs across all eight coordinates $e_1, \dots, e_8$.}
\begingroup
\small
\be\nonumber
\begin{aligned}
\Delta(E_7) &= \big\{ \pm e_i \pm e_j \mid 1 \le i < j \le 6 \big\}
\cup \big\{ \pm(e_8 - e_7) \big\} \\
&\quad \cup \Big\{ \tfrac{1}{2}(\pm e_1 \pm \dots \pm e_6 \pm (e_8 - e_7)) \;\Big|\; \text{odd number of minus signs among } e_1,\dots,e_6 \Big\}, \\
\Delta_+(E_7) &= \big\{ e_j \pm e_i \mid 1 \le i < j \le 6 \big\}
\cup \big\{ e_8 - e_7 \big\} \\
&\quad \cup \Big\{ \tfrac{1}{2}(\pm e_1 \pm \dots \pm e_6 + e_8 - e_7) \;\Big|\; \text{odd number of minus signs among } e_1,\dots,e_6 \Big\}.
\end{aligned}
\ee
\endgroup
The Dynkin diagram and Cartan matrix are
\be
\begin{tikzpicture}[baseline=(current bounding box.center), x=0.9cm, y=0.9cm]
  \node[dynkin, label={[dynkin label]below:$1$}] (1) at (0,0) {};
  \node[dynkin, label={[dynkin label]below:$3$}] (3) at (1,0) {};
  \node[dynkin, label={[dynkin label]below:$4$}] (4) at (2,0) {};
  \node[dynkin, label={[dynkin label]below:$5$}] (5) at (3,0) {};
  \node[dynkin, label={[dynkin label]below:$6$}] (6) at (4,0) {};
  \node[dynkin, label={[dynkin label]below:$7$}] (7) at (5,0) {};
  \node[dynkin, label={[dynkin label]above:$2$}] (2) at (2,1) {};

  \draw[dynkin line] (1) -- (3) -- (4) -- (5) -- (6) -- (7);
  \draw[dynkin line] (4) -- (2);
\end{tikzpicture}
\qquad\qquad
C_{E_7} =
\begin{pmatrix}
 2 & 0 & -1 & 0 & 0 & 0 & 0 \\
 0 & 2 & 0 & -1 & 0 & 0 & 0 \\
-1 & 0 & 2 & -1 & 0 & 0 & 0 \\
 0 & -1 & -1 & 2 & -1 & 0 & 0 \\
 0 & 0 & 0 & -1 & 2 & -1 & 0 \\
 0 & 0 & 0 & 0 & -1 & 2 & -1 \\
 0 & 0 & 0 & 0 & 0 & -1 & 2
\end{pmatrix}.
\ee

\subsubsection{$\fkg = E_8$}

The root system lives in $\mathbb{R}^8$ and consists of the $D_8$ roots together with the half-integer spinor weights. The simple roots are
\be\nonumber
\begin{aligned}
\alpha_1 &= \frac{1}{2}(e_1 - e_2 - e_3 - e_4 - e_5 - e_6 - e_7 + e_8), \\
\alpha_2 &= e_1 + e_2, \qquad
\alpha_3 = e_2 - e_1, \qquad
\alpha_4 = e_3 - e_2, \\
\alpha_5 &= e_4 - e_3, \qquad
\alpha_6 = e_5 - e_4, \qquad
\alpha_7 = e_6 - e_5, \qquad
\alpha_8 = e_7 - e_6.
\end{aligned}
\ee

The fundamental weights are
\beqn
\omega_1 &=& 2e_8, \qquad
\omega_2 = \frac{1}{2}(e_1 + e_2 + e_3 + e_4 + e_5 + e_6 + e_7 + 5e_8), \\
\omega_3 &=& \frac{1}{2}(-e_1 + e_2 + e_3 + e_4 + e_5 + e_6 + e_7 + 7e_8), \quad
\omega_4 = e_3 + e_4 + e_5 + e_6 + e_7 + 5e_8, \\
\omega_5 &=& e_4 + e_5 + e_6 + e_7 + 4e_8, \qquad
\omega_6 = e_5 + e_6 + e_7 + 3e_8, \\
\omega_7 &=& e_6 + e_7 + 2e_8, \qquad
\omega_8 = e_7 + e_8.
\eeqn

The Weyl vector and highest root are
\beqn\nonumber
\rho &=& \sum_{i=1}^8 \omega_i = (0, 1, 2, 3, 4, 5, 6, 23),
\\
\theta &=& 2\alpha_1 + 3\alpha_2 + 4\alpha_3 + 6\alpha_4 + 5\alpha_5 + 4\alpha_6 + 3\alpha_7 + 2\alpha_8 = \omega_8 = e_7 + e_8.
\eeqn

The root system and positive roots are
\begingroup
\small
\be\nonumber
\begin{aligned}
\Delta(E_8) &= \big\{ \pm e_i \pm e_j \mid 1 \le i < j \le 8 \big\}
\cup \Big\{ \tfrac{1}{2}(\pm e_1 \pm e_2 \pm \dots \pm e_8) \,\Big|\, \text{even number of minus signs} \Big\}, \\
\Delta_+(E_8) &= \big\{ e_j \pm e_i \mid 1 \le i < j \le 8 \big\}
\cup \Big\{ \tfrac{1}{2}(\pm e_1 \pm e_2 \pm \dots \pm e_7 + e_8) \,\Big|\, \text{even number of minus signs} \Big\}.
\end{aligned}
\ee
\endgroup
The Dynkin diagram and Cartan matrix are
\be
\begin{tikzpicture}[baseline=(current bounding box.center), x=0.85cm, y=0.85cm]
  \node[dynkin, label={[dynkin label]below:$1$}] (1) at (0,0) {};
  \node[dynkin, label={[dynkin label]below:$3$}] (3) at (1,0) {};
  \node[dynkin, label={[dynkin label]below:$4$}] (4) at (2,0) {};
  \node[dynkin, label={[dynkin label]below:$5$}] (5) at (3,0) {};
  \node[dynkin, label={[dynkin label]below:$6$}] (6) at (4,0) {};
  \node[dynkin, label={[dynkin label]below:$7$}] (7) at (5,0) {};
  \node[dynkin, label={[dynkin label]below:$8$}] (8) at (6,0) {};
  \node[dynkin, label={[dynkin label]above:$2$}] (2) at (2,1) {};

  \draw[dynkin line] (1) -- (3) -- (4) -- (5) -- (6) -- (7) -- (8);
  \draw[dynkin line] (4) -- (2);
\end{tikzpicture}
\qquad\quad
C_{E_8} =
\begin{pmatrix}
 2 & 0 & -1 & 0 & 0 & 0 & 0 & 0 \\
 0 & 2 & 0 & -1 & 0 & 0 & 0 & 0 \\
-1 & 0 & 2 & -1 & 0 & 0 & 0 & 0 \\
 0 & -1 & -1 & 2 & -1 & 0 & 0 & 0 \\
 0 & 0 & 0 & -1 & 2 & -1 & 0 & 0 \\
 0 & 0 & 0 & 0 & -1 & 2 & -1 & 0 \\
 0 & 0 & 0 & 0 & 0 & -1 & 2 & -1 \\
 0 & 0 & 0 & 0 & 0 & 0 & -1 & 2
\end{pmatrix}.
\ee

\subsubsection{$\fkg = F_4$}

The root system lives in $\mathbb{R}^4$. The simple roots are ($\alpha_1, \alpha_2$ long with $\|\alpha_i\|^2 = 2$; $\alpha_3, \alpha_4$ short with $\|\alpha_i\|^2 = 1$)
\be\nonumber
\alpha_1 = e_2 - e_3, \qquad
\alpha_2 = e_3 - e_4, \qquad
\alpha_3 = e_4, \qquad
\alpha_4 = \frac{1}{2}(e_1 - e_2 - e_3 - e_4),
\ee
with coroots $\alpha_1^\vee = e_2 - e_3$, $\alpha_2^\vee = e_3 - e_4$, $\alpha_3^\vee = 2e_4$, and $\alpha_4^\vee = e_1 - e_2 - e_3 - e_4$. The fundamental weights are
\be\nonumber
\begin{aligned}
\omega_1 &= e_1 + e_2, \qquad
\omega_2 = 2e_1 + e_2 + e_3, \\
\omega_3 &= \frac{1}{2}(3e_1 + e_2 + e_3 + e_4), \qquad
\omega_4 = e_1.
\end{aligned}
\ee

The Weyl vector and highest root are
\be\nonumber
\rho = \sum_{i=1}^4 \omega_i = \frac{1}{2}(11, 5, 3, 1),
\ee
\be
\theta = 2\alpha_1 + 3\alpha_2 + 4\alpha_3 + 2\alpha_4 = 2\alpha_1^\vee + 3\alpha_2^\vee + 2\alpha_3^\vee + \alpha_4^\vee = \omega_1 = e_1 + e_2.
\ee

The root system and positive roots are
\be\nonumber
\begin{aligned}
\Delta(F_4) &= \big\{ \pm e_i \pm e_j \mid 1 \le i < j \le 4 \big\}
\cup \big\{ \pm e_i \mid 1 \le i \le 4 \big\}
\cup \big\{ \tfrac{1}{2}(\pm e_1 \pm e_2 \pm e_3 \pm e_4) \big\}, \\
\Delta_+(F_4) &= \big\{ e_i \pm e_j \mid 1 \le i < j \le 4 \big\}
\cup \big\{ e_i \mid 1 \le i \le 4 \big\}
\cup \big\{ \tfrac{1}{2}(e_1 \pm e_2 \pm e_3 \pm e_4) \big\}.
\end{aligned}
\ee

The Dynkin diagram and Cartan matrix are
\be
\begin{tikzpicture}[baseline=(current bounding box.center), x=1.0cm, y=1.0cm]
  \node[dynkin, label={[dynkin label]below:$1$}] (1) at (0,0) {};
  \node[dynkin, label={[dynkin label]below:$2$}] (2) at (1,0) {};
  \node[dynkin, label={[dynkin label]below:$3$}] (3) at (2,0) {};
  \node[dynkin, label={[dynkin label]below:$4$}] (4) at (3,0) {};

  \draw[dynkin line] (1) -- (2);
  \draw[dynkin line] (2.30) -- (3.150);
  \draw[dynkin line] (2.-30) -- (3.-150);
  \draw[dynkin line] (1.42,0.14) -- (1.58,0) -- (1.42,-0.14);
  \draw[dynkin line] (3) -- (4);
\end{tikzpicture}
\qquad\qquad
C_{F_4} =
\begin{pmatrix}
 2 & -1 & 0 & 0 \\
-1 & 2 & -2 & 0 \\
 0 & -1 & 2 & -1 \\
 0 & 0 & -1 & 2
\end{pmatrix}.
\ee

\subsubsection{$\fkg = G_2$}

Embedding the root system into the hyperplane $x_1 + x_2 + x_3 = 0$ of $\mathbb{R}^3$, the simple roots are ($\alpha_1$ short with $\|\alpha_1\|^2 = \frac{2}{3}$; $\alpha_2$ long with $\|\alpha_2\|^2 = 2$)
\be\nonumber
\alpha_1 = \frac{1}{\sqrt{3}}(e_1 - e_2), \qquad
\alpha_2 = \frac{1}{\sqrt{3}}(-2e_1 + e_2 + e_3),
\ee
with coroots $\alpha_1^\vee = \sqrt{3}(e_1 - e_2)$ and $\alpha_2^\vee = \frac{1}{\sqrt{3}}(-2e_1 + e_2 + e_3)$. The fundamental weights are
\be\nonumber
\omega_1 = \frac{1}{\sqrt{3}}(-e_2 + e_3), \qquad
\omega_2 = \frac{1}{\sqrt{3}}(-e_1 - e_2 + 2e_3).
\ee

The Weyl vector and highest root are
\be\nonumber
\rho = \omega_1 + \omega_2 = \frac{1}{\sqrt{3}}(-1, -2, 3),
\ee
\be
\theta = 3\alpha_1 + 2\alpha_2 = \alpha_1^\vee + 2\alpha_2^\vee = \omega_2 = \frac{1}{\sqrt{3}}(-e_1 - e_2 + 2e_3).
\ee

The root system and positive roots are
\begingroup
\small
\be\nonumber
\begin{aligned}
\Delta(G_2) &= \big\{ \tfrac{1}{\sqrt{3}}(e_i - e_j) \mid 1\le i,j\le 3,\ i\ne j \big\}
\cup \big\{ \pm \tfrac{1}{\sqrt{3}}(2e_i - e_j - e_k) \mid \{i,j,k\} = \{1,2,3\} \big\}, \\
\Delta_+(G_2) &= \tfrac{1}{\sqrt{3}} \Big\{ e_1 - e_2,\; e_3 - e_1,\; e_3 - e_2,\;
-2e_1 + e_2 + e_3,\; e_1 - 2e_2 + e_3,\; -e_1 - e_2 + 2e_3 \Big\}.
\end{aligned}
\ee
\endgroup
The Dynkin diagram and Cartan matrix are
\be
\begin{tikzpicture}[baseline=(current bounding box.center), x=1.1cm, y=1.0cm]
  \node[dynkin, label={[dynkin label]below:$1$}] (1) at (0,0) {};
  \node[dynkin, label={[dynkin label]below:$2$}] (2) at (1,0) {};

  \draw[dynkin line] (1) -- (2);
  \draw[dynkin line] (1.42) -- (2.138);
  \draw[dynkin line] (1.-42) -- (2.-138);
  \draw[dynkin line] (0.58,0.16) -- (0.42,0) -- (0.58,-0.16);
\end{tikzpicture}
\qquad\qquad
C_{G_2} =
\begin{pmatrix}
 2 & -1 \\
-3 & 2
\end{pmatrix}.
\ee

\section{$\cN=1$ Lagrangian for $\mathcal{T}_{m,s} $}
\label{app:lagrangian}


In this appendix, we provide a detailed discussion of the four-dimensional $\cN=1$ Lagrangian realization of the Argyres-Douglas theory $\mathcal{T}_{m,s}=(A_{2s},D_N)$ proposed in~\cite{Agarwal:2017roi}, and derive its full superconformal index.

\subsection{The UV $\cN=2$ SCFT}

\label{sec:tms-uv}

We fix positive integers $m,s\in\mathbb{Z}_{>0}$ and for convenience set
\be\label{eq:tms-parameters}
  N = (2s+1)m+1, \qquad K = N-1 = (2s+1)m, \qquad d = 2m+1.
\ee
  Throughout, $\USp(2r)$ denotes the compact symplectic group of rank~$r$.

The UV starting point is a four-dimensional $\cN=2$ superconformal linear orthosymplectic quiver with $s$ pairs of gauge nodes terminated by a flavor node on the right:

\begin{center}
\begin{tikzpicture}[scale=.92,transform shape,
  gauge/.style={circle,draw=black,minimum size=0.96cm,inner sep=0pt,
                font=\small,outer sep=0pt},
  soNode/.style={gauge,fill=orange!15},
  uspNode/.style={gauge,fill=blue!10},
  flavor/.style={rectangle,draw=black,fill=green!12,minimum size=0.96cm,
                 inner sep=0pt,font=\small,outer sep=0pt},
  dots/.style={inner sep=2pt,font=\small},
  link/.style={thick,draw=black},
  edgeLabel/.style={above,inner sep=1.5pt,font=\scriptsize}]
  \node[soNode] (o1) at (0.00,0) {$O_1$};
  \node[uspNode] (s1) at (1.72,0) {$S_1$};
  \node[dots] (d1) at (2.90,0) {$\cdots$};
  \node[soNode] (a) at (4.08,0) {$O_\ell$};
  \node[uspNode] (b) at (5.80,0) {$S_\ell$};
  \node[soNode] (c) at (7.52,0) {$O_{\ell+1}$};
  \node[uspNode] (d) at (9.32,0) {$S_{\ell+1}$};
  \node[dots] (d2) at (10.50,0) {$\cdots$};
  \node[soNode] (u) at (11.68,0) {$O_s$};
  \node[uspNode] (w) at (13.40,0) {$S_s$};
  \node[flavor] (z) at (15.12,0) {$F$};
  \draw[link] (o1)--node[edgeLabel]{$Q_1$}(s1)--(d1)--(a)
     --node[edgeLabel]{$Q_\ell$}(b)--node[edgeLabel]{$P_\ell$}(c)
     --node[edgeLabel]{$Q_{\ell+1}$}(d)--(d2)--(u)
     --node[edgeLabel]{$Q_s$}(w)--node[edgeLabel]{$H$}(z);
\end{tikzpicture}
\end{center}

The gauge factors are
\be\label{eq:tms-nodes}
  O_\ell = \SO\big(2(2\ell-1)m+2\big), \qquad
  S_\ell = \USp(4m\ell) \qquad (1\le\ell\le s),
\ee
and the terminal flavor symmetry is
\be\label{FSO}
  F = \SO(2N).
\ee

We denote the defining-representation dimensions of $O_\ell$ and $S_\ell$ by $o_\ell$ and $b_\ell$, which are also twice the corresponding ranks, with boundary values fixed by the ends of the quiver:
\be
  o_\ell = 2(2\ell-1)m+2, \qquad b_\ell = 4m\ell, \qquad b_0 = 0, \qquad o_{s+1} = 2N.
\ee

The total gauge group is
\be
  G = \prod_{\ell=1}^s (O_\ell\times S_\ell),
\ee
and we write $v\in G$ as shorthand for a single gauge factor $v\in\{O_1,S_1,\dots,O_s,S_s\}$.

Each link of the quiver represents a bifundamental half-hypermultiplet, which is possible because the tensor product of a real orthogonal vector $\bm{V}$ with a pseudoreal symplectic fundamental $\bm{F}$ is pseudoreal. Explicitly,
\be\label{eq:tms-links}
  Q_\ell \in \bm{V}_{O_\ell}\otimes\bm{F}_{S_\ell} \quad (1\le\ell\le s), \qquad
  P_\ell \in \bm{F}_{S_\ell}\otimes\bm{V}_{O_{\ell+1}} \quad (1\le\ell<s), \qquad
  H \in \bm{F}_{S_s}\otimes\bm{V}_F.
\ee

To verify conformality of the parent $\cN=2$ theory, normalize the Dynkin index $T_v(\cR)$ of a representation $\cR$ by
\be
\begin{aligned}
  T_{\SO(2\sfr)}(\bm{V}) &= 1, &\qquad T_{\SO(2\sfr)}(\adj) &= 2\sfr-2, \\
  T_{\USp(2\sfr)}(\bm{F}) &= \tfrac{1}{2}, &\qquad T_{\USp(2\sfr)}(\adj) &= \sfr+1.
\end{aligned}
\ee

Because each half-hypermultiplet consists of a single $\cN=1$ chiral multiplet and each $\cN=2$ vector multiplet contains an $\cN=1$ vector multiplet and an adjoint $\cN=1$ chiral multiplet, the one-loop beta function vanishes at node $v$ precisely when
\be\label{eq:tms-beta}
  2T_v(\adj) = \sum_{X\text{ at }v} T_v(\cR_X),
\ee
counting the multiplicity from the neighboring node of each link $X$. This holds at every gauge node since $b_{\ell-1}+b_\ell = 8m\ell-4m = 2(o_\ell-2)$ at $O_\ell$ and $\tfrac{1}{2}(o_\ell+o_{\ell+1}) = 4m\ell+2 = b_\ell+2$ at $S_\ell$. \footnote{When $m=1$, $O_1=\SO(4)\cong(\SU(2)\times\SU(2))/\mathbb Z_2$ has two $\mathfrak{su}(2)$ factors, and~\eqref{eq:tms-beta} holds for each factor separately because $\bm{V}=(\bm{2},\bm{2})$ has index $1$ under either $\mathfrak{su}(2)$.}

Since the nilpotent deformation below preserves only $\cN=1$ supersymmetry, we rewrite the UV theory in $\cN=1$ language. At each gauge node $v$, the $\cN=2$ vector multiplet decomposes into an adjoint chiral multiplet $\Phi_v$ and an $\cN=1$ vector multiplet, whose field-strength chiral spinor superfield will be denoted by $\Lambda_v$ (with lowest component given by the gaugino $\lambda_v$).

Choosing an orthonormal basis at $O_\ell$ and a nondegenerate skew-symmetric form $\Omega_\ell^T=-\Omega_\ell$ at $S_\ell$, the Lie algebra conditions read
\be\label{eq:tms-adjoints}
  \Phi_{O_\ell}^T = -\Phi_{O_\ell}, \qquad
  \Phi_{S_\ell}^T\Omega_\ell = -\Omega_\ell\Phi_{S_\ell}
  \ \Longleftrightarrow\
  (\Omega_\ell\Phi_{S_\ell})^T = \Omega_\ell\Phi_{S_\ell}.
\ee

In the canonical symplectic basis,
\be\label{eq:tms-symplectic-block}
  \Omega_\ell = \bpm 0 & I \\ -I & 0 \epm, \qquad
  \Phi_{S_\ell} = \bpm A & B \\ C & -A^T \epm, \qquad
  B^T = B, \quad C^T = C.
\ee

Each half-hypermultiplet link is a single $\cN=1$ chiral multiplet. For an internal link $X^{ia}$ carrying orthogonal index $i$ and symplectic index $a$, the moment maps at its two endpoints are
\be\label{eq:tms-link-maps}
  (\mu_{O,X})^{ij} = X^{ia}\Omega_{ab}X^{jb}, \qquad
  (\mu_{S,X})^{ab} = \delta_{ij}X^{ia}X^{jb},
\ee
which share the index symmetries of $\Phi_{O_\ell}$ and $\Omega_\ell\Phi_{S_\ell}$, respectively. For the terminal link $H$, we abbreviate $\Omega=\Omega_s$ and $\Phi=\Phi_{S_s}$; its gauge and flavor moment maps are
\be\label{muFH}
  (\mu_F)^{AB} = H^{aA}\Omega_{ab}H^{bB}, \qquad
  (\mu_{S_s,H})^{ab} = H^{aA}g_{AB}H^{bB},
\ee
where $a,b$ are $S_s$ gauge indices, $A,B$ are $F$ flavor indices, and $g$ is the invariant symmetric bilinear form on $\bm{V}_F$.

The $\cN=2$ superpotential couples each adjoint chiral multiplet to the moment maps at its node:
\be\label{eq:parentW}
  W_{\cN=2} = \Wlink + \tr(\Phi\mu_{S_s,H}), \qquad
  \Wlink = \sum_{E=Q_\ell,P_\ell}\ \sum_{v\in\partial E} \sigma_{vE}\,\tr(\Phi_v\mu_{v,E}),
\ee
where $\partial E$ denotes the two gauge nodes connected by the internal link $E$, $\sigma_{vE}=\pm 1$ fixes relative signs, and $\tr$ denotes the invariant bilinear pairing between an adjoint field and the corresponding moment map.

\subsection{Nilpotent Higgsing}

\label{sec:tms-nilpotent}

Following~\cite{Maruyoshi:2016aim,Agarwal:2017roi}, we deform the parent theory by introducing a gauge-singlet chiral multiplet $M$ in the adjoint representation of $F=\SO(2N)$, adding $\Delta W = \tr(M\mu_F)$ to~\eqref{eq:parentW}, and giving $M$ a principal nilpotent vacuum expectation value in the complexified flavor Lie algebra $\fkf=\mathfrak{so}(2N)_{\mathbb{C}}$.

In $\mathfrak{so}(2N)_{\mathbb{C}}$, the principal nilpotent orbit corresponds to the partition $[2K+1,1]$. Let $V_j$ denote the $(2j+1)$-dimensional spin-$j$ representation of the associated principal $\mathfrak{sl}_2\subset\fkf$. Under this $\mathfrak{sl}_2$, the flavor vector representation and terminal link decompose as
\be\label{Lmd2V}
  V \equiv \bm{V}_F \cong V_K \oplus V_0, \qquad
  H \in \bm{F}_{S_s}\otimes(V_K\oplus V_0).
\ee

Fix an $\mathfrak{sl}_2$ triple $(e,h,f)$ in $\fkf=\mathfrak{so}(V,g)$ with $e$ principal nilpotent (the lowering operator $f$ is distinct from the flavor algebra $\fkf$), obeying
\be\label{eq:tms-sl2}
  [h,e] = 2e, \qquad [h,f] = -2f, \qquad [e,f] = h.
\ee

We choose a weight basis $\{v_{-K},\dots,v_K\}$ of $V_K$ together with a unit vector $v_\star$ spanning $V_0$, so that $e$ acts along the two Jordan chains as follows
\be\label{eq:chains}
  v_{-K}\xrightarrow{\;e\;}v_{-K+1}\xrightarrow{\;e\;}\cdots
  \xrightarrow{\;e\;}v_{K-1}\xrightarrow{\;e\;}v_K\xrightarrow{\;e\;}0,
  \qquad v_\star\xrightarrow{\;e\;}0.
\ee

Concretely, the symmetric form $g$ and the action of the generators $(e,h,f)$ on $V\cong\mathbb{C}^{2N}$ are given by
\be\label{eq:triple}
\begin{aligned}
  g(v_i,v_r) &= (-1)^{K-i}\delta_{i+r,0}, &
  g(v_\star,v_\star) &= 1, &
  g(v_i,v_\star) &= 0, \\
  h v_i &= 2i\,v_i, &
  e v_i &= v_{i+1}, &
  f v_i &= (K+i)(K-i+1)v_{i-1},\qquad
\end{aligned}
\ee
with $v_{\pm(K+1)}=0$ and $e v_\star = h v_\star = f v_\star = 0$. One checks directly that $g$ is symmetric (since $K\in\mathbb{Z}$) and that $g(Xu,w)+g(u,Xw)=0$ for $X\in\{e,h,f\}$.

The form $g$ identifies $\Lambda^2 V$ equivariantly with $\fkf$ via
\be\label{Xuwsd}
  X\colon \Lambda^2 V \longrightarrow \fkf, \qquad
  u\wedge w \longmapsto X_{u\wedge w}, \qquad
  X_{u\wedge w}(z) = g(w,z)u - g(u,z)w \quad (u,w,z\in V),
\ee
which satisfies $[Y,X_{u\wedge w}] = X_{(Yu)\wedge w}+X_{u\wedge(Yw)}$ for all $Y\in\fkf$. Taking the exterior square of~\eqref{Lmd2V}, and noting that permutation acts on $V_j\subset V_K\otimes V_K$ by $(-1)^{2K-j}=(-1)^j$, we obtain the $\mathfrak{sl}_2$ branching of the adjoint representation:
\be\label{eq:branchadj}
  \fkf \cong \Lambda^2 V
  \ \cong\
  \underbrace{V_1\oplus V_3\oplus\cdots\oplus V_{2K-1}}_{\Lambda^2 V_K}
  \ \oplus\ \underbrace{V_K'}_{V_K\otimes V_0}.
\ee

Notice that the spins $\{1,3,\dots,2K-1,K\}$ appearing in~\eqref{eq:branchadj} are precisely the exponents of $D_N$, counted with multiplicity (when $K$ is odd, spin $K$ occurs twice; we distinguish the mixed summand $V_K\otimes V_0$ by a prime).

In each spin-$j$ summand of~\eqref{eq:branchadj}, choose a weight basis $\{t_{j,a}\}_{-j\le a\le j}$ with $[h,t_{j,a}]=2a\,t_{j,a}$. Since $\ad e$ raises $a$ by $1$ and $\ad f$ lowers $a$ by $1$ \footnote{Note that the adjoint action is $(\ad x)y:=[x,y]$.}, the image $[e,\fkf]$ spans all weights with $a>-j$, while $\ker(\ad f)$ is spanned by the lowest-weight vectors $t_{j,-j}$. This yields the Slodowy decomposition
\be\label{eq:slodowy}
  \fkf = [e,\fkf] \oplus \ker(\ad f), \qquad
  \dim\ker(\ad f) = K+1 = N.
\ee

Here $[e,\fkf]$ is the tangent space at $e$ to the nilpotent orbit $\bO_e=\operatorname{Ad}(F_{\mathbb{C}})\cdot e$, and $\cS_f = e + \ker(\ad f)$ is the transverse Slodowy slice. Therefore, we can expand $M$ around the nonzero nilpotent vev $\EV{M}=u_{\mathrm{nil}}e$ ($u_{\mathrm{nil}}\ne 0$) as
\be\label{eq:tms-vev}
  M = u_{\mathrm{nil}}e + \delta M, \qquad
  \delta M = \delta M_\parallel + \delta M_\perp, \qquad
  \delta M_\parallel \in [e,\fkf], \qquad \delta M_\perp \in \ker(\ad f).
\ee

The orbit fluctuations $\delta M_\parallel$ couple to components $\tr([Y,e]\mu_F)$ of $\mu_F$ that recombine with the broken flavor currents via $\bar D^2\mathcal{J}_Y\propto u_{\mathrm{nil}}\tr([Y,e]\mu_F)$ for $Y\in \fkf$, and decouple as free Goldstone multiplets. See~\cite{Maruyoshi:2016aim} for discussions.

Therefore, we only need to consider the transverse fluctuations $\delta M_\perp\in\ker(\ad f)$. Setting $\cJ=\{1,3,\dots,2K-1\}$, we expand
\be\label{eq:slice}
  M = u_{\mathrm{nil}}e + \delta M_\perp, \qquad
  \delta M_\perp = \sum_{j\in\cJ} M_j\,t_{j,-j} + \Mpf\,t'_{K,-K} \in \ker(\ad f).
\ee

Because $f|_{V_K}$ is a single Jordan block satisfying $g(f^j u,w)=(-1)^j g(u,f^j w)$, its odd powers lie in $\fkf\cap\ker(\ad f)$ and have $h$-weight $-2j$; we therefore choose $t_{j,-j}=f^j$ for $j\in\cJ$. For the mixed block $V'_K$, \eqref{Xuwsd} gives $t'_{K,-K}=X_{v_{-K}\wedge v_\star}$, which acts on the basis of $V$ as
\be\label{eq:tmixed}
  t'_{K,-K}v_K = -v_\star, \qquad
  t'_{K,-K}v_\star = v_{-K}, \qquad
  t'_{K,-K}v_i = 0 \quad (-K\le i<K).
\ee

Let us now integrate out the massive components of the terminal link $H\in U\otimes V$, where $U=\mathbb{C}^{4ms}$ carries the symplectic form $\Omega=\Omega_s$. For commuting $S_s$-fundamentals $x,y$, define the skew pairing $\pair{x}{y}=x^T\Omega y=-\pair{y}{x}$, and normalize the terminal superpotential contractions by
\be\label{eq:tms-pairings}
  \tr(M\mu_F) = \tfrac{1}{2}(gM)_{AB}(\mu_F)^{AB}, \qquad
  \tr(\Phi\mu_{S_s,H}) = \tfrac{1}{2}(\Omega\Phi)_{ab}(\mu_{S_s,H})^{ab}.
\ee

Since $M\in\fkf$ is $g$-skew ($(gM)^T=-gM$) and $\Omega\Phi$ is symmetric by~\eqref{eq:tms-adjoints}, both tensor products $\Omega\otimes(gM)$ and $(\Omega\Phi)\otimes g$ define symmetric quadratic forms on $U\otimes V$. Substituting~\eqref{eq:slice} into~\eqref{eq:tms-pairings} splits the terminal superpotential into three pieces:
\beqn
  W_H &=& \tfrac{1}{2}H^T\big[\Omega\otimes(gM) + (\Omega\Phi)\otimes g\big]H \nonumber\\
      &=& \underbrace{\tfrac{1}{2}u_{\mathrm{nil}}\,H^T[\Omega\otimes(ge)]H}_{W_1}
       + \underbrace{\tfrac{1}{2}H^T[\Omega\otimes(g\delta M_\perp)]H}_{W_2}
       + \underbrace{\tfrac{1}{2}H^T[(\Omega\Phi)\otimes g]H}_{W_3}.
  \label{eq:WH}
\eeqn

Expanding $H$ in the basis $\{v_{\sfi}\}_{\sfi\in\cI}$ of $V$ with $\cI=\{-K,\dots,K,\star\}$ as
\be
  H = \sum_{\sfi\in\cI} H_{\sfi}\otimes v_{\sfi},
\ee
the upper-index components of $\mu_F$ in~\eqref{muFH} are $(\mu_F)^{\sfi\sfj}=\pair{H_{\sfi}}{H_{\sfj}}$, so~\eqref{eq:tms-pairings} becomes
\be\label{eq:tms-flavor-trace}
  \tr(M\mu_F) = \frac{1}{2}\sum_{\sfi,\sfj\in\cI} g(v_{\sfi},Mv_{\sfj})\pair{H_{\sfi}}{H_{\sfj}}
  = \frac{1}{2}\sum_{\sfi,\sfj\in\cI} g(v_{\sfi},Mv_{\sfj})(\mu_F)^{\sfi\sfj}.
\ee

We now evaluate $W_1$, $W_2$, and $W_3$ in turn:
\begin{enumerate}
\item \emph{Mass terms ($W_1$).} Since $g(v_i,ev_r)=(-1)^{K-i}\delta_{i+r,-1}$ from~\eqref{eq:triple}, setting $M=u_{\mathrm{nil}}e$ in~\eqref{eq:tms-flavor-trace} gives
\be\label{eq:pairs}
  W_1 = u_{\mathrm{nil}}\sum_{i=-K}^{-1} (-1)^{K-i}\pair{H_i}{H_{-1-i}},
\ee
which pairs the $2K$ fundamentals $(H_{-K},H_{K-1}),\dots,(H_{-1},H_0)$ into $K$ massive pairs and leaves precisely two massless $S_s$-fundamentals corresponding to $\ker e = \operatorname{span}\{v_K,v_\star\}$:
\be\label{eq:modes}
  q = H_K, \qquad q' = H_\star, \qquad q,q'\in\bm{F}_{S_s}.
\ee

\item \emph{Transverse singlet couplings ($W_2$).} Substituting $\delta M_\perp$ from~\eqref{eq:slice} into~\eqref{eq:tms-flavor-trace} projects $\mu_F$ onto its highest-weight components in each $\mathfrak{sl}_2$ summand:
\be\label{eq:projecttrace}
  W_2 = \tr(\delta M_\perp\mu_F)
      = \Mpf(\mu_F)'_{K,K} + \sum_{j\in\cJ} M_j(\mu_F)_{j,j},
\ee
where
\be\label{eq:momentquarks}
  (\mu_F)'_{K,K} = \pair{q}{q'}, \qquad
  (\mu_F)_{j,j} = \sum_{\substack{-K\le i<r\le K \\ i+r=j}} C^{(j)}_{ir}\pair{H_i}{H_r}, \qquad
  C^{(j)}_{ir} = g(v_i,f^j v_r).
\ee

Indeed, \eqref{eq:tmixed} gives $g(v_K,t'_{K,-K}v_\star)=1=-g(v_\star,t'_{K,-K}v_K)$, producing $\Mpf\pair{q}{q'}$, while on $V_K$ the vector $f^j v_r$ has weight $2(r-j)$, so $g$ selects $i+r=j$ and skew-symmetry combines the two orderings of $(i,r)$.

\item \emph{Gauge Yukawa couplings ($W_3$).} Using the metric~\eqref{eq:triple} and symmetry of $\Omega\Phi$ gives
\be\label{eq:W3}
  W_3 = \frac{1}{2}\sum_{\sfi,\sfj\in\cI} g(v_{\sfi},v_{\sfj})\pair{H_{\sfi}}{\Phi H_{\sfj}}
      = \frac{1}{2}\sum_{i=-K}^K (-1)^{K-i}\pair{H_i}{\Phi H_{-i}} + \frac{1}{2}\pair{q'}{\Phi q'}.
\ee
\end{enumerate}

To integrate out the $2K$ heavy fields $H_{-K},\dots,H_{K-1}$ at tree level, write $f^j v_r = c_{r,j}v_{r-j}$, where~\eqref{eq:triple} gives $c_{r,j}=\prod_{a=0}^{j-1}(K+r-a)(K-r+a+1)>0$ for $r-j\ge -K$ and $c_{r,j}=0$ otherwise. Varying the heavy field $H_{-i}$ ($-K<i\le K$) in $W_H=W_1+W_2+W_3$ yields the following exact relation
\be\label{eq:exact-recursion}
  u_{\mathrm{nil}}H_{i-1} + \Phi H_i + \sum_{\substack{j\in\cJ \\ i+j\le K}} M_j c_{i+j,j} H_{i+j} = 0
  \qquad (-K<i\le K),
\ee
which determines $H_{K-1},H_{K-2},\dots,H_{-K}$ recursively in terms of $H_K=q$, $\Phi$, and $\{M_j\}$. Because $W_H$ is homogeneous of degree two in $H$, it can be rewritten as $W_H = \tfrac{1}{2}\sum_{\sfi\in\cI} H_{\sfi}^{T} (\partial W_H/\partial H_{\sfi})$, which allows us to eliminate all $2K$ heavy F-term rows for $-K<i\le K$ and leave only the boundary contributions from $H_K=q$ and $H_\star=q'$:
\beqn
  W_{H,\mathrm{eff}}
 & =&W_H\Big|_{\big\{\frac{\partial W_H}{\partial H_{-i}}\big\}_{-K<i\le K}=0} \nonumber
\\ & =&
 \frac{1}{2}\pair{q'}{\Phi q'} + \Mpf\pair{q}{q'}
  + \frac{1}{2}\left\langle q,\, \Phi H_{-K} + \sum_{j\in\cJ} M_j c_{-K+j,j} H_{-K+j}\right\rangle. \label{eq:tms-heavy}
\eeqn

Let us extract the linear dependence of $W_{H,\mathrm{eff}}$ on each $M_j$ and simplify the powers of $Z = \Phi/u_{\mathrm{nil}}$. At $\delta M_\perp=0$, \eqref{eq:exact-recursion} reduces to
\be\label{eq:recursion}
  u_{\mathrm{nil}}H_{i-1} + \Phi H_i = 0 \quad (-K<i\le K), \qquad H_K = q,
\ee
which gives
\be
  H_i = (-Z)^{K-i}q, \qquad Z = \frac{\Phi}{u_{\mathrm{nil}}}.
\ee

Since $(-Z)^T\Omega = \Omega Z$ by~\eqref{eq:tms-adjoints}, moving $K-i$ factors of $-Z$ across the pairing gives, for $i+r=j$,
\be\label{eq:power}
  \pair{H_i}{H_r}\big|_{\delta M_\perp=0} = (-1)^{K-r}\pair{q}{Z^{2K-j}q}.
\ee

Because the heavy F-terms vanish on shell, differentiating $W_{H,\mathrm{eff}}$ with respect to $M_j$ at $\delta M_\perp=0$ simply evaluates $(\mu_F)_{j,j}$ in~\eqref{eq:momentquarks} on~\eqref{eq:power}:
\be\label{eq:power2}
  \left.\frac{\partial W_{H,\mathrm{eff}}}{\partial M_j}\right|_{\delta M_\perp=0}
  = \left.(\mu_F)_{j,j}\right|_{\delta M_\perp=0}
  = \frac{1}{2}\alpha_j\pair{q}{Z^{2K-j}q},
\ee
where
\be
  \alpha_j = 2\!\!\sum_{\substack{-K\le i<r\le K \\ i+r=j}} (-1)^{K-r} g(v_i,f^j v_r)
  = -\sum_{r=-K}^K c_{r,j}
  = -\tr_{V_K}(e^j f^j) < 0,
\ee
by using $g(v_i,f^j v_r)=(-1)^{K-i}c_{r,j}\delta_{i+r,j}$, $(-1)^{2K-(i+r)}=(-1)^{2K-j}=-1$ (as $j$ is odd), and the symmetry $c_{i,j}=c_{r,j}$ for $i+r=j$.

Next, since $(\Omega Z^p)^T=(-1)^{p+1}\Omega Z^p$, the bilinear $\pair{q}{Z^p q}$ vanishes identically for even $p$. Moreover, $-Z^T=\Omega Z\Omega^{-1}$ implies that the characteristic polynomial of the $4ms\times 4ms$ matrix $Z$ is an even polynomial of degree $4ms$ whose coefficients are polynomials in $\{\tr Z^{2a}\}_{a=1}^{2ms}$ by Newton's identities. Via the Cayley--Hamilton theorem, every odd power $Z^p$ reduces to a linear combination of $Z,Z^3,\dots,Z^{4ms-1}$. Writing $j=2k-1$ and recalling $K=(2s+1)m$, the exponents $2K-j$ in~\eqref{eq:power2} that already lie in this independent range are
\be\label{eq:tms-powers}
  p_k = 2(K-k)+1, \qquad 1\le p_k\le 4ms-1
  \quad\Longleftrightarrow\quad m+1\le k\le K.
\ee

Assigning weighted degree $1$ to $Z$ and $2r$ to $M_{2r-1}/u_{\mathrm{nil}}$ (so $\tr Z^{2a}$ has degree $2a$), the solution $H_i$ of~\eqref{eq:exact-recursion} has weighted degree $K-i$, and the final inner product in~\eqref{eq:tms-heavy} has weighted degree $2K+1$ after factoring out $u_{\mathrm{nil}}$. Cayley--Hamilton reduction preserves this grading, reducing~\eqref{eq:tms-heavy} to
\be\label{eq:tms-reduced}
  W_{H,\mathrm{eff}} = \frac{1}{2}\pair{q'}{\Phi q'} + \Mpf\pair{q}{q'}
  + \frac{1}{2}\sum_{k=m+1}^K \widetilde M_{2k-1}\pair{q}{Z^{2(K-k)+1}q},
\ee
where $\widetilde M_{2k-1}/u_{\mathrm{nil}}$ has weighted degree $2k$ and its linear term in $M_{2k-1}$ is fixed by~\eqref{eq:power2}:
\be\label{eq:tms-redefinition}
  \widetilde M_{2k-1} = \alpha_{2k-1}M_{2k-1}
  + u_{\mathrm{nil}}\,F_k\!\left(\left\{\frac{M_{2r-1}}{u_{\mathrm{nil}}}\right\}_{1\le r<k},
                                \left\{\tr Z^{2a}\right\}_{a=1}^{2ms}\right).
\ee

Here each $F_k$ is a weighted-homogeneous polynomial of degree $2k$. Since $\alpha_{2k-1}\ne 0$, the map $(M_{2m+1},\dots,M_{2K-1})\mapsto(\widetilde M_{2m+1},\dots,\widetilde M_{2K-1})$ at fixed $(\Phi,M_1,\dots,M_{2m-1})$ is a triangular holomorphic field redefinition with constant nonzero Jacobian. The $m$ lowest singlets $M_1,M_3,\dots,M_{2m-1}$ drop out of the superpotential altogether and decouple as free chiral multiplets. Relabeling $\widetilde M_{2k-1}\to M_{2k-1}$ for $m+1\le k\le K$, the interacting superpotential generated by nilpotent Higgsing is
\be\label{eq:end}
  W_{\mathrm{Higgs}} = \frac{1}{2}\pair{q'}{\Phi q'} + \Mpf\pair{q}{q'}
  + \frac{1}{2}\sum_{k=m+1}^K M_{2k-1}
    \left\langle q,\left(\frac{\Phi}{u_{\mathrm{nil}}}\right)^{2(K-k)+1}q\right\rangle.
\ee

The F-terms of $\Mpf$ and $M_{2k-1}$ set $\pair{q}{q'}=0$ and $\pair{q}{\Phi^{2r-1}q}=0$ for $1\le r\le 2ms$, and hence for all odd powers by Cayley--Hamilton.

\subsection{The flipping superpotential}

\label{sec:tms-flips}

Along the RG flow triggered by~\eqref{eq:end}, certain gauge-invariant Casimir operators built from the adjoint scalars $\Phi_v$ would violate  the unitarity bound $\Delta = \tfrac{3}{2}\scR_* \ge 1$ and are expected to  decouple as free fields. Note that the unitarity bound applies here to non-identity gauge-invariant chiral scalar primaries.

The invariant polynomial rings of the adjoints in~\eqref{eq:tms-adjoints} are freely generated by the independent Casimirs of the gauge group
\beqn
  S_\ell\colon\quad && \tr\Phi_{S_\ell}^{2k} \quad (1\le k\le 2m\ell), \nonumber\\
  O_\ell\colon\quad && \tr\Phi_{O_\ell}^{2k} \quad (1\le k\le (2\ell-1)m), \qquad
                      \Pf\Phi_{O_\ell} \quad \big(D=(2\ell-1)m+1\big).
  \label{eq:tms-casimirs}
\eeqn

Note that whenever $(2\ell-1)m+1$ is even (i.e.\ for odd $m$), $\Pf\Phi_{O_\ell}$ and $\tr\Phi_{O_\ell}^{(2\ell-1)m+1}$ have the same degree and are independent generators. As we verify via $a$-maximization in Sec.~\ref{sec:tms-amax}, the operators that violate the unitarity bound are precisely those of degree $D < d = 2m+1$: the traces $\tr\Phi_v^{2k}$ with $1\le k\le m$ at every gauge node $v$, together with the Pfaffian $\Pf\Phi_{O_1}$ of degree $m+1$ at the first orthogonal node.

To isolate the interacting SCFT directly in the Lagrangian, we flip each decoupling operator $\cO_D$ by introducing a gauge-singlet chiral field $\beta_D$ coupled by \footnote{The powers of $u_{\mathrm{nil}}$ keep canonical UV engineering dimensions and may be absorbed into $\beta_D$.}
 \be\label{eq:tms-flip-rule}
  \Delta W_D = u_{\mathrm{nil}}^{\,2-D}\beta_D\cO_D,
\ee
whose F-term $\partial_{\beta_D}W = 0$ removes $\cO_D$ from the chiral ring. Summing over all decoupling Casimirs gives the flipping superpotential
\be\label{eq:tms-flip}
  \Wflip = \sum_{\ell=1}^s\sum_{k=1}^m u_{\mathrm{nil}}^{\,2-2k}
           \left(\beta^{O_\ell}_k\tr\Phi_{O_\ell}^{2k}
               + \beta^{S_\ell}_k\tr\Phi_{S_\ell}^{2k}\right)
         + u_{\mathrm{nil}}^{\,1-m}\beta_{\mathrm{Pf}}\,\Pf\Phi_{O_1},
\ee
which introduces $2sm+1$ flip singlets. Combining~\eqref{eq:parentW}, \eqref{eq:end}, and~\eqref{eq:tms-flip}, the complete superpotential of the interacting $\cN=1$ gauge theory is
\be\label{eq:tms-Wint}
  W_{\mathrm{int}} = \Wlink + W_{\mathrm{Higgs}} + \Wflip.
\ee

The singlet sector thus comprises $K-m+1 = 2sm+1$ surviving slice multiplets $M_{2m+1},\dots,M_{2K-1},\Mpf$ from~\eqref{eq:end} and an equal number $2sm+1$ of flip multiplets $\beta^v_k,\beta_{\mathrm{Pf}}$ from~\eqref{eq:tms-flip}. Together with the field content summarized in Table~\ref{tab:tms-fields}, \eqref{eq:tms-Wint} specifies the $\cN=1$ Lagrangian   that is conjectured to flow in the IR to $\mathcal{T}_{m,s}=(A_{2s},D_N)$ with enhanced $\cN=2$ supersymmetry.

\subsection{Symmetries and anomalies}

\label{sec:tms-symmetry}

In the parent $\cN=2$ quiver, let $I_3$ be the Cartan generator of $\mathrm{SU}(2)_R$ (with eigenvalues $\pm\tfrac{1}{2}$ on doublets) and $r_{\mathrm{UV}}$ the $\mathrm{U}(1)_r$ generator, normalized so that the preserved $\cN=1$ superspace coordinate $\theta$ has $(2I_3,r_{\mathrm{UV}})=(1,1)$, the adjoint scalars $\Phi_v$ have $(0,2)$, and the half-hypermultiplet scalars $(Q_\ell,P_\ell,H)$ have $(1,0)$. The coupling $\tr(M\mu_F)$ assigns $(2I_3,r_{\mathrm{UV}})=(0,2)$ to $M$. Because $[h,e]=2e$, the deformation with the principal nilpotent vev $\EV{M}=u_{\mathrm{nil}}e$ breaks $\mathrm{SU}(2)_R\times\mathrm{U}(1)_r\times F$ to two commuting Abelian generators,
\be
  J_+ = 2I_3, \qquad J_- = r_{\mathrm{UV}} - h,
\ee
under which $u_{\mathrm{nil}}$ is neutral and $J_\pm(\theta)=1$. Note that no continuous flavor commutant survives inside $F$, since~\eqref{eq:branchadj} has no spin-zero summand. From~\eqref{eq:triple} and~\eqref{eq:slice}, the components of $H$ carry $J_-(H_i)=-2i$ and $J_-(H_\star)=0$, while the slice singlets carry $J_-(M_j)=2+2j$ and $J_-(\Mpf)=2+2K=2N$. One can check that every term in $W_{\mathrm{int}}$ has $(J_+,J_-)=(2,2)$.

Both $J_+$ and $J_-$ assign charge $+1$ to $\theta$ and to the gauginos $\lambda_v$, so any candidate $\cN=1$ $R$-symmetry in their span takes the form
\be\label{eq:tms-flavor}
  R_\varepsilon = (1-\varepsilon)J_+ + \varepsilon J_-
                = R_{\mathrm{ref}} + (1-2\varepsilon)\scJ,
  \qquad
  R_{\mathrm{ref}} = \tfrac{1}{2}(J_+ + J_-), \qquad
  \scJ = \tfrac{1}{2}(J_+ - J_-).
\ee

Here $\scJ$ is the unique continuous non-$R$ Abelian flavor symmetry visible in the UV Lagrangian (satisfying $\scJ(W_{\mathrm{int}})=0$), and $1-2\varepsilon$ matches the mixing parameter. Table~\ref{tab:tms-fields} records all multiplets of the interacting theory and their charges.

\begin{table}[htbp]
\centering
\small
\setlength{\tabcolsep}{4pt}\renewcommand{\arraystretch}{1.20}
\begin{tabular*}{\linewidth}{@{\extracolsep{\fill}}llcccc@{}}
\toprule
Field & Gauge rep. & $(J_+,J_-)$ & $R_\varepsilon$ & $n_\psi$ & $R_\varepsilon(\psi)$\\
\midrule
$\Lambda_v$ & $\adj_v$ & $(1,1)$ & $1$ & $\dim\adj_v$ & $1$\\
$\Phi_v$ & $\adj_v$ & $(0,2)$ & $2\varepsilon$ & $\dim\adj_v$ & $2\varepsilon-1$\\
$Q_\ell$ & $\bm{V}_{O_\ell}\otimes\bm{F}_{S_\ell}$ & $(1,0)$ & $1-\varepsilon$ & $o_\ell b_\ell$ & $-\varepsilon$\\
$P_\ell$ & $\bm{F}_{S_\ell}\otimes\bm{V}_{O_{\ell+1}}$ & $(1,0)$ & $1-\varepsilon$ & $b_\ell o_{\ell+1}$ & $-\varepsilon$\\
$q'$ & $\bm{F}_{S_s}$ & $(1,0)$ & $1-\varepsilon$ & $b_s$ & $-\varepsilon$\\
$q$ & $\bm{F}_{S_s}$ & $(1,-2K)$ & $1-(2K+1)\varepsilon$ & $b_s$ & $-(2K+1)\varepsilon$\\
\midrule
$M_{2k-1}$ & singlet & $(0,4k)$ & $4k\varepsilon$ & $1$ & $4k\varepsilon-1$\\
$\Mpf$ & singlet & $(0,2N)$ & $2N\varepsilon$ & $1$ & $2N\varepsilon-1$\\
$\beta^{v}_k$ & singlet & $(2,2-4k)$ & $2-4k\varepsilon$ & $1$ & $1-4k\varepsilon$\\
$\beta_{\mathrm{Pf}}$ & singlet & $(2,-2m)$ & $2-2(m+1)\varepsilon$ & $1$ & $1-2(m+1)\varepsilon$\\
\bottomrule
\end{tabular*}
\caption{Field content and charges of the interacting $\cN=1$ theory. Charges in the third and fourth columns refer to the gaugino $\lambda_v$ for $\Lambda_v$ and to the lowest scalar for chiral multiplets. The last two columns stand for the multiplicities and charges of the fermions in each multiplet, corresponding to the gaugino for $\Lambda_v$ and the chiral fermions for the rest, whose charges follow by subtracting $1$ from the scalar charges. Here $v\in\{O_\ell,S_\ell\}_{1\le\ell\le s}$, $P_\ell$ runs over $1\le\ell<s$, $M_{2k-1}$ runs over $m<k\le K$, and $\beta^v_k$ runs over $1\le k\le m$ for each of the $2s$ gauge nodes $v$.}
\label{tab:tms-fields}
\end{table}

All pure and global gauge anomalies vanish. Perturbative gauge triangle anomalies vanish identically because every representation in Table~\ref{tab:tms-fields} is real or pseudoreal and  the generators of each simple factor are traceless.

We next check that $J_+$, $J_-$, and $\scJ$ are free of mixed Adler--Bell--Jackiw anomalies $\Tr(Y v^2) = \sum_\psi Y(\psi)T_v(\cR_\psi)$ with every gauge factor $v\in G$ (where $\Tr$ sums over Weyl fermions). Under $J_+$, $\lambda_v$ and $\psi_{\Phi_v}$ carry opposite charges $\pm 1$, whereas all link and endpoint fermions carry $J_+=0$, so $\Tr(J_+ v^2)=0$. Under $2\scJ = J_+ - J_-$, the gauge-charged Weyl fermions carry
\be\label{eq:tms-X}
  2\scJ(\lambda_v) = 0, \qquad
  2\scJ(\psi_{\Phi_v}) = -2, \qquad
  2\scJ(\psi_Q) = 2\scJ(\psi_P) = 2\scJ(\psi_{q'}) = 1, \qquad
  2\scJ(\psi_q) = 2K+1.
\ee

Using the Dynkin indices and conformality relations~\eqref{eq:tms-beta}, we obtain
\beqn
  2\Tr(\scJ O_\ell^2) &=& -2(o_\ell-2) + b_{\ell-1} + b_\ell = 0, \nonumber\\
  2\Tr(\scJ S_\ell^2) &=& -(b_\ell+2) + \tfrac{1}{2}(o_\ell+o_{\ell+1}) = 0 \qquad (\ell<s), \nonumber\\
  2\Tr(\scJ S_s^2) &=& -(b_s+2) + \tfrac{1}{2}\big(o_s + {1} + {2K+1} \big) = 0,
  \label{eq:tms-abj}
\eeqn
since $1+(2K+1)=2N=o_{s+1}$. By linearity,
\be\label{eq:tms-allabj}
  \Tr(J_+ v^2) = \Tr(J_- v^2) = \Tr(\scJ v^2) = \Tr(R_\varepsilon v^2) = 0,
\ee
for every gauge factor $ v\in G$.

\subsection{$a$-maximization}

\label{sec:tms-amax}

Assuming no accidental Abelian symmetries mix with the IR superconformal $R$-current, we can determine $\varepsilon$ at the IR fixed point by $a$-maximization~\cite{Intriligator:2003jj}. For $j\in\{1,3\}$, define the Weyl-fermion 't~Hooft anomaly traces
\be\label{eq:tms-tracedef}
  \cA_j(\varepsilon) = \Tr R_\varepsilon^j = \sum_{\psi} n_\psi\, R_\varepsilon(\psi)^j.
\ee

From~\eqref{eq:tms-nodes}, the total dimension of the gauge group $G$ is
\beqn
  V_g &=& \sum_{\ell=1}^s (\dim O_\ell + \dim S_\ell)
       = \sum_{\ell=1}^s \left[\frac{o_\ell(o_\ell-1)}{2} + \frac{b_\ell(b_\ell+1)}{2}\right] \nonumber\\
      &=& \frac{s}{3}\big[2m^2(4s+1)(2s+1) + 3m(4s+1) + 3\big],
  \label{eq:tms-Vg}
\eeqn
and the number of Weyl fermions coming from the $2s-1$ internal bifundamental links is
\be\label{eq:tms-counts}
  B_g = \underbrace{\sum_{\ell=1}^s o_\ell b_\ell}_{Q_\ell}
       + \underbrace{\sum_{\ell=1}^{s-1} b_\ell o_{\ell+1}}_{P_\ell}
       = \sum_{\ell=1}^s o_\ell(b_{\ell-1}+b_\ell)
       = \frac{8ms}{3}\big[m(4s^2-1)+3s\big].
\ee
  Summing over all rows of Table~\ref{tab:tms-fields} yields
\beqn
  \cA_j &=& \underbrace{V_g[1+(2\varepsilon-1)^j]}_{\lambda_v,\,\Phi_v}
         + \underbrace{(B_g+b_s)(-\varepsilon)^j}_{Q_\ell,\,P_\ell,\,q'}
         + \underbrace{b_s[-(2K+1)\varepsilon]^j}_{q} \nonumber\\
        &&\quad + \underbrace{\sum_{k=m+1}^K (4k\varepsilon-1)^j}_{M_{2k-1}}
         + \underbrace{(2N\varepsilon-1)^j}_{\Mpf}
         + \underbrace{2s\sum_{k=1}^m (1-4k\varepsilon)^j}_{\beta^{O_\ell}_k,\,\beta^{S_\ell}_k}
         + \underbrace{[1-2(m+1)\varepsilon]^j}_{\beta_{\mathrm{Pf}}}.
  \label{eq:tms-tabletraces}\qquad
\eeqn

For convenience, we set $L_j(n) = \sum_{k=1}^n (4k\varepsilon-1)^j$, and then it is easy to figure out that
\be\label{eq:tms-sums}
  L_1(n) = n x_n, \qquad
  L_3(n) = n x_n\big[x_n^2 + 4(n^2-1)\varepsilon^2\big], \qquad
  x_n = 2(n+1)\varepsilon - 1.
\ee

Since $j$ is odd, the two sums in \eqref{eq:tms-tabletraces}
 combine the $M_{2k-1}$ and trace-flip contributions into
\be\label{eq:tms-combine}
  \sum_{k=m+1}^K (4k\varepsilon-1)^j + 2s\sum_{k=1}^m (1-4k\varepsilon)^j
  = L_j(K) - (2s+1)L_j(m).
\ee

Putting everything together, \eqref{eq:tms-tabletraces} simplifies to
\beqn
  \cA_1(\varepsilon) &=& 2s(1-m)\varepsilon, \nonumber\\
  \cA_3(\varepsilon) &=& 2s\varepsilon\left[(2C+1-m)(1-d\varepsilon)^2 + (1-m)d^2\varepsilon^2\right],
  \label{eq:tms-traces}
\eeqn
where $d=2m+1$ and $C = N[4(s+1)m+1]$. Expanding $1-d\varepsilon = (1-\varepsilon)-2m\varepsilon$ and matching powers of $(1-\varepsilon)$ and $\varepsilon$ extracts the individual 't~Hooft anomalies:
\be\label{eq:tms-Janomalies}
\begin{aligned}
  \Tr J_+ &= \Tr J_+^3 = 0, &
  \Tr J_- &= 2s(1-m), \\
  \Tr(J_+^2 J_-) &= \tfrac{2s}{3}(2C+1-m), &
  \Tr(J_+ J_-^2) &= -4m\,\Tr(J_+^2 J_-), \\
  \Tr J_-^3 &= 2s\big[4m^2(2C+1-m)+(1-m)d^2\big].
\end{aligned}
\ee

The trial Weyl anomaly coefficients are
\be\label{eq:tms-acrule}
  a(\varepsilon) = \frac{3}{32}\big(3\cA_3(\varepsilon)-\cA_1(\varepsilon)\big), \qquad
  c(\varepsilon) = \frac{1}{32}\big(9\cA_3(\varepsilon)-5\cA_1(\varepsilon)\big).
\ee

Differentiating $3\cA_3-\cA_1$ with respect to $\varepsilon$ gives
\be\label{eq:tms-stationary}
  \frac{\mathrm{d}}{\mathrm{d}\varepsilon}(3\cA_3-\cA_1)
  = 4s(3d\varepsilon-1)\big[3(C+1-m)d\varepsilon - (3C+1-m)\big].
\ee

At $d\varepsilon = 1/3$, the second derivative of $3\cA_3-\cA_1$ is $-24sdC<0$ (whereas the second root $d\varepsilon=(3C+1-m)/[3(C+1-m)]\ge 1$ is a local minimum, with equality for $m=1$). The unique local maximum of $a(\varepsilon)$ therefore occurs at
\be\label{eq:tms-max}
  \varepsilon_* = \frac{1}{3d} = \frac{1}{3(2m+1)}, \qquad
  \scR_*(\Phi_v) = 2\varepsilon_* = \frac{2}{3(2m+1)}.
\ee

Let us verify the self-consistency of the flip sector~\eqref{eq:tms-flip}. At $\varepsilon_*$, a degree-$D$ Casimir in~\eqref{eq:tms-casimirs} has putative dimension $\Delta = \tfrac{3}{2}D \scR_*(\Phi_v) = D/d$. Precisely the traces $\tr\Phi_v^{2k}$ with $1\le k\le m$ ($D=2k\le 2m$) and $\Pf\Phi_{O_1}$ ($D=m+1\le 2m$) satisfy $D<d$ (none satisfies $D=d$), so they  would violate $\Delta\ge 1$ and are removed by the F-terms of~\eqref{eq:tms-flip}. Meanwhile, the flip singlets themselves have $\scR_*(\beta_D)=2-2D/(3d)>4/3$, and the surviving slice singlets in~\eqref{eq:end} have $\Delta = 2k/d$ ($k>m$) or $N/d$, all strictly above the unitarity bound.

Substituting~\eqref{eq:tms-max} into~\eqref{eq:tms-acrule} reproduces the central charges of $\mathcal{T}_{m,s}=(A_{2s},D_N)$
\beqn
  a_{m,s} &=& \frac{s\big[16(2s+1)(s+1)m^2 + (24s+19)m + 5\big]}{24(2m+1)}, \nonumber\\
  c_{m,s} &=& \frac{sN[4(s+1)m+1]}{6(2m+1)}.
  \label{eq:tms-central}
\eeqn

The unflipped Casimirs and surviving slice singlets furnish $sN$ Coulomb-branch generators with scaling dimensions $\Delta=\tfrac{3}{2}\scR_*$ given below:

\begin{center}
\small\renewcommand{\arraystretch}{1.15}
\begin{tabular*}{.95\linewidth}{@{\extracolsep{\fill}}llcc@{}}
\toprule
Generator & Range & $d\Delta$ & Multiplicity\\
\midrule
$\tr\Phi_{S_\ell}^{2k}$ & $1\le\ell\le s,\ m<k\le 2m\ell$ & $2k$ & $ms^2$\\
$\tr\Phi_{O_\ell}^{2k}$ & $2\le\ell\le s,\ m<k\le(2\ell-1)m$ & $2k$ & $ms(s-1)$\\
$\Pf\Phi_{O_\ell}$ & $2\le\ell\le s$ & $(2\ell-1)m+1$ & $s-1$\\
$M_{2k-1}$ & $m<k\le (2s+1)m$ & $2k$ & $2ms$\\
$\Mpf$ & singlet & $N=(2s+1)m+1$ & $1$\\
\bottomrule
\end{tabular*}
\end{center}

Assuming these $sN$ operators freely generate the $\cN=2$ Coulomb-branch chiral ring, the Coulomb index with fugacity $u=pq/t$ and $x=u^{1/d}$ is thus given by
\be\label{eq:tmix-Cpred}
  \cI^{\mathrm{C}}(u)
  = \PE\!\left[
      \sum_{a=2}^{2s+1}\sum_{k=m+1}^{am} x^{2k}
      + \sum_{\ell=1}^s x^{(2\ell+1)m+1}
    \right], \qquad x = u^{1/d},
\ee
where the first sum collects the even-trace and $M_{2k-1}$ towers, while the second combines $\Pf\Phi_{O_\ell}$ ($2\le\ell\le s$) with $\Mpf$. Alternatively, we can also derive the Coulomb index ~\eqref{eq:tmix-Cpred} directly from the gauge integral, as shown in section~\ref{sec:tmix-coulomb}.

\subsection{Superconformal index}

\label{sec:tmix-weights}

Assume the proposed IR enhancement to $\cN=2$ superconformal symmetry. Let $R$ denote the IR $\mathrm{SU}(2)_R$ Cartan and $r$ the IR $\mathrm{U}(1)_r$ charge, normalized so that an $\cN=2$ Coulomb-branch primary has $R=0$ and $r=-\Delta$. The $\cN=2$ superconformal index is
\be\label{eq:tmix-definition}
  \cI(p,q,t) = \Tr_{\delta=0}(-1)^F p^{j_2-j_1-r} q^{j_2+j_1-r} t^{R+r},
\ee
where $(j_1,j_2)$ are Lorentz Cartan eigenvalues, $F$ is the fermion number, and the trace is taken over all operators subject to the shortening condition $\delta = \Delta - 2j_2 - 2R + r = 0$.

Under the $\cN=1$ subalgebra, the exact superconformal $R$-charge and conserved flavor generator~\eqref{eq:tms-flavor} relate to the IR $\cN=2$ $R$-charges by
\be\label{eq:tmix-currents}
  \scR_* = (1-\varepsilon_*)J_+ + \varepsilon_* J_- = \tfrac{4}{3}R - \tfrac{2}{3}r, \qquad
  \varepsilon_* = \frac{1}{3d}, \qquad
  \scJ = \tfrac{1}{2}(J_+ - J_-).
\ee

Note that $\delta = \Delta - 2j_2 - \tfrac{3}{2}\scR_*$, so the $\cN=1$ and $\cN=2$ indices count the same BPS states. Since $\mathcal{T}_{m,s}$ has no continuous flavor symmetry, $\scJ$ must be proportional to the $\cN=2$ flavor-like combination $R+r$. Evaluating both on any Coulomb generator with $(J_+,J_-)=(0,2D)$ gives $\scJ=-D$ and $R+r=-\Delta=-\tfrac{3}{2}\scR_*=-D/d$, which fixes $\scJ = d(R+r)$ and hence $J_+ = \scR_* + 2\varepsilon_*\scJ = 2R$.

In $\cN=1$ variables, the index reads
\be\label{eq:tmix-definition-N1}
  \cI^{\cN=1}(p,q,\xi) = \Tr_{\delta=0}(-1)^F p^{j_2-j_1+\scR_*/2} q^{j_2+j_1+\scR_*/2} \xi^{\scJ}.
\ee

Equating the weights in~\eqref{eq:tmix-definition} and~\eqref{eq:tmix-definition-N1} yields
\be\label{eq:tmix-match}
  (pq)^{-r} t^{R+r} = (pq)^{\scR_*/2}\xi^{\scJ}, \qquad
  \xi = \left[\frac{t}{(pq)^{2/3}}\right]^{1/d}.
\ee

For convenience, we set
\be\label{eq:tmix-x}
  u = \frac{pq}{t}, \qquad
  x = u^{1/d}, \qquad
  y = \left(\frac{pq}{x}\right)^{1/2}, \qquad
  B = y\,x^{-K},
\ee
so that a chiral scalar of charges $(J_+,J_-)$ carries the flavor/R-symmetry fugacity weight
\be\label{eq:tmix-w}
  w = (pq)^{\scR_*/2}\xi^{\scJ} = (pq)^{J_+/2} x^{-\scJ} = y^{J_+} x^{J_-/2}.
\ee

Table~\ref{tab:tmix-letters} lists the weights $w$ and single-letter numerators for every multiplet in the UV Lagrangian.

\begin{table}[htbp]
\centering
\small
\setlength{\tabcolsep}{4pt}\renewcommand{\arraystretch}{1.20}
\begin{tabular*}{\linewidth}{@{\extracolsep{\fill}}llccc@{}}
\toprule
Multiplet & Gauge representation & $(J_+,J_-)$ & $w$ & $(1-p)(1-q)f$\\
\midrule
  $\Lambda_v$ & $\adj_v$ & $(1,1)$ & -- & $2pq-p-q$\\
$\Phi_v$ & $\adj_v$ & $(0,2)$ & $x$ & $x-pq/x$\\
$Q_\ell$ & $\bm{V}_{O_\ell}\otimes\bm{F}_{S_\ell}$ & $(1,0)$ & $y$ & $y(1-x)$\\
$P_\ell$ & $\bm{F}_{S_\ell}\otimes\bm{V}_{O_{\ell+1}}$ & $(1,0)$ & $y$ & $y(1-x)$\\
$q'$ & $\bm{F}_{S_s}$ & $(1,0)$ & $y$ & $y(1-x)$\\
$q$ & $\bm{F}_{S_s}$ & $(1,-2K)$ & $B$ & $B(1-x^{2K+1})$\\
\midrule
$M_{2k-1}$ & singlet & $(0,4k)$ & $x^{2k}$ & $x^{2k}-pq/x^{2k}$\\
$\Mpf$ & singlet & $(0,2N)$ & $x^N$ & $x^N-pq/x^N$\\
$\beta^{O_\ell}_k,\ \beta^{S_\ell}_k$ & singlets & $(2,2-4k)$ & $pq/x^{2k}$ & $pq/x^{2k}-x^{2k}$\\
$\beta_{\mathrm{Pf}}$ & singlet & $(2,-2m)$ & $pq/x^{m+1}$ & $pq/x^{m+1}-x^{m+1}$\\
\bottomrule
\end{tabular*}
\caption{Multiplets, weights $w$, and single-letter numerators $(1-p)(1-q)f$. Index ranges match Table~\ref{tab:tms-fields}: $1\le\ell\le s$ for $Q_\ell$ and trace flips, $1\le\ell<s$ for $P_\ell$, $m<k\le K$ for $M_{2k-1}$, and $1\le k\le m$ for $\beta^{O_\ell}_k,\beta^{S_\ell}_k$.}
\label{tab:tmix-letters}
\end{table}


\subsubsection{Full index in plethystic-exponential form}

\label{sec:tmix-pe}

By invariance of the index under RG flow, we evaluate $\cI(p,q,t)$ from the UV field content weighted by the preserved charges~\eqref{eq:tmix-currents}. Because every gauge representation $\cR$ in Table~\ref{tab:tmix-letters} is self-conjugate, a chiral multiplet of scalar weight $w$ contributes $f_\chi(w)\chi_\cR(\bm{z})$ (combining the scalar $w\bm{z}^\rho$, the conjugate fermion $-pq/(w\bm{z}^\rho)$, and derivatives of weights $p,q$), where the standard single-letter indices are~\cite{Gadde:2020yah}
\be\label{eq:tmix-letters}
  f_\chi(w) = \frac{w - pq/w}{(1-p)(1-q)}, \qquad
  f_{\mathrm{vec}} = \frac{2pq - p - q}{(1-p)(1-q)}, \qquad
  f_\chi(pq/w) = -f_\chi(w).
\ee

For a gauge factor $v$ of rank $\sfr$, let $\bm{z}_v=(z_{v,1},\dots,z_{v,\sfr})$ denote its maximal-torus fugacities, $\Delta_v$ its root system, and $W_v$ its Weyl group. Explicitly, they are given by:
\begin{center}
\small\renewcommand{\arraystretch}{1.20}
\begin{tabular*}{.92\linewidth}{@{\extracolsep{\fill}}llll@{}}
\toprule
Gauge factor & Defining weights & Roots $\bm{z}^\alpha$ ($i<j$ for pairs) & Weyl order $|W_v|$\\
\midrule
$\SO(2\sfr)$ & $\bm{V}:\ z_i^{\pm 1}$ & $z_i^{\pm 1}z_j^{\pm 1}$ & $2^{\sfr-1}\sfr!$\\
$\USp(2\sfr)$ & $\bm{F}:\ z_i^{\pm 1}$ & $z_i^{\pm 2},\ z_i^{\pm 1}z_j^{\pm 1}$ & $2^{\sfr}\sfr!$\\
\bottomrule
\end{tabular*}
\end{center}

Grouping the gauge-charged representations as
\be\label{eq:tmix-reps}
  \cA = \bigoplus_{v\in G} \adj_v, \qquad
  \cE = \bigoplus_{\ell=1}^s (\bm{V}_{O_\ell}\otimes\bm{F}_{S_\ell})
        \oplus \bigoplus_{\ell=1}^{s-1} (\bm{F}_{S_\ell}\otimes\bm{V}_{O_{\ell+1}}), \qquad
  \cU = \bm{F}_{S_s},
\ee
with defining characters
\be\label{eq:tmix-defining}
  \chi_{\bm{V}_{\SO(2\sfr)}}(\bm{z})
  = \chi_{\bm{F}_{\USp(2\sfr)}}(\bm{z})
  = \sum_{i=1}^{\sfr} (z_i + z_i^{-1}),
\ee
the corresponding characters are
\beqn
  \chi_{\cA}(\bm{z}) &=& \sum_{v\in G}\left(\rk v + \sum_{\alpha\in\Delta_v}\bm{z}_v^\alpha\right), \nonumber\\
  \chi_{\cE}(\bm{z}) &=& \sum_{\ell=1}^s \chi_{\bm{V}_{O_\ell}}(\bm{z}_{O_\ell})\chi_{\bm{F}_{S_\ell}}(\bm{z}_{S_\ell})
                      + \sum_{\ell=1}^{s-1} \chi_{\bm{F}_{S_\ell}}(\bm{z}_{S_\ell})\chi_{\bm{V}_{O_{\ell+1}}}(\bm{z}_{O_{\ell+1}}), \nonumber\\
  \chi_{\cU}(\bm{z}) &=& \chi_{\bm{F}_{S_s}}(\bm{z}_{S_s})
                      = \sum_{i=1}^{2ms} \left(z_{S_s,i} + z_{S_s,i}^{-1}\right),
  \label{eq:tmix-characters}
\eeqn
satisfying $\chi_{\cA}(1)=V_g$, $\chi_{\cE}(1)=B_g$, and $\chi_{\cU}(1)=b_s=4ms$.

Summing the charged and singlet rows of Table~\ref{tab:tmix-letters} and using $f_\chi(pq/w)=-f_\chi(w)$ for the flip singlets gives the total single-letter indices
\beqn
  g_{\mathrm{charged}}(p,q,t;\bm{z}) &=& \big[f_{\mathrm{vec}} + f_\chi(x)\big]\chi_{\cA}(\bm{z})
    + f_\chi(y)\big[\chi_{\cE}(\bm{z}) + \chi_{\cU}(\bm{z})\big]
    + f_\chi(B)\chi_{\cU}(\bm{z}), \label{eq:tmix-terms1}\\
  g_{\mathrm{sing}}(p,q,t) &=& f_\chi(x^N) + \sum_{k=m+1}^K f_\chi(x^{2k})
    - 2s\sum_{k=1}^m f_\chi(x^{2k}) - f_\chi(x^{m+1}). \label{eq:tmix-terms}
\eeqn

The normalized Haar measure is
\be\label{eq:tmix-haar}
  [d\bm{z}]_G = \prod_{v\in G}\left[
    \frac{1}{|W_v|}
    \prod_{i=1}^{\rk v}\frac{dz_{v,i}}{2\pi i\, z_{v,i}}
    \prod_{\alpha\in\Delta_v}(1-\bm{z}_v^\alpha)
  \right].
\ee
 By projecting onto gauge singlets, one gets the following index \footnote{Here the plethystic exponential is $\PE[g] = \exp\!\big(\sum_{n\ge 1}\frac{1}{n}g(p^n,q^n,t^n;\bm{z}^n)\big)$. }
\be\label{eq:tmix-pe}
  \cI(p,q,t) = \PE[g_{\mathrm{sing}}]\oint_{\mathcal{C}} [d\bm{z}]_G\,\PE[g_{\mathrm{charged}}].
\ee

To specify the contour $\mathcal{C}$, fix $|p|,|q|<1$ and begin in the fugacity chamber
\be\label{eq:tmix-chamber}
  0 < |pq| < |x|^{2K+1} < 1.
\ee

Because $y^2 = pq/x$ and $B^2 = pq/x^{2K+1}$, every chiral weight $w$ in Table~\ref{tab:tmix-letters} then lies strictly inside the plethystic annulus $|pq|<|w|<1$, and $\mathcal{C}$ is simply the product of unit circles $|z_{v,i}|=1$. Outside~\eqref{eq:tmix-chamber}, $\cI(p,q,t)$ is defined by analytic continuation, deforming $\mathcal{C}$ to keep inward- and outward-moving pole sequences separated (and combining the integral with its singlet prefactor before taking limits whenever poles pinch).


\subsubsection{Full index in elliptic gamma form}

\label{sec:tmix-gamma}

For $|p|,|q|<1$, the elliptic gamma function is defined by the meromorphic product
\be\label{eq:tmix-gamma}
  \Gamma_e(w) = \prod_{a,b\ge 0}\frac{1-p^{a+1}q^{b+1}/w}{1-p^a q^b w}, \qquad
  \Gamma_e^{\cR}(w;\bm{z}) = \prod_{\rho\in\cR}\Gamma_e(w\bm{z}^\rho),
\ee
which satisfies $\Gamma_e(w) = \PE[f_\chi(w)]$ in the annulus $|pq|<|w|<1$ and obeys the reflection identity
\be\label{eq:tmix-reflection}
  \Gamma_e(w)\Gamma_e(pq/w) = 1.
\ee

Adopting the standard shorthand $\Gamma_e(a z^{\pm 1})=\Gamma_e(az)\Gamma_e(a/z)$ with all $\pm$ signs taken independently, the charged chiral contributions exponentiate to
\beqn
  \Gamma_e^{\cA}(x;\bm{z})
  &=& \PE\!\big[f_\chi(x)\chi_{\cA}(\bm{z})\big]
   = \prod_{v\in G}\left[\Gamma_e(x)^{\rk v}\prod_{\alpha\in\Delta_v}\Gamma_e(x\bm{z}_v^\alpha)\right], \\
  \Gamma_e^{\cU}(w;\bm{z})
  &=& \PE\!\big[f_\chi(w)\chi_{\cU}(\bm{z})\big]
   = \prod_{i=1}^{2ms}\Gamma_e\!\left(w z_{S_s,i}^{\pm 1}\right) \qquad (w=y,B), \label{eq:tmix-Uproduct}\\
  \Gamma_e^{\cE}(y;\bm{z})
  &=& \PE\!\big[f_\chi(y)\chi_{\cE}(\bm{z})\big] \nonumber\\
  &=& \prod_{\ell=1}^s\prod_{i=1}^{o_\ell/2}\prod_{j=1}^{b_\ell/2}
     \Gamma_e\!\left(y z_{O_\ell,i}^{\pm 1} z_{S_\ell,j}^{\pm 1}\right)
     \prod_{\ell=1}^{s-1}\prod_{i=1}^{b_\ell/2}\prod_{j=1}^{o_{\ell+1}/2}
     \Gamma_e\!\left(y z_{S_\ell,i}^{\pm 1} z_{O_{\ell+1},j}^{\pm 1}\right), \label{eq:tmix-products}
\eeqn
while~\eqref{eq:tmix-reflection} turns the singlet prefactor into
\be\label{eq:tmix-prefactor}
  \PE[g_{\mathrm{sing}}]
  = \frac{\Gamma_e(x^N)\displaystyle\prod_{k=m+1}^K \Gamma_e(x^{2k})}
         {\Gamma_e(x^{m+1})\displaystyle\prod_{k=1}^m \Gamma_e(x^{2k})^{2s}}.
\ee

For the vector multiplets, each Cartan generator contributes
\be\label{eq:tmix-cartan}
  \PE[f_{\mathrm{vec}}] = (p;p)_\infty(q;q)_\infty, \qquad
  (a;p)_\infty = \prod_{n\ge 0}(1-a p^n),
\ee
and each opposite root pair $z=\bm{z}_v^\alpha$, $z^{-1}=\bm{z}_v^{-\alpha}$ combines with the Vandermonde factor in~\eqref{eq:tmix-haar} via $(1-f_{\mathrm{vec}})(z+z^{-1})=f_\chi(z)+f_\chi(z^{-1})$ to give
\be\label{eq:tmix-root}
  (1-z)(1-z^{-1})\,\PE\!\big[f_{\mathrm{vec}}(z+z^{-1})\big]
  = \frac{1}{\Gamma_e(z)\Gamma_e(z^{-1})}.
\ee

Defining the elliptic vector measure
\be\label{eq:tmix-vector}
  d\nu_G = [d\bm{z}]_G\,\PE[f_{\mathrm{vec}}\chi_{\cA}]
  = \prod_{v\in G}\left[
      \frac{[(p;p)_\infty(q;q)_\infty]^{\rk v}}{|W_v|}
      \prod_{i=1}^{\rk v}\frac{dz_{v,i}}{2\pi i\, z_{v,i}}
      \prod_{\alpha\in\Delta_v}\frac{1}{\Gamma_e(\bm{z}_v^\alpha)}
    \right],
\ee
the full superconformal index~\eqref{eq:tmix-pe} takes the elliptic gamma integral form
\be\label{eq:tmix-fullgamma}
  \cI(p,q,t) =
  \frac{\Gamma_e(x^N)\displaystyle\prod_{k=m+1}^K \Gamma_e(x^{2k})}
       {\Gamma_e(x^{m+1})\displaystyle\prod_{k=1}^m \Gamma_e(x^{2k})^{2s}}
  \oint_{\mathcal{C}} d\nu_G\,
  \Gamma_e^{\cA}(x;\bm{z})\,\Gamma_e^{\cE}(y;\bm{z})\,
  \Gamma_e^{\cU}(y;\bm{z})\,\Gamma_e^{\cU}(B;\bm{z}).
\ee


\subsection{Coulomb index}

\label{sec:tmix-coulomb}

The Coulomb-branch index is obtained by taking $p,q,t\to 0$ with $u = pq/t = x^d$ held fixed in $0<|x|<1$:
\be\label{eq:tmix-Clim}
  \cI^{\mathrm{C}}(u) = \lim_{p,q\to 0}\cI(p,q,pq/u).
\ee

At fixed $x$ with $0<|x|<1$, sufficiently small $|pq|$ automatically lies inside the unit-circle chamber~\eqref{eq:tmix-chamber}, while $y=(pq/x)^{1/2}$ and $B=(pq/x^{2K+1})^{1/2}$ both vanish as $(pq)^{1/2}$. From~\eqref{eq:tmix-letters}, the single-letter functions for $D>0$ simplify in this limit to
\be\label{eq:tmix-Cl}
  f_{\mathrm{vec}},\, f_\chi(y),\, f_\chi(B) \longrightarrow 0, \qquad
  f_\chi(x^D) \longrightarrow x^D, \qquad
  f_\chi(pq/x^D) \longrightarrow -x^D.
\ee

All bifundamental and endpoint links drop out, factoring~\eqref{eq:tmix-pe} across the individual gauge nodes:
\be\label{eq:tmix-Cintegral}
  \cI^{\mathrm{C}}(u) =
  \PE\!\left[x^N + \sum_{k=m+1}^K x^{2k} - 2s\sum_{k=1}^m x^{2k} - x^{m+1}\right]
  \prod_{v\in G} \oint_{|z|=1} [d\bm{z}_v]_v\,\PE\!\big[x\chi_{\adj_v}(\bm{z}_v)\big].
\ee

Each factor integral generates the Hilbert series of adjoint invariant polynomials on node~$v$. By Chevalley's restriction theorem, this ring is freely generated by the Casimirs in~\eqref{eq:tms-casimirs}, so
\be\label{eq:tmix-adj}
  \oint_{\USp(2\sfr)} [d\bm{z}]\,\PE[x\chi_{\adj}] = \PE\!\left[\sum_{k=1}^{\sfr} x^{2k}\right], \qquad
  \oint_{\SO(2\sfr)} [d\bm{z}]\,\PE[x\chi_{\adj}] = \PE\!\left[\sum_{k=1}^{\sfr-1} x^{2k} + x^{\sfr}\right].
\ee

Substituting~\eqref{eq:tmix-adj} with $\sfr=2m\ell$ at $S_\ell$ and $\sfr=(2\ell-1)m+1$ at $O_\ell$ into~\eqref{eq:tmix-Cintegral}, we get \be\label{eq:tmix-Canswer}
  \cI^{\mathrm{C}}(u) = \PE\!\left[
    \sum_{a=2}^{2s+1}\sum_{k=m+1}^{am} x^{2k}
    + \sum_{\ell=1}^s x^{(2\ell+1)m+1}
  \right], \qquad x = u^{1/d},
\ee
in exact agreement with~\eqref{eq:tmix-Cpred}.


\section{Evaluation of the Schur index from the gauge integral}
\label{app:schur}


In this appendix, we evaluate the Schur specialization $\cI^S(q)=\cI(p,q,q)$ of the gauge integral~\eqref{eq:tmix-pe} for $\mathcal{T}_{m,s}=(A_{2s},D_N)$. Our goal is to show that it admits the following closed-form expression
\be\label{eq:sum}
  \mathcal{I}^S(q)
  = \frac{1}{\phi(q)^s}
    \sum_{\bm{k}\in\mathbb{Z}^s}
    (-1)^{\sum_{i=1}^s (k_i-\rho_i)}
    \frac{\ssD_C(\bm{k})}{\ssD_C(\rho)}\,
    q^{\frac{d}{2}(\|\bm{k}\|^2 - \|\rho\|^2) - (\gamma, \bm{k}-\rho)}.
\ee

The main strategy is to establish the two-node difference equations~\eqref{eq:pair} and~\eqref{eq:phirec}, satisfied respectively by the partial gauge integral and by a determinant whose physical minor expands directly into~\eqref{eq:sum}.

Throughout this appendix, we fix integers $m,s\ge 1$ (allowing $s=0$ as the base of our recursion) and set
\be\label{eq:par}
  d = 2m+1, \qquad
  h = 2s+1, \qquad
  K = mh, \qquad
  N = K+1, \qquad
  J = K+s,
\ee
so that $d$ and $h$ are odd integers satisfying $2J+1 = dh$. \footnote{In this appendix, $h$ is an integer parameter, and should not be confused with the $\mathfrak{sl}_2$ Cartan generator of Appendix~\ref{app:lagrangian} or a conformal weight in the VOA.} For any tuple $\bm{k}$, we write $|\bm{k}|$ for its length and $\|\bm{k}\|^2=\sum_a k_a^2$ without complex conjugation. We also define the $q$-Pochhammer and theta products
\be
  \phi(q) = (q;q)_\infty = \prod_{n=1}^\infty (1-q^n), \quad
  \theta_p(w) = (w;p)_\infty(p/w;p)_\infty, \quad
  Q_b = \prod_{a=1}^b \theta_p(q^a) \quad (Q_0 = 1),
\ee
together with the type-$C_s$ Weyl vector, shifted weight vector, and Vandermonde polynomial
\be\label{eq:rho-delta}
  \rho = (s, s-1, \dots, 1), \qquad
  \gamma_i = \rho_i - \tfrac{1}{2}, \qquad
  \ssD_C(\bm{k}) = \prod_{i=1}^s k_i \prod_{1\le i<j\le s}(k_i^2 - k_j^2).
\ee
 Because $d\ge 3$ is odd and $\gamma_i\in\mathbb{Z}+\tfrac{1}{2}$ satisfies $0<\gamma_s<\dots<\gamma_1<\rho_1$, every term in~\eqref{eq:sum} with $\ssD_C(\bm{k})\ne 0$ has a nonnegative integer $q$-exponent that vanishes uniquely at $\bm{k}=\rho$.

The proof proceeds in four steps. In section~\ref{subsec:schur}, we continue the gauge integral along the path $t=pq^{1-d}$ to $p=q^d$ and absorb the two endpoint chirals into a fixed auxiliary $\SO(2N)$ torus, expressing $\mathcal{I}^S(q)$ in terms of a chain of partial integrals $\Psi_j$ evaluated at $(0,1,\dots,K)$. In section~\ref{subsec:peel}, residue calculus under half-period contour shifts shows that each $\Psi_j$ satisfies $\nabla^j\Psi_j=0$ in every argument as well as a node-peeling difference identity. In sections~\ref{subsec:det}--\ref{subsec:norm}, we construct a determinantal alternating form $\Phi_s$ obeying the same linear relations and a parallel two-node recursion, fixing the proportionality constant in $\Psi_h = F_s\Phi_s$. Finally, in section~\ref{subsec:minor}, we reduce $\Phi_s(0,\dots,K)$ to an $s\times s$ determinant and expand it in a triangular polynomial basis to arrive at~\eqref{eq:sum}.

\subsection{Schur specialization}\label{subsec:schur}

Let us label the $2s=h-1$ alternating $\SO$ and $\USp$ gauge nodes by $j=1,\dots,h-1$ and adjoin a terminal node $j=h$ corresponding to a fixed auxiliary $\SO(2N)$ torus. Their ranks are
\be\label{eq:ranks}
  r_j = mj + \epsilon_j, \qquad
  \epsilon_j =
  \begin{cases}
    1, & j\text{ odd } (\SO(2r_j)),\\
    0, & j\text{ even } (\USp(2r_j)),
  \end{cases}
  \qquad r_0 = 0, \qquad r_h = N.
\ee

Let $U_j$ denote the $r_j$-tuple of torus fugacities at node $j$, and write $X_j = \sum_{u\in U_j}(u+u^{-1})$ for the defining character of $\bm{V}$ (for odd $j$) or $\bm{F}$ (for even $j$).

Because the Schur index $\cI(p,q,q)$ is independent of $p$, it coincides with its value at $p=q^d$. To reach $(p,q,t)=(q^d,q,q)$ from the unit-circle chamber~\eqref{eq:tmix-chamber}, fix $0<q<1$ and move along the curve $t = pq^{1-d}$ parameterized by $p\in(0,1)$, starting from $0<p<q^{2K}$ (inside~\eqref{eq:tmix-chamber}) and continuing to $p=q^d$ (where $t=q$). Along this entire curve, $x=(pq/t)^{1/d}=q$ is constant, $y=\sqrt{p}$, and $B=yq^{-K}$, so the single-letter functions~\eqref{eq:tmix-letters} simplify to
\be\label{eq:schurletters}
  f_{\mathrm{vec}} + f_\chi(q) = -\frac{2p}{1-p}, \qquad
  f_\chi(y) = \frac{\sqrt{p}}{1-p}, \qquad
  f_\chi(y) + f_\chi(B) = f_\chi(y)\!\left(1 + \sum_{a=-K}^K q^a\right).
\ee

Fixing the terminal fugacity tuple to $U_h = (1,q,\dots,q^K)$ gives $X_h = 1 + \sum_{a=-K}^K q^a$, which combines the two endpoint chirals $q',q$ into a single bifundamental link $f_\chi(y)X_{h-1}X_h$. Meanwhile, applying $\Gamma_e(qw)=\theta_p(w)\Gamma_e(w)$ (so $\Gamma_e(q^{b+1})=\Gamma_e(q)Q_b$) and $K-m=2ms$ reduces the singlet prefactor~\eqref{eq:tmix-prefactor} at $x=q$ to
\be\label{eq:sing}
  \frac{\Gamma_e(q^N)\prod_{a=m+1}^K \Gamma_e(q^{2a})}
       {\Gamma_e(q^{m+1})\prod_{a=1}^m \Gamma_e(q^{2a})^{2s}}
  = \frac{Q_K \prod_{a=1}^K Q_{2a-1}}
         {Q_m \big(\prod_{a=1}^m Q_{2a-1}\big)^h}.
\ee

Introduce the dressed theta function
\be\label{eq:vartheta-def}
  \vartheta(a) := q^{\frac{a^2}{2d} - \frac{a}{2}}\,\theta_p(q^a),
\ee
for which $\theta_p(w^{-1})=\theta_p(pw)=-w^{-1}\theta_p(w)$ translates into the shift and reflection rules
\be\label{eq:vartheta-sym}
  \vartheta(-a) = -\vartheta(a) \quad (\text{all } p),
  \qquad
  \vartheta(a+d) = -\vartheta(a), \quad
  \vartheta(d-a) = \vartheta(a) \quad (p=q^d).
\ee

Writing $\ssD_j=\ssD_O$ for odd $j$ and $\ssD_j=\ssD_S$ for even $j$, define the dressed Weyl denominators
\beqn
  E(a,b) &=& \vartheta(a+b)\vartheta(a-b)
          = q^{(a^2+b^2)/d - a}\,\theta_p(q^{a+b})\theta_p(q^{a-b}), \nonumber\\
  L(a) &=& -\vartheta(2a)
          = -q^{2a^2/d - a}\,\theta_p(q^{2a}), \nonumber\\
  \ssD_j(\bm{k}) &=& \prod_{1\le a<b\le |\bm{k}|} E(k_a, k_b) \prod_{a=1}^{|\bm{k}|} L(k_a)^{1-\epsilon_j}.
  \label{eq:weyl}
\eeqn

For $|\bm{k}|=r_j$, each $k_c^2/d$ appears $r_j-1+2(1-\epsilon_j)=r_{j-1}+m$ times in $\ssD_j(\bm{k})$. Leaving $U_j=q^{\bm{k}}$ unintegrated and integrating over nodes $1,\dots,j-1$ with normalized Haar measure, define the partial integral
\be\label{eq:psi}
  \Psi_j(\bm{k})
  := q^{-r_{j-1}\|\bm{k}\|^2/d}\,\ssD_j(\bm{k})
     \oint [\mathrm{d}\bm{z}]_{i<j}\,
     \PE\!\left[
       \frac{\sqrt{p}\sum_{i<j} X_i X_{i+1} - 2p\sum_{i<j}\chi_{\mathrm{adj}_i}}{1-p}
     \right],
\ee
with $\Psi_1=\ssD_O$. Each $\Psi_j$ is alternating in its $r_j$ arguments, even in each argument for odd $j$, and odd in each argument for even $j$; moreover, $q^{-m\|\bm{k}\|^2/d}\Psi_j(\bm{k})$ depends only on $p$ and $U_j=q^{\bm{k}}$.

Let $t_b = \sum_{a=1}^b a$ and $w_b = \sum_{a=1}^b a^2$. Since $\prod_{c=0}^{a-1} E(c,a) = (-1)^a\vartheta(a)\prod_{b=1}^{2a-1}\vartheta(b)$ by~\eqref{eq:vartheta-sym}, taking the product over $1\le a\le K$ with $K=r_{h-1}+m$ yields
\be\label{eq:cancel}
  q^{-r_{h-1}w_K/d}\,\ssD_h(0,\dots,K)
  = (-1)^{t_K} q^{-(m+1)w_K/d}\, Q_K \prod_{a=1}^K Q_{2a-1}.
\ee

For $0<p<q^{2K}$, dividing~\eqref{eq:sing} by~\eqref{eq:cancel} cancels the numerator $Q_K\prod_{a=1}^K Q_{2a-1}$ against the dressed Weyl factor in $\Psi_h(0,\dots,K)$. As justified in Sec.~\ref{subsec:det}, $q^{-m\|\bm{k}\|^2/d}\Psi_h(\bm{k})$ extends holomorphically in a neighborhood of each $0<p<1$ and $U_h\in(\mathbb{C}^\times)^N$, while the remaining denominator $Q_m\big(\prod_{a=1}^m Q_{2a-1}\big)^h$ involves only $\theta_p(q^c)$ with $1\le c\le 2m-1<d$ and hence is nonvanishing throughout $0<p\le q^d$. Continuing to $p=q^d$, where $\prod_{a=1}^{d-1}(q^a;q^d)_\infty=\phi(q)/\phi(q^d)$ and $\theta_p(q^{d-a})=\theta_p(q^a)$ imply
\be\label{eq:beta-id}
  \beta := \frac{\phi(q)}{\phi(p)}, \qquad
  Q_m = \beta, \qquad
  Q_b Q_{2m-b} = \beta^2 \quad (0\le b\le 2m), \qquad
  \prod_{a=1}^m Q_{2a-1} = \beta^m,
\ee
we have $Q_m\big(\prod_{a=1}^m Q_{2a-1}\big)^h = \beta^{1+mh} = \beta^N$, and therefore
\be\label{eq:point}
  \mathcal{I}^S(q) = \Omega_s\,\Psi_h(0,\dots,K), \qquad
  \Omega_s := (-1)^{t_K} q^{(m+1)w_K/d}\,\beta^{-N}.
\ee

\subsection{Difference equation for the gauge integral}\label{subsec:peel}

From now on, we fix $p=q^d$ but still use $p$ to ease the notation. Now define the central difference operator and link function
\be\label{eq:nabla}
  \nabla_k g(k) := g(k - d/2) - g(k + d/2), \qquad
  \nabla_Z := \prod_{k\in Z}\nabla_k, \qquad
  H(a,b) := E(a+d/2, b),
\ee
with the convention that in $\nabla_Z$ each entry of the tuple $Z$ acts on its own argument slot prior to evaluation. By~\eqref{eq:vartheta-sym}, $E$, $L$, and $H$ satisfy
\be\label{eq:ELH-sym}
\begin{aligned}
  E(a+d,b) &= E(a,b), & L(a+d/2) &= -L(a), & H(a+d,b) &= H(a,b), \\
  H(a,k-d/2) &= E(k,a), & E(k-d/2,b) &= H(k,b), & H(-a,b) &= H(a,b).
\end{aligned}
\ee

For tuples $\bm{\lambda},\bm{k}$ with $U=q^{\bm{\lambda}}$, introduce the link kernel and normalized torus integral
\be\label{eq:kernel}
  \mathcal{K}_j(\bm{\lambda};\bm{k})
  := \frac{\ssD_{j-1}(\bm{\lambda})\,\ssD_j(\bm{k})}{\prod_{a,b} H(\lambda_a, k_b)}, \qquad
  \int_{\bm{\lambda}}
  := \frac{1}{|\bm{\lambda}|!}
     \prod_{u\in U}\left(\frac{\phi(p)^2}{2}\oint_{|u|=1}\frac{\mathrm{d}u}{2\pi\mathrm{i}\,u}\right).
\ee

Separating node $j-1$ in~\eqref{eq:psi} via the root and link identities (where $\alpha$ runs over all roots of node $j-1$, and long-root signs cancel because symplectic ranks $r_{2\ell}=2m\ell$ are even)
\beqn
  \prod_{\alpha\in\Delta_{j-1}} \theta_p(U^\alpha)
  &=& q^{-2(r_{j-2}+m)\|\bm{\lambda}\|^2/d}\,\ssD_{j-1}(\bm{\lambda})^2, \nonumber\\
  \frac{1}{\theta_p(\sqrt{p}\,q^{a+b})\theta_p(\sqrt{p}\,q^{a-b})}
  &=& \frac{p^{-1/4}\,q^{(a^2+b^2)/d}}{H(a,b)},
  \label{eq:root-link}
\eeqn
the Gaussian factors in $\bm{\lambda}$ cancel by $r_j-r_{j-2}=2m$, while $2^{\epsilon_{j-1}}$ accounts for the index-two Weyl group of $\SO(2r_{j-1})$, giving the iterative integral representation
\be\label{eq:link}
  \Psi_j(\bm{k})
  = 2^{\epsilon_{j-1}} p^{-r_{j-1}r_j/4}
    \int_{\bm{\lambda}} \Psi_{j-1}(\bm{\lambda})\,\mathcal{K}_j(\bm{\lambda};\bm{k})
  \qquad (|\bm{\lambda}| = r_{j-1}).
\ee

\begin{proposition}\label{prop:peel}

For $2\le j\le h$, $\bm{k}=(Z,T)$ with $|Z|=r_{j-1}$, and any single argument $k$ of $\Psi_j$,
\be\label{eq:rec}
  \nabla_Z \Psi_j(Z,T)
  = 2^{\epsilon_{j-1}} p^{-r_{j-1}r_j/4}\,\Psi_{j-1}(Z)\,\ssD_j(T),
  \qquad \nabla_k^j \Psi_j = 0.
\ee
\end{proposition}

\begin{proof}
Write $\bm{k}=(k,\bm{k}')$ with $v=q^k\ne\pm 1$ on the unit circle $|v|=1$, and take $q^{\bm{k}'}$ generic on the unit torus. In~\eqref{eq:link}, for each integration variable $u_a=q^{\lambda_a}$, the factor $H(\lambda_a,k)^{-1}$ has poles at $u_a=p^{n+1/2}v^{\pm 1}$ inside $|u_a|=1$ and at $u_a=p^{-n-1/2}v^{\pm 1}$ outside ($n\ge 0$), whereas all remaining factors are holomorphic throughout the annulus $\sqrt{p}<|u_a|<1/\sqrt{p}$.

Analytically continue $k$ along the segments $k\mp \tau d/2$ ($\tau\in[0,1]$, so $v(\tau)=p^{\mp\tau/2}v$), deforming each $u_a$-contour so that no poles cross it:
\begin{itemize}
  \item Under $k\mapsto k-d/2$, only the $n=0$ poles reach $|u_a|=1$, namely $p^{1/2}v(\tau)\to v$ from inside and $p^{-1/2}v(\tau)^{-1}\to v^{-1}$ from outside; all $n\ge 1$ poles remain in $|u_a|\le p$ or $|u_a|\ge p^{-1}$. The deformed contour $C_-$ follows $|u_a|=1$ apart from small indentations inside $\sqrt{p}<|u_a|<1/\sqrt{p}$ keeping $v$ inside and $v^{-1}$ outside.
  \item Under $k\mapsto k+d/2$, the roles of $v$ and $v^{-1}$ interchange, producing a contour $C_+$ keeping $v^{-1}$ inside and $v$ outside.
\end{itemize}

By $d$-periodicity~\eqref{eq:ELH-sym}, $\mathcal{K}_j(\bm{\lambda};k+d/2,\bm{k}')=\mathcal{K}_j(\bm{\lambda};k-d/2,\bm{k}')$, so $\nabla_k\Psi_j$ integrates the \emph{same} meromorphic integrand over $C_-^{r_{j-1}} - C_+^{r_{j-1}}$. Changing the contour from $C_-$ to $C_+$ one integration variable at a time decomposes their difference into $r_{j-1}$ terms:
\be\label{eq:telescope}
  \oint_{C_-}^{r_{j-1}} - \oint_{C_+}^{r_{j-1}}
  = \sum_{a=1}^{r_{j-1}}
    \oint_{C_+}^{a-1}\!\Big(\oint_{C_-} - \oint_{C_+}\Big)_{u_a} \oint_{C_-}^{r_{j-1}-a},
\ee
where $\oint_C^r$ denotes $r$ iterated integrations along $C$, and the $a$-th summand integrates $u_1,\dots,u_{a-1}$ along $C_+$, $u_{a+1},\dots,u_{r_{j-1}}$ along $C_-$, and $u_a$ along $C_- - C_+$ (a positively oriented small loop around $v$ minus one around $v^{-1}$).

Because the integrand is invariant under $u_a\mapsto u_a^{-1}$ while $\mathrm{d}u_a/u_a$ changes sign, the two loops contribute equally, yielding twice the residue at $u_a=v$. Writing $\bm{\lambda}=(\lambda,\bm{\lambda}')$ with $u=q^\lambda$, \eqref{eq:ELH-sym} and $1-\epsilon_{j-1}=\epsilon_j$ give
\beqn
  \frac{\mathcal{K}_j((\lambda,\bm{\lambda}');(k-d/2,\bm{k}'))}{\mathcal{K}_j(\bm{\lambda}';\bm{k}')}
  &=& \frac{L(\lambda)^{\epsilon_j}[-L(k)]^{1-\epsilon_j}}{E(k,\lambda)}
     \prod_c\frac{E(\lambda,\lambda'_c)}{E(k,\lambda'_c)}
     \prod_b\frac{H(k,k'_b)}{H(\lambda,k'_b)} \nonumber\\
  &\underset{u\to v}{\sim}& \frac{(-1)^{\epsilon_j}}{\phi(p)^2}\,\frac{u}{u-v},
  \label{eq:pin}
\eeqn
since both spectator products tend to $1$ and $\theta_p'(1)=-\phi(p)^2$ implies $E(k,\lambda)\sim -L(k)\phi(p)^2(u-v)/u$. Against $\mathrm{d}u/u$, the residue at $u=v$ is $(-1)^{\epsilon_j}/\phi(p)^2$. Moreover, setting $\lambda=k$ cancels $\prod_c E(k,\lambda'_c)$ against $\ssD_{j-1}(k,\bm{\lambda}')$, removing the poles of every remaining variable $u_c$ at $v^{\pm 1}$ so that both $C_+$ and $C_-$ deform freely back to the unit circle $|u_c|=1$. By permutation symmetry all $r_{j-1}$ summands in~\eqref{eq:telescope} are equal, and the measure prefactor contributes $2r_{j-1}\cdot\frac{(-1)^{\epsilon_j}}{\phi(p)^2}\cdot\frac{\phi(p)^2}{2r_{j-1}} = (-1)^{\epsilon_j}$, giving
\be\label{eq:one}
  \nabla_k \Psi_j(k,\bm{k}')
  = (-1)^{\epsilon_j} 2^{\epsilon_{j-1}} p^{-r_{j-1}r_j/4}
    \int_{\bm{\lambda}'} \Psi_{j-1}(k,\bm{\lambda}')\,\mathcal{K}_j(\bm{\lambda}';\bm{k}').
\ee

Since $k$ enters the right-hand side of~\eqref{eq:one} only through $\Psi_{j-1}(k,\bm{\lambda}')$, and $\nabla_k\Psi_1 = \nabla_k\ssD_O = 0$ by $d$-periodicity, induction on $j$ proves $\nabla_k^j\Psi_j = 0$. Finally, iterating the residue step across all $r_{j-1}$ entries of $Z$ peels off one integration variable at a time (each step contributing $(-1)^{\epsilon_j}$, with the outer prefactor $2^{\epsilon_{j-1}}p^{-r_{j-1}r_j/4}$ entering only at the first step), leaving $\mathcal{K}_j(\varnothing;T)=\ssD_j(T)$ and total sign $(-1)^{\epsilon_j r_{j-1}}=+1$ because $r_{j-1}$ is even whenever $\epsilon_j=1$. This thus proves \eqref{eq:rec}.%
\footnote{At $v=\pm1$ the apparent collisions are removable. Deform both shifted contours to a common circle $\sqrt p<|u|=r<1$ and add the crossed residues. By~\eqref{eq:pin}, the first residue cancels the moving poles in the other variables and is regular at $v=\pm1$. This extends the Laurent annulus across both boundary circles.}
\end{proof}

Furthermore, we have the following identity
\be\label{eq:pair}
  \nabla_Z^2 \nabla_Y \Psi_h(Z,Y,X)
  = 2 p^{1/8 - z_s^2/2}\,\ssD_O(X)\ssD_S(Y)\,\Psi_{h-2}(Z).
\ee

To show it, set (with $Y$ empty when $m=1$)
\be\label{eq:XYZ}
  X = (0,1,\dots,m), \qquad
  Y = \bigl(\tfrac{1}{2},\tfrac{3}{2},\dots,m-\tfrac{3}{2}\bigr), \qquad
  z_t = 2mt + \tfrac{1}{2} \quad (1\le t\le s),
\ee
and let $Z\in\mathbb{Z}^{N-2m}$. Applying~\eqref{eq:rec} first to $(Z,Y)$ at $j=h$ and then to $Z$ at $j=h-1$, and noting that $r_{h-1}(r_h+r_{h-2})/4 = ms(2ms+1) = z_s^2/2 - 1/8$, we obtain the two-node reduction \eqref{eq:pair}.

\subsection{Difference equation for the determinant}\label{subsec:det}

For any one-variable slice $g(k)=\Psi_j(k,\bm{k}')$, stripping off the remaining Gaussian factor in~\eqref{eq:psi} allows us to expand in $v=q^k$ on an annulus containing $\sqrt p\le |v|\le1/\sqrt p$ by the contour argument of Proposition~\ref{prop:peel}:
\be\label{eq:schur-modes}
  q^{-mk^2/d} g(k) = \sum_{b\in\mathbb{Z}} a_b\, p^{b^2/(4m)} q^{bk},
  \qquad
  \nabla\colon a_b \longmapsto a_{b+m} - a_{b-m},
\ee
since shifting $k\mapsto k\mp d/2$ multiplies $q^{mk^2/d}p^{b^2/(4m)}q^{bk}$ by $p^{m/4\mp b/2}q^{\mp mk}$, turning $p^{b^2/(4m)}q^{bk}$ into $p^{(b\mp m)^2/(4m)}q^{(b\mp m)k}$. Iterating $j$ times, $\nabla_k^j\Psi_j=0$ implies
\be\label{eq:step-2m}
  \sum_{c=0}^j (-1)^c\binom{j}{c} a_{b+(j-2c)m} = 0 \qquad (b\in\mathbb{Z}).
\ee

All indices $b+(j-2c)m$ in~\eqref{eq:step-2m} differ by multiples of $2m$. Writing $n = r + 2mt$ ($0\le r<2m$, $t\in\mathbb{Z}$) and setting $b = r + jm + 2mt$ turns~\eqref{eq:step-2m} into the ordinary unit-step $j$-th forward difference $\Delta_t^j(a_{r+2mt})=0$; hence, for each fixed residue $r\bmod 2m$, $a_{r+2mt}$ is a polynomial in $t$ (and thus in $n=r+2mt$) of degree at most $j-1$.
The Gaussian weight $p^{b^2/(4m)}$ therefore guarantees convergence for all $q^k\ne 0$.
 Applying the same argument to the multivariable Laurent expansion of $q^{-m\|\bm{k}\|^2/d}\Psi_j(\bm{k})$ shows that its normalized coefficients are polynomials in each mode index on fixed residue classes modulo $2m$, uniquely interpolated from a finite grid of Fourier integrals on the unit torus, locally holomorphic in $p$ with $U_h$ fixed. For~\eqref{eq:point}, use $p^{1/d}$ as the expansion base with $U_h=(1,q,\ldots,q^K)$ fixed. The Gaussian bound is locally uniform along $0<p<1$.

Now let $\mathcal{V}_s$ ($s\ge 0$) be the vector space of even sequences $g\colon\mathbb{Z}\to\mathbb{C}$ satisfying $\nabla^h g = 0$ on $\mathbb{Z}+\tfrac12$. Since each application of $\nabla$ exchanges the integer and half-integer lattices, $\nabla^h g = 0$ says that $g$ is an even sequence restricting on each residue class modulo $d$ to a polynomial of degree at most $h-1=2s$. Because the symmetric window $[-J,J]$ contains $2J+1=dh$ integers---precisely $h$ points in every residue class modulo $d$---the values $(g(0),g(1),\dots,g(J))$ furnish $J+1=N+s$ free coordinates on $\mathcal{V}_s$, and $\nabla^2$ maps $\mathcal{V}_s$ into $\mathcal{V}_{s-1}$ for $s\ge 1$.

For $1\le\ell\le s$, define linear functionals $\mathsf{R}_\ell\colon\mathcal{V}_s\to\mathbb{C}$ by
\be\label{eq:rows}
  \mathsf{R}_\ell g
  := \frac{1}{2}\sum_{u\in\mathbb{Z}+1/2} (-1)^{u+1/2} q^{u^2/(2d)} (\nabla^{2\ell-1} g)(u),
  \qquad \mathsf{R}_{\ell+1}g = \mathsf{R}_\ell(\nabla^2 g) \quad (\ell < s).
\ee

Here $(\nabla^{2\ell-1}g)(u)$ samples $g$ only at integers, and the summand is even in $u$ because both $(-1)^{u+1/2}$ and $\nabla^{2\ell-1}g$ are odd.

\begin{lemma}\label{lem:rel}

Every one-variable slice $g(k) = \Psi_h(k,k_2,\dots,k_N)$, restricted to $k\in\mathbb{Z}$, belongs to $\mathcal{V}_s$ and satisfies $\mathsf{R}_1 g = \dots = \mathsf{R}_s g = 0$.
\end{lemma}

\begin{proof}
Evenness of $\Psi_h$ and Proposition~\ref{prop:peel} imply $g\in\mathcal{V}_s$. By~\eqref{eq:schur-modes}, $(\nabla^{2\ell-1}g)(u) = q^{mu^2/d}\sum_{b\in\mathbb{Z}} c_b\,q^{bu}$ where the polynomial growth of $a_b$ implies $c_b q^{-b^2/2} = O\big((1+|b|)^{2s} q^{b^2/(4m)}\big)$. Since $1/(2d)+m/d = 1/2$, completing the square and interchanging the absolutely convergent double sum via $u\mapsto u-b$ gives
\be\label{eq:theta-zero}
  \mathsf{R}_\ell g
  = \frac{1}{2}\sum_{b\in\mathbb{Z}} (-1)^b c_b\, q^{-b^2/2}
    \sum_{u\in\mathbb{Z}+1/2} (-1)^{u+1/2} q^{u^2/2}
  = 0,
\ee
as the inner theta sum is odd under $u\mapsto -u$.
\end{proof}

Writing $g(\bm{k}):=(g(k_1),\dots,g(k_n))$ for any tuple $\bm{k}=(k_1,\dots,k_n)$, define for $\bm{k}\in\mathbb{Z}^N$ the determinant of the linear map $\mathcal{V}_s\to\mathbb{C}^{N+s}$ computed in the canonical sample basis $(g(0),\dots,g(J))$:
\be\label{eq:phi}
  \Phi_s(\bm{k})
  := \det\!\big[g \longmapsto \big(g(k_1),\dots,g(k_N), \mathsf{R}_1 g, \dots, \mathsf{R}_s g\big)\big],
\ee
with $\Phi_0(X)=1$ at $s=0$.

\begin{proposition}\label{prop:phirec}

For $s\ge 1$ and $X,Y,Z$ as in~\eqref{eq:XYZ} (where $\nabla_Y$ acts at half-integers and thus samples integer values of $\Phi_s$),
\be\label{eq:phirec}
  \nabla_Z^2 \nabla_Y \Phi_s(Z,Y,X)
  = 2 p^{1/8}\phi(p)\vartheta(1)\,\Phi_{s-1}(Z).
\ee
\end{proposition}

\begin{proof}

By multilinearity in the rows, $\nabla_Z^2\nabla_Y\Phi_s(Z,Y,X)$ is the determinant of the map sending $g\in\mathcal{V}_s$ to $((\nabla^2 g)(Z),(\nabla g)(Y),g(X),\mathsf{R}_1 g,\dots,\mathsf{R}_s g)$. Reorder its output entries into
\be\label{eq:A-map}
  A(g) := \big(g(X),\, (\nabla g)(Y),\, \mathsf{R}_1 g,\; (\nabla^2 g)(Z),\, \big(\mathsf{R}_\ell(\nabla^2 g)\big)_{\ell=1}^{s-1}\big).
\ee

Moving $g(X)$ across $((\nabla^2 g)(Z),(\nabla g)(Y))$ uses $(m+1)(2ms)$ transpositions, and moving $((\nabla g)(Y),\mathsf{R}_1 g)$ across $(\nabla^2 g)(Z)$ uses $m(2ms-m+1)$ transpositions; both counts are even, so the determinant is unchanged.

On the domain $\mathcal{V}_s$, pass from the sample coordinates $(g(0),\dots,g(J))$ to
\be
  \big(g(0),\dots,g(2m),\; (\nabla^2 g)(0),\dots,(\nabla^2 g)(J-d)\big).
\ee

Since $(\nabla^2 g)(k) = g(k+d) - 2g(k) + g(|k-d|)$ (which equals $2g(d)-2g(0)$ at $k=0$), this coordinate change is lower triangular with determinant $2$. Let $h_{2m}\in\mathcal{V}_s$ be the unique element satisfying $h_{2m}(i)=\delta_{i,2m}$ for $0\le i\le 2m$ and $\nabla^2 h_{2m}=0$. Because $(\nabla g)(r-\tfrac{1}{2}) = g(m+1-r)-g(m+r)$ ($1\le r\le m-1$) depends only on $g(0),\dots,g(2m-1)$, while the final $N-2m+s-1$ rows of~\eqref{eq:A-map} represent the matrix $M_{s-1}(Z)$ defining $\Phi_{s-1}(Z)$ applied to $\nabla^2 g\in\mathcal{V}_{s-1}$, the map $A$ takes the block form
\be\label{eq:block-det}
  \begin{pmatrix}
    I_{m+1} & 0 & 0 & 0 \\
    * & -I_{m-1} & 0 & 0 \\
    * & * & \mathsf{R}_1 h_{2m} & * \\
    0 & 0 & 0 & M_{s-1}(Z)
  \end{pmatrix}.
\ee

Including the factor $2$ from the input basis change yields
\be\label{eq:det-factor}
  \nabla_Z^2\nabla_Y\Phi_s(Z,Y,X)
  = 2(-1)^{m-1}\,(\mathsf{R}_1 h_{2m})\,\Phi_{s-1}(Z).
\ee

To evaluate $\mathsf{R}_1 h_{2m}$, observe that $\nabla^2 h_{2m}=0$ makes $\nabla h_{2m}$ an odd, $d$-periodic sequence on $\mathbb{Z}+\tfrac{1}{2}$. It vanishes on $\pm Y$ and at $\pm d/2$, leaving only the two residue classes $\pm u_* + d\mathbb{Z}$ with $u_* = m-\tfrac{1}{2} = \tfrac{d}{2}-1$, where $(\nabla h_{2m})(u_*) = h_{2m}(1)-h_{2m}(2m) = -1$. Since $+u_*+d\mathbb{Z}$ and $-u_*+d\mathbb{Z}$ contribute equally to~\eqref{eq:rows}, setting $u = u_* - dk$ ($k\in\mathbb{Z}$, so $(-1)^{u+1/2}=(-1)^{m+k}$) and applying Jacobi's triple product identity $\sum_{k\in\mathbb{Z}}(-1)^k p^{k^2/2} z^k = \phi(p)\theta_p(\sqrt{p}\,z)$ at $z=q^{-u_*}$ (where $\sqrt{p}\,z=q$ and $\frac{u_*^2}{2d}=\frac{d}{8}+\frac{1}{2d}-\frac{1}{2}$) gives
\be\label{eq:R1-h}
  \mathsf{R}_1 h_{2m}
  = -\sum_{k\in\mathbb{Z}} (-1)^{u_* - dk + 1/2} q^{\frac{(u_* - dk)^2}{2d}}
  = (-1)^{m-1} q^{\frac{u_*^2}{2d}}\phi(p)\theta_p(q)
  = (-1)^{m-1} p^{1/8}\phi(p)\vartheta(1).
\ee

Inserting~\eqref{eq:R1-h} into~\eqref{eq:det-factor} cancels $(-1)^{m-1}$ and yields~\eqref{eq:phirec}.
\end{proof}

\subsection{Normalization factor}\label{subsec:norm}

Since $\Phi_0(X)=1$ and $2p^{1/8}\phi(p)\vartheta(1)\ne 0$, Proposition~\ref{prop:phirec} shows inductively that $\Phi_s\not\equiv 0$ for every $s\ge 0$. Consequently, the $s$ linear functionals $\mathsf{R}=(\mathsf{R}_1,\dots,\mathsf{R}_s)$ on $\mathcal{V}_s$ are linearly independent, so $\dim\ker\mathsf{R} = (N+s)-s = N$ and $\dim\bigwedge^N(\ker\mathsf{R}) = 1$. Because both $\Psi_h$ and $\Phi_s$ are alternating functions on $\mathbb{Z}^N$ whose one-variable slices lie in $\ker\mathsf{R}$ (by Lemma~\ref{lem:rel} for $\Psi_h$, and by repeated rows in~\eqref{eq:phi} for $\Phi_s$), they must be proportional on $\mathbb{Z}^N$:
\be\label{eq:F-def}
  \Psi_h(\bm{k}) = F_s\,\Phi_s(\bm{k}) \qquad (\bm{k}\in\mathbb{Z}^N),
\ee
for a constant $F_s$ independent of $\bm{k}$. At $s=0$, $F_0=\ssD_O(X)\ne 0$. Comparing~\eqref{eq:pair} and~\eqref{eq:phirec} at any $Z\in\mathbb{Z}^{N-2m}$ with $\Phi_{s-1}(Z)\ne 0$ gives the recursion
\be\label{eq:F-ratio}
  \frac{F_s}{F_{s-1}} = p^{-z_s^2/2}\,\frac{\ssD_O(X)\ssD_S(Y)}{\phi(p)\vartheta(1)}.
\ee

To simplify $\ssD_O(X)\ssD_S(Y)$, set $T_b := \prod_{c=1}^b\vartheta(c)$ ($T_0=1$). Using $\vartheta(d-c)=\vartheta(c)$, $w_m=\tfrac{1}{6}m(m+1)d$, $t_m=\tfrac{1}{2}m(m+1)$, and $Q_m=\beta$ from~\eqref{eq:beta-id}, we have
\be\label{eq:T-prop}
  T_b T_{2m-b} = T_{2m} = T_m^2 \quad (0 \le b \le 2m),
  \qquad
  T_m = q^{\frac{w_m}{2d} - \frac{t_m}{2}} Q_m = q^{-m(m+1)/6}\beta.
\ee

In~\eqref{eq:weyl}, the $a$-th step ($1\le a\le m$) of $\ssD_O(X)$ contributes $\prod_{c=0}^{a-1} E(c,a) = (-1)^a\vartheta(a)T_{2a-1}$, while the $c$-th step ($1\le c\le m-1$) of $\ssD_S(Y)$ contributes $L(c-\tfrac{1}{2})\prod_{b=1}^{c-1} E(b-\tfrac{1}{2},c-\tfrac{1}{2}) = (-1)^c T_{2c-1}$. Multiplying these together, using $t_m+t_{m-1}=m^2\equiv m\pmod 2$ and $T_1=\vartheta(1)$, and pairing $2\le a\le m$ with $c=m+1-a$ via~\eqref{eq:T-prop} yields
\be\label{eq:Delta-prod}
  \ssD_O(X)\ssD_S(Y)
  = (-1)^m T_m T_1 \prod_{a=2}^m \bigl(T_{2a-1} T_{2m-(2a-1)}\bigr)
  = (-1)^m T_m^{2m-1}\vartheta(1).
\ee

Substituting~\eqref{eq:Delta-prod} into~\eqref{eq:F-ratio} (with $p=q^d$) gives
\be\label{eq:F-final}
  \frac{F_s}{F_{s-1}} = (-1)^m q^{-\frac{d}{2}z_s^2}\,\frac{T_m^{2m-1}}{\phi(p)}.
\ee

Meanwhile, increasing $s-1$ to $s$ appends the $2m$ integers $z_s \pm (a-\tfrac{1}{2})$ ($1\le a\le m$) to $(0,\dots,K-2m)$, so
\beqn
  t_K - t_{K-2m} &=& 2mz_s \equiv m \pmod 2, \nonumber\\
  w_K - w_{K-2m} &=& 2mz_s^2 + 2\sum_{a=1}^m \bigl(a-\tfrac{1}{2}\bigr)^2
                  = 2mz_s^2 + \frac{md(2m-1)}{6}.
  \label{eq:blocks}
\eeqn

Combining~\eqref{eq:point}, \eqref{eq:T-prop}, and~\eqref{eq:blocks} gives the prefactor ratio
\be\label{eq:omega-ratio}
  \frac{\Omega_s}{\Omega_{s-1}}
  = (-1)^m q^{\frac{2m(m+1)}{d}z_s^2 + \frac{m(m+1)(2m-1)}{6}}\,\beta^{-2m}
  = (-1)^m q^{\frac{2m(m+1)}{d}z_s^2}\,\frac{1}{\beta\,T_m^{2m-1}}.
\ee

Multiplying~\eqref{eq:F-final} by~\eqref{eq:omega-ratio} cancels $(-1)^m$ and $T_m^{2m-1}$; using $4m(m+1)-d^2=-1$ and $\beta\phi(p)=\phi(q)$ leaves
\be\label{eq:ratio}
  \frac{\Omega_s F_s}{\Omega_{s-1} F_{s-1}}
  = \frac{q^{\left(\frac{2m(m+1)}{d}-\frac{d}{2}\right)z_s^2}}{\beta\phi(p)}
  = \frac{q^{-z_s^2/(2d)}}{\phi(q)}.
\ee

At the base $s=0$ ($K=m$), \eqref{eq:cancel}--\eqref{eq:point} give $\Omega_0 F_0 = \Omega_0\Psi_1(X) = 1$. Iterating~\eqref{eq:ratio} therefore transforms~\eqref{eq:point} into
\be\label{eq:master}
  \mathcal{I}^S(q)
  = \frac{q^{-\sum_{t=1}^s z_t^2/(2d)}}{\phi(q)^s}\,\Phi_s(0,\dots,K).
\ee

\subsection{Final infinite sum for the Schur index}\label{subsec:minor}

At $\bm{k}=(0,\dots,K)$, the first $N=K+1$ rows of the matrix defining $\Phi_s(0,\dots,K)$ in the sample basis $(g(0),\dots,g(J))$ form $(I_N \mid 0)$. To isolate the complementary $s\times s$ minor, construct for each $1\le i\le s$ the even sequence
\be\label{eq:gi-def}
  g_i(n) := f_i(n) + f_i(-n) \in \mathcal{V}_s,
\ee
where $f_i\colon\mathbb{Z}\to\mathbb{C}$ is supported on the single residue class $(K+i)+d\mathbb{Z}$ and defined for all $r\in\mathbb{Z}$ by the degree-$2s$ binomial polynomial
\be\label{eq:fi-def}
  f_i(n) :=
  \begin{cases}
    \displaystyle\binom{2s+r}{2s}
      = \frac{(2s+r)(2s+r-1)\cdots(r+1)}{(2s)!},
      & \text{if } n = (K+i) + rd \;\; (r\in\mathbb{Z}), \\[10pt]
    0, & \text{if } n \not\equiv K+i \pmod d.
  \end{cases}
\ee

Since $K+i = dh/2 - \gamma_i$, setting $k=s+r$ parametrizes the support of $f_i$ by
\be\label{eq:fi-k}
  n = (K+i) + rd = d\bigl(k+\tfrac{1}{2}\bigr) - \gamma_i,
  \qquad
  f_i\!\left(d\bigl(k+\tfrac{1}{2}\bigr) - \gamma_i\right) = \binom{k+s}{2s} \quad (k\in\mathbb{Z}).
\ee

Because $\binom{2s+r}{2s}=0$ for $-2s\le r\le -1$, the nearest nonzero points of $f_i$ adjacent to the origin lie at $r=0$ ($n=K+i$, where $f_i(K+i)=1$) and at $r=-2s-1$ ($n=K+i-dh=-(J+\rho_i)$). Hence $f_i$ vanishes throughout the open interval $-(J+\rho_i) < n < K+i$. On the coordinate window $0\le n\le J$, we thus have $f_i(-n)=0$ identically, $g_i(n)=0$ for $0\le n<K+i$, and $g_i(K+i)=1$. Replacing the last $s$ coordinate basis vectors of $\mathcal{V}_s$ by $(g_1,\dots,g_s)$ is therefore unit lower triangular, reducing $\Phi_s(0,\dots,K)$ to
\be\label{eq:det-minor}
  \Phi_s(0,\dots,K) = \det_{1\le \ell,i\le s}\big[\mathsf{R}_\ell g_i\big].
\ee

Applying $\nabla$ twice to~\eqref{eq:fi-k} via Pascal's identity $\binom{n}{j}-\binom{n-1}{j}=\binom{n-1}{j-1}$ gives
\beqn
  (\nabla f_i)(dk - \gamma_i)
  &=& \binom{k+s-1}{2s} - \binom{k+s}{2s}
   = -\binom{k+s-1}{2s-1}, \nonumber\\
  (\nabla^2 f_i)\!\left(d\bigl(k+\tfrac{1}{2}\bigr) - \gamma_i\right)
  &=& -\binom{k+s-1}{2s-1} + \binom{k+s}{2s-1}
   = \binom{k+s-1}{2s-2}.
  \label{eq:pascal-step}
\eeqn

Each application of $\nabla^2$ reproduces~\eqref{eq:fi-k} with $s$ decreased by $1$ at the same shift $\gamma_i$. Iterating $\ell-1$ times and applying $\nabla$ once more yields
\be\label{eq:pascal}
  (\nabla^{2\ell-1} f_i)(dk - \gamma_i) = -P_{s-\ell}(k), \qquad
  P_j(k) := \binom{k+j}{2j+1} = \frac{k\prod_{a=1}^j (k^2 - a^2)}{(2j+1)!},
\ee
with $(\nabla^{2\ell-1} f_i)(u)=0$ for $u\notin d\mathbb{Z}-\gamma_i$.

In~\eqref{eq:rows}, spatial reflection $n\mapsto -n$ flips the sign of $\nabla^{2\ell-1}$, which combines with the odd weight $(-1)^{u+1/2}q^{u^2/(2d)}$ so that $f_i(n)$ and $f_i(-n)$ give identical contributions to $\mathsf{R}_\ell g_i$, cancelling the prefactor $\tfrac{1}{2}$. Substituting $u = dk - \gamma_i$ from~\eqref{eq:pascal} into twice the sum in~\eqref{eq:rows} with $g=f_i$, and noting that $u+\tfrac{1}{2} = dk - \rho_i + 1$ has parity $k-\rho_i+1$ (as $d$ is odd) while $\frac{u^2}{2d}=\frac{d}{2}k^2 - \gamma_i k + \frac{\gamma_i^2}{2d}$, the two minus signs cancel and we obtain
\be\label{eq:entry}
  \mathsf{R}_\ell g_i
  = q^{\gamma_i^2/(2d)} \sum_{k\in\mathbb{Z}}
    (-1)^{k-\rho_i} P_{s-\ell}(k)\, q^{\frac{d}{2}k^2 - \gamma_i k}.
\ee

Since $\rho=(s,s-1,\dots,1)$ permutes $\{1,\dots,s\}$, we pair the factor $q^{-z_{\rho_i}^2/(2d)}$ in~\eqref{eq:master} with column $i$ of~\eqref{eq:det-minor}. Using $z_{\rho_i} = 2m\rho_i + \tfrac{1}{2} = d\rho_i - \gamma_i$ gives
\be\label{eq:exp-shift}
  \frac{\gamma_i^2 - z_{\rho_i}^2}{2d}
  = \frac{\gamma_i^2 - (d\rho_i - \gamma_i)^2}{2d}
  = -\frac{d}{2}\rho_i^2 + \gamma_i\rho_i,
\ee
which converts~\eqref{eq:master} into
\be\label{eq:normalized}
  \mathcal{I}^S(q)
  = \frac{1}{\phi(q)^s}
    \det_{1\le \ell,i\le s}\!\left[
      \sum_{k\in\mathbb{Z}} (-1)^{k-\rho_i} P_{s-\ell}(k)\,
      q^{\frac{d}{2}(k^2 - \rho_i^2) - \gamma_i(k - \rho_i)}
    \right].
\ee

Expanding the determinant multilinearly across its $s$ columns yields
\be\label{eq:col-expand}
  \mathcal{I}^S(q)
  = \frac{1}{\phi(q)^s}
    \sum_{\bm{k}\in\mathbb{Z}^s}
    (-1)^{\sum_{i=1}^s (k_i-\rho_i)}
    \Big(\det_{1\le \ell,i\le s}\big[P_{s-\ell}(k_i)\big]\Big)\,
    q^{\frac{d}{2}(\|\bm{k}\|^2 - \|\rho\|^2) - (\gamma, \bm{k}-\rho)}.
\ee

Finally, by~\eqref{eq:pascal}, each $P_{s-\ell}(k)$ is an odd polynomial of exact degree $2(s-\ell)+1$ with leading term $k^{2(s-\ell)+1}/(2(s-\ell)+1)!$. As $\ell$ runs from $1$ to $s$, these degrees decrease from $2s-1$ to $1$, so $[P_{s-\ell}(k_i)] = U\,[k_i^{2(s-\ell)+1}]$ for a constant invertible upper-triangular $s\times s$ matrix $U$. Since $\det_{\ell,i}[k_i^{2(s-\ell)+1}] = (\prod_i k_i)\det_{\ell,i}[(k_i^2)^{s-\ell}] = \ssD_C(\bm{k})$, it follows that $\det_{\ell,i}[P_{s-\ell}(k_i)] = (\det U)\,\ssD_C(\bm{k})$. At $\bm{k}=\rho$, \eqref{eq:pascal} gives $P_{s-\ell}(\rho_i)=0$ for $i>\ell$ (where $1\le\rho_i\le s-\ell$) and $P_{s-\ell}(\rho_\ell)=\binom{2(s-\ell)+1}{2(s-\ell)+1}=1$, so $[P_{s-\ell}(\rho_i)]$ is unit lower triangular with determinant $1$, fixing $\det U = 1/\ssD_C(\rho)$:
\be\label{eq:vandermonde}
  \det_{1\le \ell,i\le s}\big[P_{s-\ell}(k_i)\big] = \frac{\ssD_C(\bm{k})}{\ssD_C(\rho)}.
\ee

Substituting~\eqref{eq:vandermonde} into~\eqref{eq:col-expand} completes the proof of~\eqref{eq:sum}.

\bibliographystyle{JHEP}
\bibliography{Higgsless_AD_VOA_refs}

\end{document}